\AddToHook{begindocument/before}{\let\linenumbers\relax}

\documentclass[galaxies,review,submit,oneauthor]{Definitions/mdpi} 
\firstpage{1} 
\pubvolume{1}
\issuenum{1}
\articlenumber{0}
\pubyear{2026}
\copyrightyear{2026}
\datereceived{ } 
\daterevised{ } 
\dateaccepted{ } 
\datepublished{ } 

\usepackage{acronym}
\makeatletter
\newcommand*\RSR@acrooverridelabel[1]{%
  \@bsphack
  \protected@write\@auxout{}{\string\AC@undonewlabel{#1}}%
  \label{#1}%
  \AC@overriddenmessage rs{#1}%
  \@esphack
}
\@ifundefined{AC@verridelabel}%
  {\let\@verridelabel\RSR@acrooverridelabel}%
  {\let\AC@verridelabel\RSR@acrooverridelabel}
\makeatother
\acrodef{LVK}{LIGO-Virgo-KAGRA}
\acrodef{IMR}{inspiral-merger-ringdown}
\acrodef{SNR}{signal-to-noise ratio}
\acrodef{HPD}{highest-posterior-density}
\acrodef{LVC}{LIGO-Virgo Collaboration}

\usepackage{xspace}

\newcommand{\mf}{\ensuremath{M_{\rm f}}\xspace}  
\newcommand{\chif}{\ensuremath{\chi_{\rm f}}\xspace}  
\newcommand{\tMf}{\ensuremath{t_{M_{\rm f}}}\xspace}  
\newcommand{\tMtot}{\ensuremath{t_{M}}\xspace}  
\newcommand{\tRefSymbol}{\ensuremath{t_{\rm peak}}\xspace}  
\newcommand{\tStart}{\ensuremath{t_>}\xspace}  
\newcommand{\Qmin}{\ensuremath{Q^{\rm min}_{\ell=2}}\xspace}  

\newcommand{\fitTableStyle}{%
  \fontsize{9}{11}\selectfont
  \setlength{\tabcolsep}{2.5pt}%
  \renewcommand{\arraystretch}{1.12}}
\newcommand{\fitSettingsHeaders}{Analysis &
  \shortstack[l]{$\Delta t_{\rm ref}^{\rm geo}$\\(s)} &
  \shortstack[l]{$\Delta t_{\rm ref}^{\rm H1}$\\(s)} &
  \shortstack[l]{$\Delta t_{\rm ref}^{\rm L1}$\\(s)} &
  $\alpha$ & $\delta$ & $\psi$}
\newcommand{\fitOnsetHeaders}{%
  \shortstack[l]{Paper peak\\$\Delta\tStart$ (ms)} &
  \shortstack[l]{Published\\label} &
  \shortstack[l]{Review peak\\$\Delta\tStart/\tMf$}}
\newcommand{\fitOnsetCaption}{The onset columns give the delay from the publication's peak in milliseconds, the published label in brackets, and the delay from this review's Hanford peak in units of $\tMf$.}
\newenvironment{fitSettingsTable}{%
  \begin{tabular*}{\linewidth}{@{}l@{\extracolsep{\fill}}*{6}{l}@{}}
  \toprule \fitSettingsHeaders \\ \midrule
}{\bottomrule \end{tabular*}\par\medskip}
\newenvironment{fitResultsTable}[1][1]{%
  \begin{tabular*}{\linewidth}{@{}l@{\extracolsep{\fill}}*{4}{l}*{#1}{l}@{}}
  \toprule
}{\bottomrule \end{tabular*}}

\newcommand{\GWThreeMsExcludedPercent}{0.27}
\newcommand{\GWThreeMsSpin}{\ensuremath{0.82^{+0.14}_{-0.21}}}

\newcommand{\GWLatestExcludedPercent}{61}
\newcommand{\GWIsiTwentyThreeSpin}{\ensuremath{0.67^{+0.18}_{-0.33}}}
\newcommand{\GWFinchTwentyTwoSpin}{\ensuremath{0.76^{+0.13}_{-0.40}}}
\newcommand{\GWFinchTwentyTwoOvertoneSpin}{\ensuremath{0.63^{+0.18}_{-0.31}}}
\newcommand{\GWCorreiaTwentyFourSpin}{\ensuremath{0.70^{+0.25}_{-0.47}}}
\newcommand{\GWWangTwentyThreeGatingOvertoneSpin}{\ensuremath{0.53^{+0.25}_{-0.39}}}
\newcommand{\GWMaTwentyThreeFilterSpin}{\ensuremath{0.55^{+0.26}_{-0.42}}}
\newcommand{\GWMaTwentyThreeMCMCSpin}{\ensuremath{0.50^{+0.34}_{-0.41}}}
\newcommand{\GWWangTwentyFiveSpin}{\ensuremath{0.75^{+0.16}_{-0.42}}}
\newcommand{\GWWangTwentyFiveOvertoneSpin}{\ensuremath{0.66^{+0.21}_{-0.41}}}
\newcommand{\GWPacilioTwentyFourSpin}{\ensuremath{0.72^{+0.21}_{-0.51}}}
\newcommand{\GWSiegelTwentyThreeOvertonesSpin}{\ensuremath{0.84^{+0.10}_{-0.18}}}
\newcommand{\GWSiegelTwentyThreeThreeModeSpin}{\ensuremath{0.69^{+0.17}_{-0.30}}}

\newcommand{\GWMillerTwentyThreePostTwentyRemnantMass}{\ensuremath{281^{+65}_{-42}}}
\newcommand{\GWMillerTwentyThreePostTwentyRemnantSpin}{\ensuremath{0.70^{+0.16}_{-0.16}}}

\newcommand{\GWAnselmoTwentyFiveAlignedTwelveMsChiOneZ}{\ensuremath{0.60^{+0.27}_{-0.60}}}

\newcommand{\GWAnselmoTwentyFivePrecessingTwelveMsChiOneZ}{\ensuremath{0.43^{+0.44}_{-0.54}}}

\newcommand{\GWAnselmoTwentyFiveAlignedTwelveMsRemnantSpin}{\ensuremath{0.81^{+0.07}_{-0.16}}}
\newcommand{\GWAnselmoTwentyFivePrecessingTwelveMsRemnantSpin}{\ensuremath{0.74^{+0.12}_{-0.17}}}
\newcommand{\GWAbacTwentyFiveFundamentalTenSpin}{\ensuremath{0.74^{+0.10}_{-0.11}}}
\newcommand{\GWAbacTwentyFiveOvertoneSixSpin}{\ensuremath{0.72^{+0.10}_{-0.12}}}
\newcommand{\GWAbacTwoOvertonesThreeSpin}{\ensuremath{0.72^{+0.12}_{-0.12}}}
\newcommand{\GWAbacPyRingFundamentalTenSpin}{\ensuremath{0.75^{+0.10}_{-0.11}}}
\newcommand{\GWAbacPyRingOvertoneSixSpin}{\ensuremath{0.74^{+0.10}_{-0.11}}}
\newcommand{\GWAbacPyRingTwoOvertonesThreeSpin}{\ensuremath{0.72^{+0.12}_{-0.14}}}
\newcommand{\GWAbacPSEOBNRTwoTwoZeroSpin}{\ensuremath{0.69^{+0.07}_{-0.09}}}
\newcommand{\GWAbacPSEOBNRFourFourZeroSpin}{\ensuremath{0.80^{+0.12}_{-0.54}}}
\newcommand{\GWSuzukiTwentySixOneOvertoneSpin}{\ensuremath{0.72^{+0.09}_{-0.12}}}
\newcommand{\GWSuzukiTwentySixTwoOvertonesSpin}{\ensuremath{0.71^{+0.12}_{-0.20}}}

\Title{Black Hole Spins from Ringdown Gravitational Waves} 

\Author{Maximiliano Isi $^{1,2,}$*\orcidA{}}

\AuthorNames{Maximiliano Isi}

\address{%
$^{1}$ \quad Department of Astronomy, Columbia University, New York, NY 10027, USA; msi2114@columbia.edu\\
$^{2}$ \quad Center for Computational Astrophysics, Flatiron Institute, 162 Fifth Ave, New York, NY 10010, USA}

\corres{Correspondence: msi2114@columbia.edu}

\abstract{
  Black hole spins are imprinted on the ringdown gravitational waves produced by the remnant in a black hole merger.
  The frequencies and damping rates of the ringdown waves encode properties of the remnant black hole, while their amplitudes and phases can carry traces of the binary components.
  I review the basic theory and practice behind these observations, followed by some salient results from exceptional LIGO-Virgo-KAGRA events GW150914, GW190521, GW231123, and GW250114. I compare analysis methods and published spin measurements, emphasizing their dependence on mode identification, analysis start time, and modeling assumptions. GW150914 and GW250114 yield remnant spins broadly consistent with predictions from the full coalescence, whereas GW190521 and GW231123 admit competing mode interpretations that imply substantially different remnant properties. I also discuss how mode excitation and polarization can reveal information about the progenitor spins, and the limitations of current measurements. These observations illustrate the value of ringdown as a complementary probe of black hole spins and a check on models of the full coalescence.}


\begin{document}

\section{Introduction}

Gravitational wave detectors, like LIGO, Virgo and KAGRA \cite{LIGOScientific:2014pky,VIRGO:2014yos,KAGRA:2020tym}, measure the spins of black holes in binaries as they coalesce.
A black hole coalescence can be loosely subdivided into three stages: an early \emph{inspiral}, where the black holes are well separated and the orbit decays due to gravitational-wave emission; a quick \emph{merger}, where the black holes plunge and fuse, emitting a burst of gravitational radiation; and a final \emph{ringdown}, where the remnant black hole relaxes into a quiescent state.
In the absence of electric charges or an astrophysical environment (e.g., gas), Einstein's equations determine the entirety of the system's evolution and the associated gravitational waves given the initial black hole masses, spin vectors and orbital parameters like eccentricity.
Spins, in particular, leave traces in all three stages of the coalescence.
Therefore, spin magnitudes and orientations can be extracted by comparing the recorded data to \ac{IMR} templates of coalescing black holes in general relativity. 

One could stop there.
Were one willing to accept that astrophysical black holes are exactly as idealized in vacuum general relativity and, crucially, that our \ac{IMR} models for such coalescences are perfect, there would be no need for further analysis: 
all of the information about the initial and final black hole spins could be optimally extracted by matching to \ac{IMR} templates, which would encapsulate all of the relevant physics and leverage all available data.
These are often reasonable assumptions, underpinning the measurements reviewed elsewhere in this issue in Ref.~\cite{Biscoveanu:2026ikx}.

However, reality can be more complicated.
To start, since there is no closed form solution to the two-body problem in general relativity, constructing accurate \ac{IMR} templates suitable for inference is a challenge that requires blending together analytic techniques and numerical relativity \cite[e.g.,][]{Centrella:2010mx,Ohme:2011rm,LeTiec:2014oez,Buonanno:2014aza}.
The variety of approaches for efficiently approximating the full solution under Einstein's theory leads to a proliferation of waveform models or ``approximants'' \cite{Schmidt:2020ekt}, with varying computational costs per evaluation and degrees of faithfulness to general relativity over parameter space.
In particular, binaries in which the black holes have comparable masses and high spins misaligned with the orbital angular momentum remain challenging for most approximants at the time of writing~\cite{Hamilton:2025xru,Estelles:2025zah,Ravishankar:2026akf,Varma:2019csw,Hamilton:2023qkv,MacUilliam:2024Survey,Kolitsidou:2024vub,Dhani:2024jja,LIGOScientific:2025rsn}; the problem is even worse for systems with non-zero eccentricity, for which waveform models are the least developed~\cite{Nagar:2021gss,Islam:2021mha,Liu:2023ldr,Gamba:2024cvy,Paul:2024ujx,Gamboa:2024hli,Gamboa:2026SEOBNRv6EPHM,Nee:2025nmh}.
Even in regimes where we expect existing approximants to be reliable, the mapping from data features to black hole spins can be obscure, especially for merger-dominated signals where intuitions from post-Newtonian theory break down, making it difficult to understand and diagnose the robustness of the measurement \cite[e.g.,][]{Biscoveanu:2021nvg,Miller:2023ncs,Miller:2025eak}.
Finally, the approximants would also fail if the signals deviated from vacuum general relativity due to environmental effects or new physics beyond Einstein \cite{LIGOScientific:2026oim}.
This motivates looking for regimes in which we may be able to extract black hole spin information without the need for black-box \ac{IMR} templates, under fewer (or, at least, different) assumptions.

The final stage of the coalescence, the ringdown, provides a natural place to look \cite{Berti:2025hly}: this portion of the signal should be primarily determined by the properties of the remnant black hole, irrespective of the details of the merger.
This regime is amenable to analytic treatment through black hole perturbation theory \cite{Regge:1957td,Zerilli:1970se,Teukolsky:1973ha}, which allows us to interpret the data in terms of the quasinormal modes of the remnant \cite{Vishveshwara:1970zz,Press:1971wr,Chandrasekhar:1975zza,Kokkotas:1999bd,Nollert:1999ji,Berti:2009kk,Berti:2025hly} without appealing to \ac{IMR} templates.
The ringdown description can be quite parsimonious: according to the so-called ``no-hair theorem'' \cite{Israel:1967wq,Carter:1971zc,Hawking:1971vc,Robinson:1975bv}, the frequencies and damping rates of quasinormal modes should be determined solely by the mass, spin and electric charge of the remnant black hole \cite{Detweiler:1980gk,Kokkotas:1999bd,Dreyer:2003bv}, so that we can extract spin information under relatively minimal assumptions \cite{Echeverria:1989hg,Finn:1992wt}.
Moreover, information about the initial state of the binary pre-merger can be encoded in the relative amplitudes and phases of the quasinormal modes \cite{Kamaretsos:2011um,Kamaretsos:2012bs,London:2014cma,Hughes:2019zmt,Zhu:2023fnf}, potentially providing a handle on the initial black hole spins.
This is of particular interest for heavier black holes, whose merger signals are dominated by the merger and ringdown.

In what follows, I review the current status of ringdown measurements of black hole spins up to the fifth LIGO-Virgo-KAGRA catalog, GWTC-5.0 \cite{LIGOScientific:2026wfs}.
In Section \ref{sec:ringdown}, I provide some background on the theory and practice of ringdown measurements.
In Section \ref{sec:measurements}, I review in some detail the ringdown measurements for notable events GW150914 \cite{LIGOScientific:2016aoc}, GW190521 \cite{LIGOScientific:2020iuh}, GW231123 \cite{LIGOScientific:2025rsn} and GW250114 \cite{LIGOScientific:2025rid}, with focus on their implications for black hole spins; I also briefly summarize ringdown measurements of spin for other events, although most are weakly informative.
I conclude in Section \ref{sec:conclusion}.

Unless otherwise stated, I will assume that no electric charges are involved, since astrophysical black holes are not expected to support sufficient charge to affect their spacetime geometry, even if they could be sufficiently charged to affect the motion of nearby charged particles \cite{Gibbons:1975kk,Wald:1974np,Zajacek:2019kla}; uncharged black holes in general relativity are described by the Kerr metric \cite{Kerr:1963ud}, which is defined uniquely by its mass and spin.
I use $m_1$ and $m_2$ respectively for the masses of the heavier and lighter black holes in the binary, and $\vec{\chi}_1$ and $\vec{\chi}_2$ for their corresponding dimensionless-spin vectors; these dimensionless spins are related to the spin angular momenta $\vec{S}_1$ and $\vec{S}_2$ by $\vec{\chi}_i = c \vec{S}_i /  G m_i^2$, where $c$ is the speed of light and $G$ is Newton's constant.
I use $\mf$ for the mass of the asymptotic remnant black hole after the merger, and $\chif \equiv c S_{\rm f} / G \mf^2$ for its dimensionless spin magnitude.
The black-hole mass sets the time-scale for the dynamics and scales the overall frequency of the signal; as a result, the binary dynamics depend on masses only through the mass-ratio $q \equiv m_2 / m_1$, and the characteristic timescale of the observed ringdown signal is $\tMf \equiv \left(1+z\right) G \mf / c^3$, where $z$ is the cosmological redshift of the source.

\section{The ringdown}
\label{sec:ringdown}

\subsection{Quasinormal modes}
\label{sec:qnms}

A perturbed Kerr black hole with mass $\mf$ and spin $\chif$, as arises in a black-hole merger, can be understood within the framework of black hole perturbation theory \cite{Teukolsky:1973ha,Press:1973zz}.
To linear order and at sufficiently late times, the gravitational-wave emission from such a black hole will be dominated by quasinormal modes of oscillation \cite{Vishveshwara:1970zz,Press:1971wr,Chandrasekhar:1975zza,Detweiler:1980gk,Leaver:1985ax}, with a subdominant polynomial tail \cite{Price:1971fb,Price:1972pw,Leaver:1986gd,Gundlach:1993tp}.
As a result, the complex strain $h \equiv h_{+} - i h_{\times}$, encoding the plus ($+$) and cross (${\times}$) polarizations of the gravitational wave, is well described as a sum of damped sinusoids over some intermediate period of time after the merger and before the tail dominates.
When observed from a fixed viewing angle $(\vartheta, \varphi)$, this takes the form of
\begin{equation} \label{eq:qnms}
    h(t; \vartheta, \varphi) = \sum_{p,\ell,m,n} C_{p\ell m n} \exp\!\left(-i \tilde{\omega}_{p\ell m n} t\right) {}_{-2} S_{p \ell m n}\!\left(\vartheta, \varphi\right),
\end{equation}
for modes with complex-valued amplitudes $C_{p\ell m n}$ referenced at fiducial time $t=0$ and complex-valued frequencies $\tilde{\omega}_{p\ell m n}\equiv 2\pi f_{p\ell m n} - i \gamma_{p\ell m n}$  \cite{Isi:2021iql}; per this definition, $f$ is the oscillation frequency and $\gamma$ is the damping rate, while $\tau \equiv 1/\gamma$ is the damping time.

\begin{figure}[t]
\begin{adjustwidth}{-\extralength}{0cm}
\centering
\includegraphics[width=\linewidth]{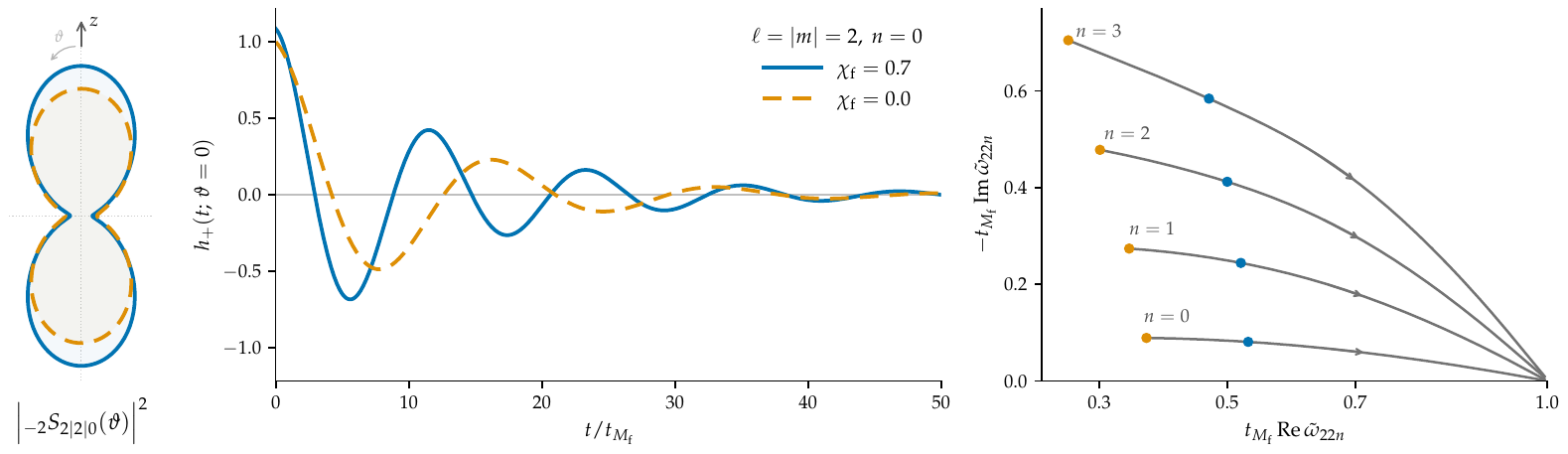}
\caption{Spin dependence of prograde $\ell=|m|=2$ quasinormal modes.
\emph{Left:} meridional sections of the phase-averaged angular power for the prograde $\ell=|m|=2$, $n=0$ mode, comparing $\chif=0.7$ (blue) and $\chif=0$ (orange).
The radius is proportional to $|{}_{-2}S_{2|2|0}(\vartheta)|^2 \equiv |{}_{-2}S_{2+20}(\vartheta)|^2 + |{}_{-2}S_{2-20}(\vartheta)|^2$, as a function of viewing angle $\vartheta$ relative to the spin axis $z$.
At zero spin, the spheroidal harmonics reduce to spin-weighted spherical harmonics.
\emph{Center:} corresponding plus polarization along the spin axis ($\vartheta = 0$) as a function of time in units of $\tMf \equiv \left(1+z\right) G \mf / c^3$, normalized by the zero-spin strain at $t=0$.
\emph{Right:} dimensionless complex-frequency tracks $\tilde{\omega}_{\ell m n} \equiv 2\pi f_{\ell m n} - i \gamma_{\ell m n}$ for prograde $\ell=|m|=2$ and $n=0,1,2,3$ modes as $\chif$ increases from 0 to 1.
Arrows indicate increasing spin; colored points mark $\chif = 0$ and $\chif = 0.7$ as in the other panels. 
Here, higher $n$ leads to higher damping rates and slightly lower frequencies at fixed spin. As $\chif \to 1$, these modes approach undamped sinusoids with frequencies $f_{22n} \to (2\pi \tMf)^{-1}$ \cite{Detweiler:1980gk,Yang:2012pj}.}
\label{fig:ringdown-modes}
\end{adjustwidth}
\end{figure}

The sum over quasinormal modes is indexed as follows.
For a spinning black hole, there are two independent sets of modes labeled by $p$: prograde ($p=+1$) modes, whose wavefronts co-rotate with the hole, and retrograde ($p=-1$) modes, whose wavefronts counter-rotate with the hole \cite{Berti:2005ys,Dhani:2020nik,Li:2021wgz};%
\footnote{This holds for modes with $m \neq 0$, for which $p= \mathrm{sgn}(m\ f_{p\ell m n})$; for $m=0$, the $p=\pm 1$ index maps to the right- versus left-handed polarizations of the mode. For non-spinning black holes, the two $p$ families are degenerate.}
numerical simulations show that typical binary mergers result in subdominant retrograde excitation \cite{Dyer:2025hdt}, so this index is often implicitly taken to be $p=+1$ and omitted.
Each $p$ family is further subdivided into modes with different angular patterns indexed by $(\ell, m)$ corresponding to the spin-weighted spheroidal harmonics ${}_{-2} S_{p \ell m n}(\vartheta, \varphi) \equiv {}_{-2} S_{\ell m}(\chif\, \tMf\, \tilde{\omega}_{p\ell m n}; \vartheta, \varphi)$ \cite{Teukolsky:1973ha}; the $\pm m$ contributions reflect the right- and left-handed polarizations of each $|m|$ mode defined by $\omega_{p\ell m n} = - \omega_{p\ell -m n}^*$.
Finally, for any given $(p, \ell, m)$, there are an infinite number of tones associated with the radial structure of the black hole potential and indexed by $n$; overtones with higher $n$ typically have higher damping rates and slightly lower frequency \cite{Leaver:1985ax}.
For any $(\ell, m)$, the fundamental mode $n = 0$ is the longest-lived mode, the first overtone $n = 1$ is the second-longest-lived mode, and so on (Figure~\ref{fig:ringdown-modes}).

A key result of perturbation theory is that the complex frequencies $\tilde{\omega}_{p\ell m n}$ are determined solely by the mass and spin of the Kerr black hole, such that $\tilde{\omega}_{p\ell m n} \equiv \tilde{\omega}_{p\ell m n}(\mf, \chif)$. 
This mapping can be computed efficiently to high precision using perturbation theory \cite{Leaver:1985ax,Berti:2005ys,Berti:2009kk,Cook:2014cta,Stein:2019mop}, and provides the main path for measuring spin from the ringdown signal.
The mass of the black hole scales the overall timescale of the signal through $\tMf \equiv G \mf /c^3$; for a given mass, spin generally increases the damping time such that modes are longer lived.
Therefore, measurements of a single mode's frequency and damping rate can be translated into constraints on the mass and spin of the black hole \cite{Echeverria:1989hg,Finn:1992wt}.
Figure~\ref{fig:ringdown-modes} illustrates how spin changes the angular emission pattern, time-domain waveform, and complex-frequency spectrum of prograde quadrupolar modes.

On the other hand, the complex amplitudes $C_{p\ell m n}$ depend on the details of the coalescence, which set the initial conditions for the excitation, and their computation lies beyond the scope of linear perturbation theory.
Nevertheless, it is possible to build models for these amplitudes as a function of the binary mass-ratio $q \equiv m_2 / m_1$, spin-vectors $(\vec{\chi}_1, \vec{\chi}_2)$ and eccentricity $e$ by fitting to numerical-relativity simulations, obtaining some function $C_{p\ell m n} = C_{p\ell m n}(q, \vec{\chi}_1, \vec{\chi}_2, e)$.
To the extent that these models are available \cite{Kamaretsos:2011um,Kamaretsos:2012bs,London:2014cma,London:2018gaq,JimenezForteza:2020cve,Cheung:2023vki,MaganaZertuche:2024ajz,Pacilio:2024tdl,Nobili:2025ydt,Anselmo:2025ehx}, they can be used to make inferences about the initial black hole spins from the ringdown signal alone.
Even if perfect amplitude models are not available, symmetry arguments can be used to draw conclusions about the initial spin configuration from the excitation of specific modes or from their polarization structure \cite{Zhu:2023fnf,Khusid:2026rka}.

The quadrupolar symmetry of equal-mass, noneccentric binaries with spins aligned with the orbital angular momentum means that the prograde $(\ell, |m|, n) = (2,2,0)$ mode is the main contributor to such signals at late times, apart from polynomial tails.
By tuning the mass and spin parameters, modes with $\ell=2$ and $n=0$ can be made to take any frequency and damping rate values as long as the quality factor $Q \equiv \pi f / \gamma $ is no less than $\Qmin = 2.1$, which is a constraint imposed by the Kerr model even for a single-damped-sinusoid template \cite{Isi:2021iql}.
After the $n=0$ mode, fits to numerical-relativity simulations of equal-mass, noneccentric systems suggest that the next strongest mode is $n=1$, and that it decays below the fundamental ${\sim}10\,\tMf$ after the peak~\cite{Buonanno:2006ui,London:2014cma,Giesler:2019uxc,Cheung:2023vki,Giesler:2024hcr,Pacilio:2024tdl,MaganaZertuche:2024ajz,Mitman:2025hgy}.
On the other hand, uneven masses may induce contributions from prograde modes with $\ell \geq 3$ \cite{Berti:2007fi,Kamaretsos:2011um,London:2014cma},
while extreme eccentricities could also appreciably excite the $(\ell,m,n)=(2,0,0)$ mode and retrograde modes \cite{Carullo:2024smg}.
Most relevant to this review, spins misaligned with the orbital angular momentum can leave a trace by sourcing $\ell \neq |m|$ modes, like $\ell=2, |m|=1$ or $\ell=2, |m|=0$ \cite{Lim:2019xrb,Hughes:2019zmt,Zhu:2023fnf}, and by imprinting specific polarization patterns \cite{Khusid:2026rka}.

\begin{figure}[t]
\centering
\includegraphics[width=\linewidth]{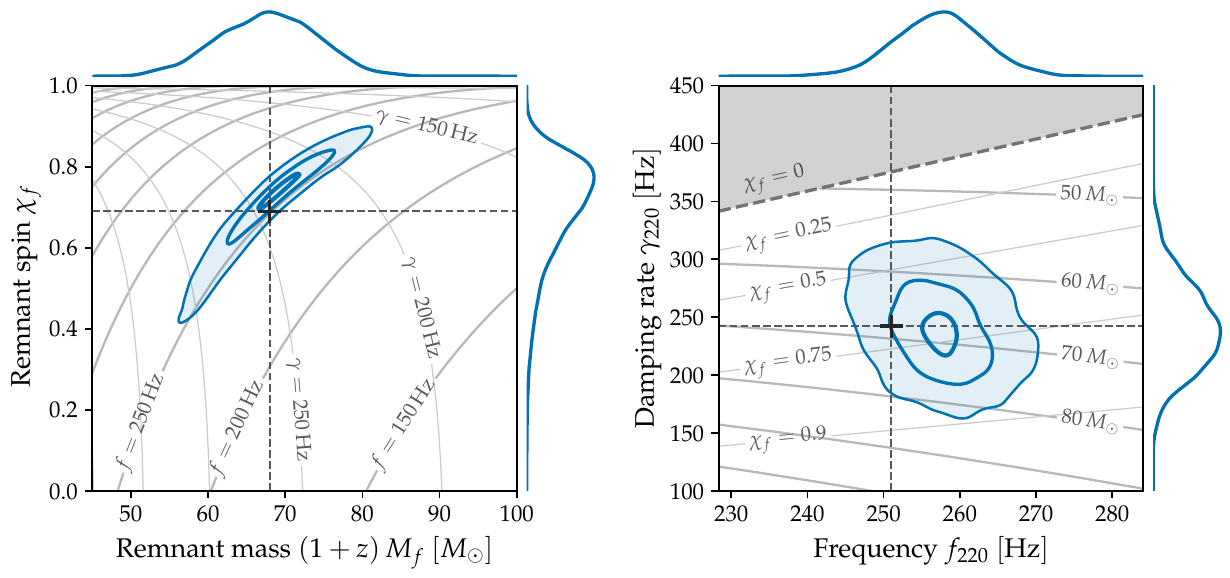}
\caption{Simulated measurement of the prograde $(\ell,|m|,n)=(2,2,0)$ mode of a GW150914-like remnant, adapted from Figure~18 of Ref.~\cite{Isi:2021iql}.
\emph{Left:} joint posterior on the detector-frame remnant mass and spin, with blue contours enclosing 90\%, 50\% and 10\% of the probability mass and marginal distributions along the top and right; gray lines mark contours of constant frequency $f_{220}$ and damping rate $\gamma_{220}$.
\emph{Right:} corresponding posterior on $f_{220}$ and $\gamma_{220}$, with gray lines marking contours of constant mass and spin; points in the shaded region, above the $\chif=0$ line, cannot be produced by this mode for any Kerr black hole ($Q_{220} < \Qmin = 2.1$).
The frequency axis spans a range $2\pi$ times narrower than the damping-rate axis, so that equal lengths along the two represent equal changes in $2\pi f_{220}$ and $\gamma_{220}$.
Crosshairs mark the true values, $(1+z)\mf = 68\,M_\odot$ and $\chif = 0.69$.
The signal contains only this mode and was simulated in the two LIGO detectors at design sensitivity with a network SNR of 14; the prior is uniform in mass and spin.
The mass--spin posterior is elongated along a contour of constant $f_{220}$.}
\label{fig:isofrequency}
\end{figure}

When the signal is dominated by the prograde $(2,2,0)$ mode, the remnant mass and spin measurement takes on a characteristic structure that follows from how well each of the two mode observables is determined.
The Fisher matrix for a single damped sinusoid is nearly diagonal in $2\pi f$ and $\gamma$, with equal variances \cite{Echeverria:1989hg,Finn:1992wt}.
Since $f_{220}$ scales inversely with the mass and grows with the spin at fixed mass, a given frequency can be produced by a one-parameter family of black holes in which heavier remnants spin faster.
The posterior on \mf and \chif therefore stretches along an isocontour of $f_{220}$, resulting in a strong positive correlation between the two parameters; the constraint on the damping rate sets how far the posterior extends along that contour.
Figure~\ref{fig:isofrequency}, adapted from Ref.~\cite{Isi:2021iql}, illustrates this with a simulated measurement of a GW150914-like remnant in which only this mode is present: both $2\pi f_{220}$ and $\gamma_{220}$ are recovered with ${\sim}25\%$ uncertainty at 90\% credibility, and the posterior is roughly diagonal; meanwhile, the mass--spin posterior is highly correlated, elongated along a contour of constant frequency.
Therefore, the precision of a spin measurement based on the fundamental mode alone is limited by the quality factor, which is a function of the spin only; since $Q_{220}$ varies slowly with \chif for slowly spinning black holes and steeply as $\chif \to 1$, such measurements tend to be asymmetric, with a long tail towards low spins.
The detection of additional modes can further narrow the measurement.

\subsection{Beyond linear quasinormal modes}

Equation \eqref{eq:qnms} is valid in the superrest frame of the remnant black hole; additional effects, like memory \cite{Mitman:2024uss} or redshifting and mode-mixing due to remnant recoil, appear for an arbitrary observer, but can be trivially accounted for or are unmeasurable from the ringdown signal alone \cite{MaganaZertuche:2021syq}.
The parameters $\mf$ and $\chif$ determining the frequencies are the asymptotic values of the black hole mass and spin, as they appear in the underlying Kerr metric; if black-hole charge were significant, then it would also affect the complex frequencies \cite{Pani:2013ija,Mark:2014aja,Dias:2015wqa,Dias:2021yju,Dias:2022oqm,Carullo:2021oxn}.

As mentioned above, Eq.~\eqref{eq:qnms} is not complete even to linear order in perturbation theory.
Power law tails \cite{Price:1971fb,Price:1972pw,Leaver:1986gd,Gundlach:1993tp} are theoretically known to dominate at extremely late times but have only been measured in simulations for extremely eccentric systems and are not expected to be relevant to current LIGO-Virgo-KAGRA observations \cite{DeAmicis:2024eoy}.
Additionally, even within linear perturbation theory, the early quasinormal response can exhibit time-dependent effective amplitudes, reflecting the dynamical excitation of the modes as different portions of the initial perturbation contribute causally to the observed signal \cite{Andersson:1996cm,Chavda:2024awq,DeAmicis:2025xuh}.
Relatedly, so-called ``direct waves'' may also contribute at early times \cite{Oshita:2025qmn,Lu:2025vol,Ma:2026hcb,Sun:2026mto,Laeuger:2026nqk,Kankani:2026byb,Cheung:2026gfd,Dyer:2026sox}.
Nevertheless, models that assume purely decaying damped sinusoids fit numerical-relativity simulations self-consistently starting at least as early as $\Delta\tStart \sim 4\,\tMf$ after the peak of the total radiated strain over the sphere ($\sum h_{\ell m}^2$) in a moderately spinning case and
$\Delta\tStart \sim 8\,\tMf$ post-peak in a high-spin case, while extracting accurate remnant parameters even for earlier times \cite{Giesler:2024hcr}.
This suggests that the quasinormal-mode description becomes valid at those times, coinciding with the peak of the gravitational-wave luminosity, although the point at which the model is effectual in describing observed data depends on the \ac{SNR}, since deviations away from Eq.~\eqref{eq:qnms} may not be distinguishable from instrumental noise.

Remaining at linear order in perturbation theory, other representations of the strain are possible besides Eq.~\eqref{eq:qnms}.
In particular, recent studies have put forward the use of ``gray-body factors'' to describe the ringdown signal in the Fourier domain \cite{Oshita:2023cjz,Okabayashi:2024qbz}.
In these models, a source-dependent factor multiplies the complex reflection amplitude of the remnant black hole, which is related to its gray-body factor and is determined by $\mf$ and $\chif$ for each $(\ell, m)$ harmonic.
This representation effectively subsumes the overtone spectrum and other contributions to the linear scattering response, including tails \cite{Rosato:2026moe}.
Constructing a waveform nevertheless requires assumptions about the source-dependent factor, whose form is not known for general binary systems.
Simple phenomenological ansatzes have proven effective in reproducing numerical-relativity waveforms over a range of binary parameters and in extracting the remnant mass and spin from data \cite{Rosato:2025ulx,Rosato:2026apq}.
With such ansatzes, the gray-body factor models have succeeded in representing the $\ell=|m|=2$ harmonic starting from pre-merger frequencies, thus acting before the signal peak without explicitly incorporating any nonlinear effects in the black hole response model.

In spite of the effectiveness of the linear description, higher-order perturbation theory is expected to be relevant at early times, due to the linear modes themselves sourcing quadratic or even cubic quasinormal modes \cite{Ioka:2007ak,Nakano:2007cj,Lagos:2022otp,Redondo-Yuste:2023seq,Ma:2024qcv,Zhu:2024rej,Bucciotti:2024zyp,Bourg:2024jme,Khera:2026lna}.
For instance, radiation-induced changes in the black hole mass and spin arise at second order and produce third-order corrections to the oscillatory ringdown waveform \cite{Sberna:2021eui,May:2024rrg,Zhu:2024dyl,Khera:2026lna}.
Quadratic modes have been identified in numerical-relativity simulations with high confidence, but are approximately one order of magnitude weaker than the dominant linear modes, at least in the equal-mass regime probed by LIGO-Virgo-KAGRA observations \cite{Cheung:2022rbm,Mitman:2022qdl}.
In that regime, quadratic modes appear to be particularly prevalent in the $\ell = 4$ harmonic, but marginal for the dominant $\ell = 2$ harmonic.

The theoretical caveats above translate into uncertainty in the domain of applicability of Eq.~\eqref{eq:qnms}, in other words, the ``ringdown start time.''
Fits to numerical relativity simulations of black hole mergers in the near-equal mass regime suggest that strain expansions in terms of quasinormal modes of the asymptotic remnant become effectual descriptions of the gravitational-wave signal as perceived by a distant observer shortly after merger, as proxied by the time of peak luminosity \cite{Buonanno:2006ui,London:2014cma,Giesler:2019uxc,Cheung:2023vki,Giesler:2024hcr,Pacilio:2024tdl,MaganaZertuche:2024ajz,Mitman:2025hgy}; however, the interpretation of fits near merger remains under debate \cite[e.g.,][]{Bhagwat:2017tkm,Bhagwat:2019dtm,Cook:2020otn,Baibhav:2023clw,Nee:2023osy,Zhu:2023mzv,Clarke:2024lwi};
see Ref.~\cite{Berti:2025hly} for a review.
Nevertheless, most authors seem to agree with a baseline expectation that $n=0$ modes should dominate the observed signal at sufficiently late times, with $n=1$ the next strongest mode and decaying below the fundamental ${\sim}10\,\tMf$ after the peak~\cite{Buonanno:2006ui,London:2014cma,Giesler:2019uxc,Cheung:2023vki,Giesler:2024hcr,Pacilio:2024tdl,MaganaZertuche:2024ajz,Mitman:2025hgy}.
At earlier times, higher overtones, quadratic modes and other effects should come into play; Ref.~\cite{Isi:2021iql} estimates that content beyond $n=1$ would start biasing measurements of \mf and \chif at the signal peak for post-peak \acp{SNR} $\gtrsim 50$.

In practice, considerations about the ringdown start time need to take into account the impact of finite measurement precision due to detector noise \cite{Thrane:2017lqn,Carullo:2018sfu}.
This introduces at least two important effects. 
First, the noise in the detector induces uncertainty about the true time of peak luminosity, which is the typical anchor for theoretical discussions on the validity of Eq.~\eqref{eq:qnms}.
Second, finite precision means that not all of the subtle features that contribute to the merger waveform will be resolvable, so we need only implement a model with enough detail to extract the information we need, keeping the systematic errors below the statistical uncertainty.
As a result, most analyses of LIGO-Virgo-KAGRA data treat Eq.~\eqref{eq:qnms} as an effective model and consider multiple start times and mode combinations, looking for self-consistent solutions and agreement with information from \ac{IMR} analyses.
For the purposes of inferring spins from the ringdown signal, this is often sufficient.

\subsection{Analysis methods}
\label{sec:methods}

A number of techniques have been developed to target the ringdown signal in LIGO-Virgo-KAGRA observations.
The key complication lies in isolating the post-merger data from those that precede it without destroying information or introducing systematic errors.
There are two main approaches:
isolate the data after some fit times $\tStart$ and fit a template equivalent to Eq.~\eqref{eq:qnms};
or build an enhanced \ac{IMR} template with additional degrees of freedom that decouple the ringdown regime from the inspiral.
The former has the advantage of fully decoupling the data, but requires dedicated analysis techniques that differ significantly from the standard LIGO-Virgo-KAGRA analyses; the opposite is true for the latter.

Methods in the first group, which explicitly isolate the ringdown data, are naturally expressed in the time domain, as in the \textsc{ringdown}~\cite{Isi:2019aib,Isi:2021iql,ringdown_code} and \textsc{PyRing}~\cite{Carullo:2019flw,pyring_code} codes, which are regularly used in LIGO-Virgo-KAGRA publications~\cite{LIGOScientific:2020tif,LIGOScientific:2021sio,LIGOScientific:2026wpt,LIGOScientific:2026oim,LIGOScientific:2020iuh,LIGOScientific:2020ufj,LIGOScientific:2025rsn,LIGOScientific:2025rid,LIGOScientific:2025wao,LIGOScientific:2026qqv}.
These codes implement the same stationary Gaussian likelihood with an acyclic covariance matrix encoding the power spectrum of the detector noise and make use of a fixed reference sky location \cite{Isi:2021iql}.
On the other hand, they often differ in how they parameterize the ringdown template, their choices of priors and how they condition the data \cite{Siegel:2024jqd,LIGOScientific:2025rid}; when controlling for all these choices, the two codes yield the same results~\cite{Isi:2023nif,LIGOScientific:2025rid}.
A mathematically equivalent likelihood can be constructed in the frequency domain using ``in-painting'' \cite{Zackay:2019kkv}, as was done within the framework of \textsc{PyCBC Inference} \cite{Biwer:2018osg} in Refs.~\cite{Capano:2021etf,Capano:2022zqm,Kastha:2021chr,Abedi:2023kot,Wang:2023ljx}.
Other methods that analyze an isolated ringdown segment include the $\mathcal{F}$-statistic method \cite{Wang:2024Fstatistic} and simulation-based inference \cite{Crisostomi:2023SBI,Pacilio:2024SBI}.
In all of these setups, the start time $\tStart$ defines the data on which the posterior is to be conditioned, so \tStart is not a parameter that can be measured in the usual Bayesian sense: there simply is no model for the data before \tStart.
To control for this, the analysis is repeated under different values of \tStart, and the results are compared to diagnose the validity of the model~\cite[e.g.,][]{Isi:2022mhy,LIGOScientific:2025rid}.
This results in multiple estimates of the remnant mass and spin.

Methods in the second group handle uncertainty in the start time by prescribing a model for the data before the ringdown and analyzing the entirety of the coalescence.
This can take different forms.
Closest to the methods in the first group, some approaches enhance a template based on Eq.~\eqref{eq:qnms} with a largely independent and flexible model for the data preceding some attachment point that takes the role of $\tStart$.
The flexible pre-ringdown model can be a sine-Gaussian decomposition~\cite{Finch:2021qph,Finch:2022ynt} or an inspiral template \cite{Correia:2023bfn,Correia:2023ipz}.
This approach allows one to measure \tStart, defined as the point where the quasinormal-mode model becomes favored over the sine-Gaussian or inspiral model; the results are thus very sensitive to prior volume effects.
Alternatively, one can impose stronger assumptions by modifying an existing \ac{IMR} template to endow it with additional freedom in the ringdown regime, as is done in the \textsc{pSEOBNR} approach~\cite{Brito:2018rfr,Ghosh:2021mrv,Maggio:2022hre,Pompili:2025cdc}, based on the \textsc{SEOBNR} family of \ac{IMR} templates~\cite{Buonanno:1998gg,Buonanno:2000ef,Bohe:2016gbl,Cotesta:2018fcv,Pompili:2023tna,Ramos-Buades:2023ehm}.
The additional degrees of freedom usually allow the frequency and damping rate of the fundamental mode (but not its amplitude) to float with respect to the rest of the \ac{IMR} template; the resulting constraint on the fundamental mode parameters can be translated into a measurement of the remnant mass and spin.
By construction, however, this measurement learns from the full \ac{IMR} waveform and can be sensitive to the ringdown attachment prescription.

Other methods in the literature are not easily categorized into the above two groups.
Most prominently, the so-called ``rational filter'' approach \cite{Ma:2022wpv,Ma:2023cwe,Ma:2023vvr}, which filters the coalescence data in the frequency domain to remove one or more prescribed quasinormal modes from the ringdown.
For a single complex-frequency component, this is equivalent to subtracting, at each time, the mode amplitude estimated by a maximum-likelihood fit to all subsequent data under the assumption of white Gaussian noise \cite[Appendices in][]{Ma:2023cwe,Cheung:2026gfd}.
Existing implementations filter each detector independently, without imposing interdetector amplitude and phase consistency.
A time-domain likelihood incorporating the detector-noise covariance is evaluated on the filtered data after a chosen start time \tStart; repeating this procedure for multiple assumed masses and spins yields measurements of the remnant parameters.
Another independent method,
\textsc{RingCWB}, fits modes to the waveform reconstructed by \textsc{coherent WaveBurst}~\cite{Klimenko:2015ypf,Drago:2020kic}, using the cumulative signal energy to set the start of a three-cycle window~\cite{Kumar:2026RingCWB,Kumar:2026GW250114}.

Ringdown measurements from any of the methods above are typically compared to the remnant mass and spin values inferred from the entire coalescence using \ac{IMR} waveforms.
Such \ac{IMR} measurements rely on mappings from the pre-merger binary parameters $(m_1, m_2, \vec{\chi}_1, \vec{\chi}_2, e)$ and relevant phase and orientation angles to the remnant mass and spin $(\mf, \vec{\chi}_{\rm f})$.
This can be produced through analytic prescriptions~\cite{Rezzolla:2007rz,Barausse:2009uz,Hofmann:2016yih,Healy:2016lce,Jimenez-Forteza:2016oae} or by training directly on numerical relativity simulations, as in the remnant surrogate \textsc{NRSur7dq4Remnant}~\cite{Varma:2018aht,Varma:2019csw}.
In this way, posteriors on the binary parameters, which are informed by the entire coalescence under the assumptions of some \ac{IMR} approximant, can be turned into a posterior on the remnant mass and spin.
Usually these measurements are much tighter than those derived from the ringdown alone, since they use more data and make stronger assumptions.

For analyses that isolate the ringdown data, \ac{IMR} waveforms are also used to estimate the onset of ringdown by identifying the likely location of the merger peak.
Different authors refer their analysis start times $\Delta \tStart \equiv \tStart - \tRefSymbol$ to different reference times $\tRefSymbol$.
Based on numerical relativity studies like Ref.~\cite{Giesler:2024hcr}, the onset of Eq.~\eqref{eq:qnms} is generally tied to the sky-averaged peak of the gravitational-wave strain, or its luminosity, which is an observer-independent proxy for the merger.
The ``(rotation-)invariant peak'' of the strain can be expressed in terms of the harmonic decomposition $h(t; \vartheta, \varphi) = \sum_{lm} h_{lm}(t)\, {}_{-2}Y_{lm}(\vartheta, \varphi)$ simply as $\tRefSymbol = \mathrm{argmax}_t \left[\sum_{lm} h_{lm}^2(t)\right]$.
Other works adopt viewing-angle-dependent definitions, like the ``polarization peak'' $\tRefSymbol = \mathrm{argmax}_t \left[h^2_+(t; \vartheta, \varphi)+h_\times^2(t; \vartheta, \varphi)\right]$, marginalized over the inclination $\vartheta$ and azimuthal angle $\varphi$; this is not the quantity used in theoretical studies because it depends on extrinsic parameters, not only on the source's dynamics.
Under either definition, the \ac{IMR} analysis can produce a posterior on $\tRefSymbol$, from which a representative value, e.g., the median, can be chosen to define $\Delta \tStart$; this time must be chosen self-consistently across a detector network, which effectively assumes a source sky location \cite{Isi:2021iql}.
Matters are complicated by the fact that different authors handle time discretization differently; selecting the start time after downsampling can induce biases by misaligning the two detectors \cite[e.g.,][]{Isi:2023nif}.

\section{Spin measurements}
\label{sec:measurements}

\subsection{GW150914}

Ringdown measurements of black hole spins began with the first gravitational wave detection, GW150914 \cite{LIGOScientific:2016aoc}.
An \ac{IMR} analysis with the \textsc{NRSur7dq4} surrogate waveform finds that this signal originated in two black holes of source-frame mass $m_1 = 34.6^{+4.5}_{-2.7}\,M_\odot$ and $m_2 = 29.7^{+2.7}_{-4.5}\,M_\odot$ and dimensionless spin magnitude $\chi_1 = 0.26^{+0.47}_{-0.24}$ and $\chi_2 = 0.32^{+0.52}_{-0.29}$, respectively (here and henceforth I cite median and symmetric, equal-tailed 90\% credible intervals unless otherwise noted) \cite{Islam:2025nrs,NRSurCat1:data}.
From this measurement, one can derive detector-frame remnant mass $(1+z)\mf = 67.2^{+2.8}_{-2.6}\,M_\odot$ and spin $\chif = 0.67^{+0.04}_{-0.04}$ through the \textsc{NRSur7dq4Remnant} surrogate~\cite{Varma:2019csw,Islam:2025nrs}; I use this posterior as the \ac{IMR} reference below.
The GW150914 remnant thus likely had a typical spin value of $\chif \sim 0.7$, conforming to the expectation that the remnant spin should be dominated by the orbital angular momentum of the binary before merger~\cite{Buonanno:2007sv,Kesden:2008ga,Pretorius:2005gq,Buonanno:2006ui,Scheel:2008rj}.
Ringdown measurements broadly agree with the \ac{IMR} result, with varying degrees of precision depending on fit time and modeling assumptions.
Some representative remnant fits are summarized in Figure \ref{fig:gw150914-mass-spin}, with technical details collected in Appendix~\ref{app:gw150914-fits}; the list is not exhaustive but represents the breadth of analysis techniques.
I review them below.

Different authors chose different reference times and time-scales to report their measurements.
To uniformize the discussion, I measure each fixed start time at LIGO Hanford from the peak used in the first ringdown analysis, $\tRefSymbol^{\rm H1} = 1126259462.423\,\mathrm{s}$ GPS~\cite{LIGOScientific:2016lio}.
I take a fiducial reference mass $(1 + z)\,\mf = 69\,M_\odot$, a round value within the \ac{IMR} posterior above, corresponding to $\tMf = 0.34\,\mathrm{ms}$.
Using this, I label each analysis by $\Delta\tStart \equiv \tStart^{\rm H1} - \tRefSymbol^{\rm H1}$ in units of $\tMf$.
Relative to this reference time, the posteriors for the Hanford polarization peak are $\Delta t_{\rm peak}= 1.68^{+2.72}_{-3.04}\,\tMf$ for \textsc{IMRPhenomPv2} and $\Delta t_{\rm peak}=1.42^{+2.72}_{-2.94}\,\tMf$ for \textsc{SEOBNRv4ROM} at 90\% credibility~\cite{Isi:2022mhy}.
For reference, I provide the original start-time labels reported in the respective publications in square brackets, as in Figure~\ref{fig:gw150914-mass-spin}.

\subsubsection{Remnant spin}

\begin{figure}[tbp]
\begin{adjustwidth}{-\extralength}{0cm}
\centering
\includegraphics[width=\linewidth]{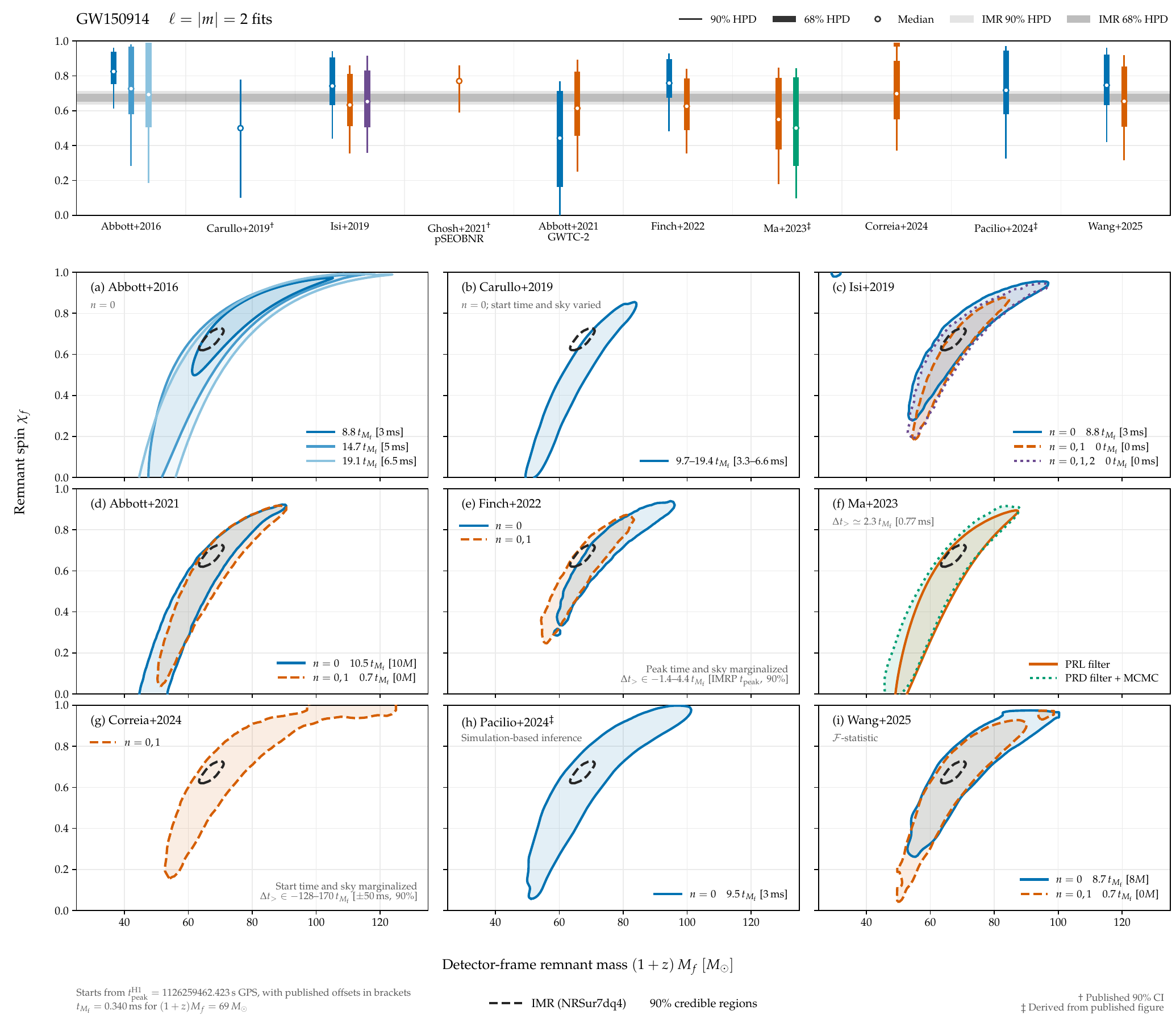}
\caption{GW150914 remnant spin and mass from ringdown analyses in the literature.
\emph{Top:} marginal remnant-spin constraints, grouped by publication.
Open circles mark posterior medians.
Thin and thick bars mark 90\% and 68\% \ac{HPD} intervals, computed from release posteriors where available; a ``$\dagger$'' marks 90\% credible intervals reported in a manuscript, and a ``$\ddagger$'' marks reconstructions from published figures.
Gray bands show the 90\% (light) and 68\% (dark) intervals of the \textsc{NRSur7dq4} \ac{IMR} posterior~\cite{Islam:2025nrs}.
\emph{Bottom:} 90\% joint \ac{HPD} regions in detector-frame mass $(1+z)\mf$ and spin $\chif$.
Each time label gives the nominal Hanford onset relative to $\tRefSymbol^{\rm H1} = 1126259462.423\,\mathrm{s}$ GPS, the reference used in the first ringdown analysis~\cite{LIGOScientific:2016lio}, in units of $\tMf \simeq 0.340\,\mathrm{ms}$ for $(1+z)\mf=69\,M_\odot$. Brackets give each paper's offset from its own reference as originally labeled (Table~\ref{tab:gw150914-fits}).
(a)~The frequency and damping-time posteriors of \citet{LIGOScientific:2016lio} are mapped to the prograde $(2,2,0)$ Kerr mode where possible.
(b)~\citet{Carullo:2019flw} vary the sky position and the start time over the range shown.
(c)~\citet{Isi:2019aib} fit the fundamental at $\Delta\tStart = 8.8\,\tMf$ and included overtones at $\Delta\tStart =0$.
(d)~The GWTC-2 fits~\cite{LIGOScientific:2020tif,LIGOScientific:2025GWTC2Erratum} start at $\Delta\tStart = 10.5\,\tMf$ for $n=0$ and $\Delta\tStart = 0.7\,\tMf$ for $n=0,1$.
(e)~\citet{Finch:2022ynt} marginalize over sky position and over a start time distributed as the \textsc{IMRPhenomPv2}  (``IMRP'') Hanford peak-time posterior, whose 90\% range is shown.
(f)~\citet{Ma:2023cwe,Ma:2023vvr} start both fits $0.77\,\mathrm{ms}$ after the same nominal peak.
(g)~\citet{Correia:2023bfn} marginalize over sky position and over a geocentric start time uniform within $\pm50\,\mathrm{ms}$ of $1126259462.43\,\mathrm{s}$ GPS; the label gives the 90\% range of the resulting prior on the Hanford start time.
(h)~\citet{Pacilio:2024SBI} fit $n=0$ at $\Delta\tStart = 9.5\,\tMf$ using simulation-based inference.
(i)~The $\mathcal{F}$-statistic fits of \citet{Wang:2025Reanalyzing} start at $\Delta\tStart = 8.7\,\tMf$ for $n=0$ and $\Delta\tStart = 0.7\,\tMf$ for $n=0,1$.
Pacilio et al.'s spin intervals are approximated from the published histogram.
Contours in (b), (f), and (h) are taken from the published figures; the others are computed from posterior samples or densities.
The full-\ac{IMR} result of \citet{Ghosh:2021mrv} appears only in the spin panel because mass--spin samples were unavailable.
The black dashed contour in every panel is the same \textsc{NRSur7dq4} \ac{IMR} posterior as in the top panel.}
\label{fig:gw150914-mass-spin}
\end{adjustwidth}
\end{figure}

Shortly after the detection in 2015, \citet{LIGOScientific:2016lio} fit a single damped sinusoid at progressively later times (Figure~\ref{fig:gw150914-mass-spin}a).
The measured frequency and damping rate were consistent with the expectation from the \ac{IMR} waveform starting at $\Delta \tStart = 8.8\,\tMf$~[$3\,\mathrm{ms}$].
The damped-sinusoid result can be translated into a posterior on the remnant mass and spin of a Kerr black hole through the inverse mapping $(\omega_{220}, \gamma_{220}) \rightarrow (\mf, \chif)$, but the mapping is imperfect because only points with quality factor $Q \geq \Qmin \simeq 2.1$ can be produced by a Kerr black hole (Sec.~\ref{sec:qnms}).
At $\Delta\tStart = 8.8\,\tMf$, this procedure discards only  \GWThreeMsExcludedPercent\% of the original posterior volume, but this rises sharply for later start times reaching \GWLatestExcludedPercent\% at $\Delta \tStart = 19.1\,\tMf$.
For $\Delta\tStart = 8.8\,\tMf$, this yields a remnant spin \ac{HPD} interval of $\chif = \GWThreeMsSpin$.
These results were obtained using the Fourier-domain method in Ref.~\cite{Prix:2016T1500618}, which represented a crucial development in the field even if we now understand it to introduce a degree of bias \cite{Isi:2021iql,Berti:2025hly}.

The first explicit fits to a Kerr spectrum were carried out by \citet{Carullo:2019flw} in 2019, parametrizing the mode frequencies and damping rates directly as a function of Kerr remnant mass and spin (Figure \ref{fig:gw150914-mass-spin}b). 
This work considered a variety of prograde and retrograde fundamental-mode combinations with $\ell=2, 3$ and $n=0$, and proposed a procedure for handling start-time uncertainty.
For the $(\ell,m,n)=(2,2,0)$ mode, they considered a range of start times spanning $\Delta\tStart = 9.7$--$19.4\,\tMf$~[$3.3$--$6.6\,\mathrm{ms}$] and obtained $\chif = 0.50^{+0.28}_{-0.40}$~\cite[Table~I]{Carullo:2019flw}.
This was the first use of a time-domain likelihood, but the assumed structure of the covariance matrix meant that similar biases to those in Ref.~\cite{LIGOScientific:2016lio} remained and the time marginalization procedure presented issues \cite{Berti:2025hly}.

The first fits to overtones also came in 2019, spurred by theoretical work in Ref.~\cite{Giesler:2019uxc}.
\citet{Isi:2019aib} started their overtone fits at the fiducial peak, $\Delta\tStart=0$. For the $(\ell = |m|)= (2, 2)$ harmonic they inferred $\chif = 0.63^{+0.19}_{-0.35}$ using $n=0,1$ and $\chif = 0.65^{+0.22}_{-0.35}$ using $n=0,1,2$---no preference could be established between the two models.
A similar analysis yielded $\chif = 0.74^{+0.16}_{-0.40}$ from $n=0$ alone starting at $\Delta\tStart = 8.8\,\tMf$~[$3\,\mathrm{ms}$] (Figure~\ref{fig:gw150914-mass-spin}c).%
\footnote{Ref.~\cite{Cotesta:2022pci} challenged aspects of this analysis, based at least in part on a number of technical errors \cite{Isi:2023nif}; while room remains for different theoretical interpretations of the overtone results \cite{Berti:2025hly}, the discrepancies in question do not affect inferred spin values significantly.}
These measurements were later complemented with a greater range of fit times in Ref.~\cite{Isi:2022mhy}. The higher-sampling-rate analysis of Ref.~\cite{Isi:2023nif} yielded $\chif = \GWIsiTwentyThreeSpin$ for the $n=0,1$ model at $\Delta\tStart=0$, consistent with the initial measurement.
These results made use of a time-domain likelihood but now with an acyclic covariance matrix, introduced in Ref.~\cite{Isi:2019aib}, which resolved biases affecting previous studies.
This is the time-domain technique implemented henceforth in both \textsc{PyRing} and \textsc{ringdown}, including in updated LIGO-Virgo results for GW150914 in Ref.~\cite{LIGOScientific:2020tif,LIGOScientific:2025GWTC2Erratum} (Figure \ref{fig:gw150914-mass-spin}d).

Measurements with enhanced \ac{IMR} templates began in 2021.
Using the \textsc{pSEOBNR} approach, \citet{Ghosh:2021mrv} inferred $\chif = 0.77^{+0.09}_{-0.18}$ from the measured frequency and damping time of the fundamental mode.
As discussed above, this measurement draws on the full \ac{IMR} signal and the assumptions of its parameterized waveform model, and therefore returns a tighter estimate than the ringdown-only measurements discussed so far.
\citet{Finch:2022ynt} presented the first analysis combining a flexible model for the inspiral with an independent model for the ringdown; modeling the inspiral with a sine-Gaussian and the ringdown with a prograde $(\ell,|m|, n)= (2,2,0)$ mode, they obtained $\chif = \GWFinchTwentyTwoSpin$, and $\chif = \GWFinchTwentyTwoOvertoneSpin$ when adding the first overtone ($n=0,1$), marginalized over peak time and sky position (Figure \ref{fig:gw150914-mass-spin}e).
Since both fits start at the peak time, the fundamental-only result is biased toward higher mass and spin, as expected when the overtone is left unmodeled~\cite{Giesler:2019uxc,Finch:2022ynt}.
Using in-painting, \citet{Correia:2023bfn} likewise marginalized over merger time and sky position, obtaining $\chif = \GWCorreiaTwentyFourSpin$ with the $n=0,1$ modes (Figure \ref{fig:gw150914-mass-spin}g).
In a precursor to this study that fixed the start time and sky location, \citet{Wang:2023ljx} obtained $\chif = \GWWangTwentyThreeGatingOvertoneSpin$ for the same $n=0,1$ modes at their reference merger time, $\Delta\tStart = 0.7\,\tMf$~[$0\,\mathrm{ms}$].
A similar analysis was presented earlier in Ref.~\cite{Kastha:2021chr}, but no spin measurement was reported.

Other methods have since been applied to the GW150914 ringdown.
\citet{Ma:2023cwe,Ma:2023vvr} used rational filters at the same nominal start time, $\Delta\tStart \simeq 2.3\,\tMf$~[$0.77\,\mathrm{ms}$] (Figure~\ref{fig:gw150914-mass-spin}f).
The filtered likelihood yielded $\chif = \GWMaTwentyThreeFilterSpin$ \cite{Ma:2023cwe}. Filtering out the $(\ell,|m|,n) = (2,2,1)$ mode and fitting the $n=0$ mode by Markov-chain Monte Carlo yielded $\chif = \GWMaTwentyThreeMCMCSpin$~\cite{Ma:2023vvr}.
This second analysis fixes the overtone-cleaning filter using the \ac{IMR} estimates $(1+z)\mf=68.5\,M_\odot$ and $\chif=0.69$~\cite{Ma:2023vvr}.
\citet{Wang:2025Reanalyzing} used the $\mathcal{F}$-statistic to obtain $\chif = \GWWangTwentyFiveSpin$ from the $(2,2,0)$ mode starting at $\Delta\tStart = 8.7\,\tMf$~[$8M$]. Including the first overtone ($n=0,1$) at $\Delta\tStart = 0.7\,\tMf$~[$0M$], their reference peak, they obtained $\chif = \GWWangTwentyFiveOvertoneSpin$ (Figure~\ref{fig:gw150914-mass-spin}i).
Finally, simulation-based inference has been used to estimate a posterior on the remnant parameters based on time domain data, in a way that is closest to the time-domain analyses discussed at the beginning of this subsection but without sampling the posterior directly.
\citet{Crisostomi:2023SBI} first applied this to a model with $n=0,1$ starting at their reference peak, $\Delta\tStart = 0.7\,\tMf$ [$\tRefSymbol$]. Projecting their calibrated 68\% and 95\% joint mass--spin regions onto spin gives approximately $\chif\in[0.17,0.77]$ and $[0.01,0.85]$, respectively.
\citet{Pacilio:2024SBI} also used simulation-based inference to fit the $(2,2,0)$ mode starting at $\Delta\tStart = 9.5\,\tMf$~[$3\,\mathrm{ms}$]. Their published spin histogram gives $\chif \simeq \GWPacilioTwentyFourSpin$ (Figure~\ref{fig:gw150914-mass-spin}h).
The remnant-spin results quoted in this subsection are tabulated in Appendix \ref{app:gw150914-fits}.

\subsubsection{Component spins}

The post-peak signal can also inform the spins of the progenitor black holes through models that relate the ringdown emission to the binary parameters.
The ringdown measurements of \citet{Isi:2019aib} were subsequently used to test Hawking's area law in Ref.~\cite{Isi:2020AreaLaw}, implicitly establishing consistency of the initial and final black hole spins.
Additionally, starting at $\Delta\tStart=0$, \citet{CalderonBustillo:2021KerrOccam} used the post-peak portion of \textsc{IMRPhenomPv2}~\cite{Hannam:2013oca,Husa:2015iqa,Khan:2015jqa} to infer progenitor masses from GW150914 but found the effective aligned spin $\chi_{\rm eff}$ and individual spin magnitudes to be essentially unconstrained relative to their priors, both with aligned and precessing spins.
The \textsc{TEOBPM} fit of \citet[Table~4]{Gennari:2024Ringdown} started at the median of their Hanford peak-time distribution, $\Delta\tStart = 0.7\,\tMf$ [$0M$]. Using ringdown amplitudes calibrated to numerical relativity, they obtained posteriors for both component spins and reported $\chi_{1,z} = 0.3^{+0.3}_{-0.2}$ for the primary. The equivalent quantity for the secondary was largely unconstrained.
For reference, the LIGO-Virgo IMR posteriors shown in their Fig.~2 give approximately $\chi_{1,z} \simeq 0.01^{+0.33}_{-0.32}$ and $\chi_{2,z} \simeq -0.03^{+0.35}_{-0.43}$, as reconstructed from the plotted distributions.
Here $\chi_{1,z}$ and $\chi_{2,z}$ are the signed dimensionless spin components along the orbital angular momentum; the \textsc{TEOBPM} analysis assumed a quasicircular, nonprecessing binary and fixed the peak time and sky position.

\subsection{GW190521}

GW190521 was the first confident detection dominated by the merger-ringdown, which implied that the source had a high total mass, $M = 150^{+29}_{-17}\,M_\odot$ \cite{LIGOScientific:2020iuh,LIGOScientific:2020ufj}.
This signal structure enables using ringdown analyses to validate \ac{IMR} models, which can exhibit reduced faithfulness to numerical relativity during merger and ringdown~\cite[e.g.,][]{MacUilliam:2024Survey}, and to probe interpretations beyond a vanilla black-hole merger \cite{LIGOScientific:2020ufj}.
An \ac{IMR} analysis with the \textsc{NRSur7dq4} waveform~\cite{Varma:2019csw} concluded that the merging black holes likely had considerable spins, $\chi_1 = 0.69^{+0.27}_{-0.62}$ and $\chi_2 = 0.73^{+0.24}_{-0.64}$; this result also suggested significant spin misalignment with the orbital angular momentum, inferring a precessing spin parameter $\chi_{\rm p} = 0.68^{+0.25}_{-0.37}$ away from the prior \cite{LIGOScientific:2020ufj}.
The same analysis also yielded a high remnant mass $(1+z)\mf = 259^{+22}_{-24}\,M_\odot$ and spin $\chif = 0.72^{+0.09}_{-0.12}$~\cite{GW190521:data}.
The inference of spin misalignment was surprising \cite{Biscoveanu:2021nvg,Olsen:2021qin,Xu:2022zza,Miller:2023ncs}, since its canonical observable is precession-induced amplitude modulations of the inspiral signal \cite{Apostolatos:1994mx,Kidder:1995zr,Schmidt:2010it,Vitale:2014mka,Fairhurst:2019vut,Green:2020ptm}, itself too low frequency to be accessible here.
Hints of precession thus motivated studying whether the ringdown could retain traces of the pre-merger spin misalignment, or if some other mechanism was at play (including, potentially, \ac{IMR} systematics or detector noise).
Figure~\ref{fig:gw190521-mass-spin} presents a selection of ringdown remnant measurements. Table~\ref{tab:gw190521-fits} records their fit conventions and marginal spin intervals.

I measure start times at LIGO Hanford from $\tRefSymbol^{\rm H1}=1242442967.4278\,\mathrm{s}$ GPS, the median time of the peak of the rotation-invariant strain inferred with \textsc{NRSur7dq4} by \citet[Table~I]{Siegel:2023lxl};
the uncertainty in the recovery of this number is $\pm2.9\,\mathrm{ms}$ at 68\% credibility. The original \ac{LVC} reference, based on the line-of-sight polarization peak, lies $2.8\,\mathrm{ms}$ later at Hanford~\cite{LIGOScientific:2020ufj}.
As for GW150914, I quote $\Delta\tStart\equiv\tStart^{\rm H1}-\tRefSymbol^{\rm H1}$ in units of $\tMf = 1.276\,\mathrm{ms}$ for a fiducial detector-frame remnant mass of $259\,M_\odot$; in those units, the uncertainty in the peak reconstruction is $\pm2.3\,\tMf$. Brackets give each paper's offset from its own reference, as originally published. The arrival times at the other detectors depend on the sky position adopted in each analysis.

\subsubsection{Remnant spin}

\begin{figure}[!t]
\begin{adjustwidth}{-\extralength}{0cm}
\centering
\includegraphics[width=\linewidth]{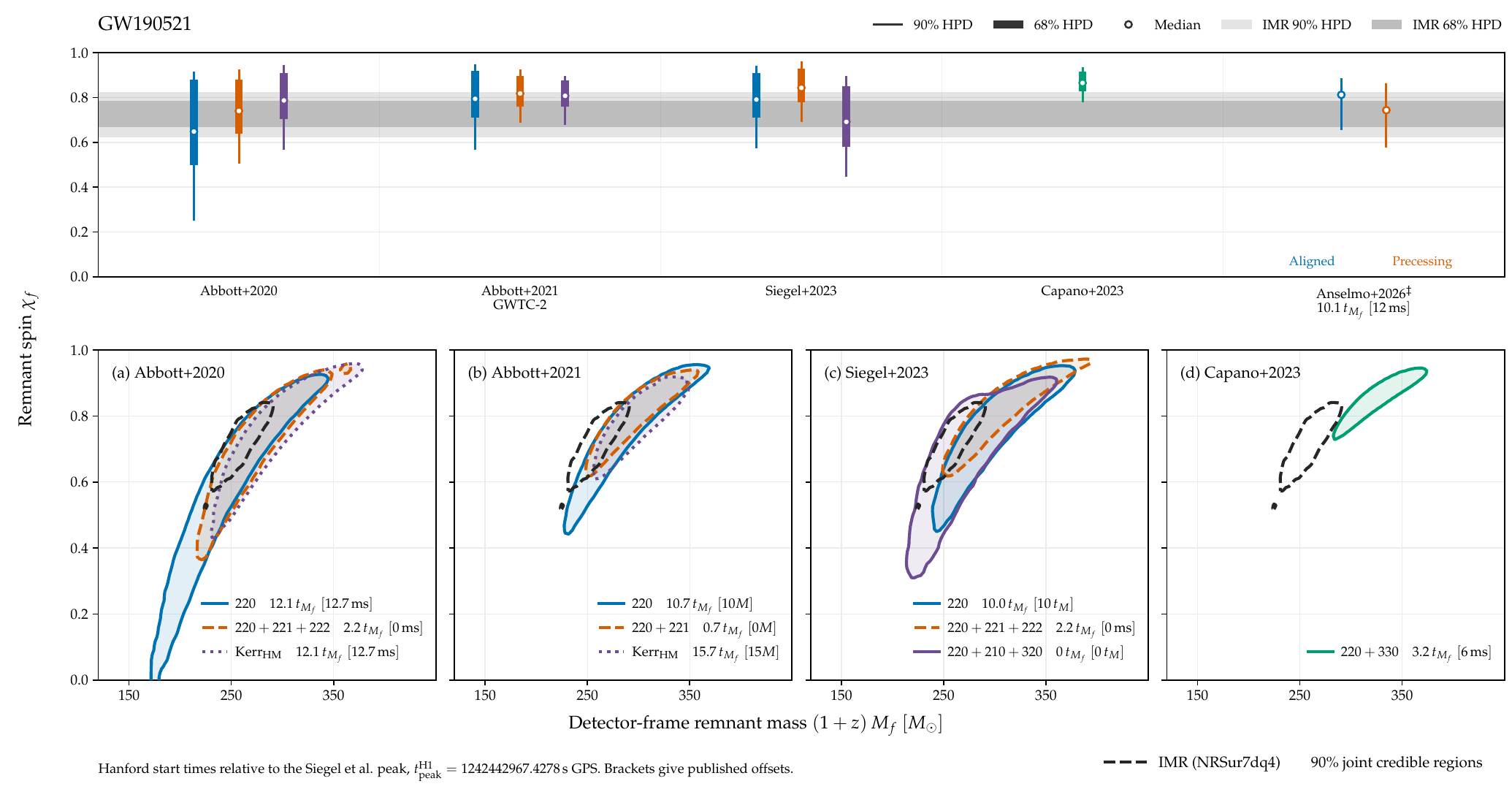}
\caption{GW190521 remnant spin and mass from selected ringdown analyses.
\emph{Top:} marginal remnant-spin constraints, with posterior medians (open circles) and 90\% (thin) and 68\% (thick) \ac{HPD} intervals.
Gray bands show the corresponding 90\% (light) and 68\% (dark) intervals from the \textsc{NRSur7dq4} \ac{IMR} posterior~\cite{GW190521:data}.
A ``$\ddagger$'' marks the aligned (blue) and precessing (orange) models of \citet{Anselmo:2025ehx}, whose medians and symmetric 90\% intervals at $\Delta\tStart=10.1\,\tMf$ [$12\,\mathrm{ms}$] are approximated from the histograms in their Figure~4.
\emph{Bottom:} joint 90\% credible regions in detector-frame mass $(1+z)\mf$ and spin $\chif$. Each time label gives the nominal Hanford onset from the peak of \citet{Siegel:2023lxl}, $\tRefSymbol^{\rm H1} = 1242442967.4278\,\mathrm{s}$ GPS, in units of $\tMf\simeq1.276\,\mathrm{ms}$. Brackets give the published offset from the analysis's own reference. Mode labels denote $(\ell,|m|,n)$.
(a)~\citet{LIGOScientific:2020iuh,LIGOScientific:2020ufj} fit the overtones at the original \ac{LVC} peak and the $220$ and higher-mode models $12.7\,\mathrm{ms}$ later.
(b)~The corrected GWTC-2 fits start at $\Delta\tStart/\tMf=0.7$, $10.7$, and $15.7$ for $220+221$, $220$, and Kerr$_{\rm HM}$, respectively~\cite{LIGOScientific:2020tif,LIGOScientific:2025GWTC2Erratum}.
(c)~\citet{Siegel:2023lxl} use flat amplitude priors. Their overtone comparison uses the \ac{LVC} peak, while their standard $220+210+320$ and $220$ fits start at $\Delta\tStart=0$ and $10.0\,\tMf$, respectively.
(d)~\citet{Capano:2021etf} fit $220+330$ at $\Delta\tStart=3.2\,\tMf$ [$6\,\mathrm{ms}$].
The black dashed contour in every panel is the same \textsc{NRSur7dq4} \ac{IMR} posterior used in the top panel.}
\label{fig:gw190521-mass-spin}
\end{adjustwidth}
\end{figure}

\citet{LIGOScientific:2020iuh,LIGOScientific:2020ufj} reported initial ringdown measurements consistent with its \ac{IMR} inference (Figure \ref{fig:gw190521-mass-spin}a).
For the remnant spin, they inferred $\chif = 0.65^{+0.22}_{-0.48}$ using only the fundamental $(\ell,|m|,n)=(2,2,0)$ mode starting at $\Delta\tStart=12.1\,\tMf$ [$12.7\,\mathrm{ms}$], and $\chif = 0.74^{+0.15}_{-0.30}$ including the $(2,2)$ overtones through $n=2$ starting at their peak, $\Delta\tStart=2.2\,\tMf$ [$0\,\mathrm{ms}$].
A model including fundamental modes through $\ell=4$ with $m=\ell,\ell-1$ and amplitudes and phases calibrated to nonprecessing numerical-relativity simulations yielded $\chif = 0.79^{+0.12}_{-0.30}$ at the same start as the fundamental-only fit. All three measurements appear consistent with the \ac{IMR} inference. The updated GWTC-2 results are shown in Figure~\ref{fig:gw190521-mass-spin}b~\cite{LIGOScientific:2020tif,LIGOScientific:2025GWTC2Erratum}.
However, \citet{Siegel:2023lxl} pointed out that this agreement depends on the amplitude priors. Repeating the $n=0,1,2$ fit at the \ac{LVC} peak ($\Delta\tStart=2.2\,\tMf$) with flat amplitude priors, they found $\chif = \GWSiegelTwentyThreeOvertonesSpin$, less consistent with the \ac{IMR} value (Figure~\ref{fig:gw190521-mass-spin}c).
These and other peculiarities of the result could be attributed to the presence of modes other than $\ell=|m|=2$.

\citet{Siegel:2023lxl} observed that the GW190521 ringdown could be explained self-consistently and in agreement with \textsc{NRSur7dq4} by a model including not only $(\ell, |m|, n) =(2, 2, 0)$, but also $(2, 1, 0)$ and, potentially $(3, 2, 0)$.
That three-mode model starting at their invariant-strain peak ($\Delta\tStart=0$) yields $\chif = \GWSiegelTwentyThreeThreeModeSpin$,
consistent with the \ac{IMR} value.
Moreover, the presence of a loud $(2, 1, 0)$ could be a possible tracer of precession \cite{Zhu:2023fnf}, in agreement with the scenario implied by \textsc{NRSur7dq4}.
However, \citet{Miller:2023ncs} traced the \textsc{NRSur7dq4} precession measurement to the relative strength of a suppressed pre-merger cycle and the subsequent merger cycles.
Their post-merger analysis with \textsc{NRSur7dq4} starting at $\Delta\tStart=19.3\,\tMf$ [$20\,M_{\rm ref}$] yields $(1+z)\mf = \GWMillerTwentyThreePostTwentyRemnantMass\,M_\odot$ and spin $\chif = \GWMillerTwentyThreePostTwentyRemnantSpin$, but no appreciable constraints on the binary component spins (more on this in Sec.~\ref{sec:gw190521-component-spins}).
The $(2,1,0)$ explanation should thus be taken as the interpretation of the ringdown that yields consistency with the \textsc{NRSur7dq4} \ac{IMR} measurement, even if the ringdown data alone cannot rule out alternative interpretations.

Indeed, different interpretations of the GW190521 ringdown content are possible if one is willing to give up consistency with \textsc{NRSur7dq4};
in that case, the inferred spin parameters can be significantly different.
Most notably, \citet{Capano:2021etf} proposed an interpretation of the GW190521 ringdown in terms of the prograde $(\ell, |m|, n) = (2, 2, 0)$ and $(3, 3, 0)$ modes (Figure \ref{fig:gw190521-mass-spin}d).
Their fit starts at $\Delta\tStart=3.2\,\tMf$ [$6\,\mathrm{ms}$], about $4.1\,\mathrm{ms}$ later at Hanford than the $(2,2,0)+(2,1,0)+(3,2,0)$ fit. It yields remnant measurements of $(1+z)\mf = 330^{+30}_{-40}\,M_\odot$ and $\chif = 0.86^{+0.06}_{-0.11}$~\cite{Capano:2021etf}, in strong disagreement with all \ac{IMR} measurements in Ref.~\cite{LIGOScientific:2020ufj}.
On the other hand, there does exist an \ac{IMR} waveform, \textsc{IMRPhenomTPHM} \cite{Estelles:2021gvs}, that yields remnant parameters consistent with Ref.~\cite{Capano:2021etf}; however, this is alone among all \ac{IMR} approximants in supporting such high remnant masses and spins, and there may be reasons to suspect systematic errors \cite{Estelles:2021jnz,Capano:2022zqm,Siegel:2023lxl,Abedi:2023kot}.
\citet{Siegel:2023lxl} attribute the high-frequency content to the $(3, 2, 0)$ mode, as opposed to the $(3, 3, 0)$ mode that \citet{Capano:2021etf} proposed.


\subsubsection{Component spins}
\label{sec:gw190521-component-spins}

As mentioned above, the presence of long-lived modes other than $\ell=|m|=2$ could reveal information about the pre-merger black hole spins.
Ref.~\cite{Siegel:2023lxl} was led to an interpretation in terms of the $(2, 1, 0)$ mode as the most likely modal description that yielded a remnant mass and spin posterior consistent with the \textsc{NRSur7dq4} \ac{IMR} measurement.
The additional fact that a loud $(2, 1, 0)$ could be indicative of precession \cite{Hamilton:2023znn, Zhu:2023fnf} bolstered the self-consistency of the interpretation and provided a potential explanation of the mechanics behind the \textsc{NRSur7dq4} precession measurement.
However, followup investigations by \citet{Miller:2023ncs} determined that, while the presence of a $(2,1,0)$ mode is not ruled out, the \textsc{NRSur7dq4} precession measurement in GW190521 originates not purely in the ringdown.
Yet, simulations do show that had the \ac{SNR} been higher, the ringdown alone would have indeed been sufficient for \textsc{NRSur7dq4} to infer precession \cite{Miller:2025eak}.

Besides the presence of a $(2,1,0)$ or $(2,0,0)$ mode, misaligned spins could be imprinted in the polarization structure of the ringdown signal \cite{Khusid:2026rka}.
Fitting $(2,2,0)+(2,1,0)$, \citet{Khusid:2026rka} found that the polarization is consistent with precessing systems, although the data do not require precession. This agrees with Refs.~\cite{Miller:2023ncs,Siegel:2023lxl}.
Simulations of louder GW190521-like signals showed that this observable could be used to distinguish between aligned and precessing systems in upcoming observations, while assuming too restrictive a polarization model could lead to biases in the inferred remnant mass and spin.

\citet{Anselmo:2025ehx} used a model for the quasinormal-mode amplitudes calibrated to numerical relativity to infer the binary parameters from the ringdown alone and, in particular, compare aligned-spin versus precessing-spin models.
Their fits start at $\Delta\tStart=5.4\,\tMf$ [$6\,\mathrm{ms}$] and $10.1\,\tMf$ [$12\,\mathrm{ms}$], using the same Hanford peak as GWTC-2.
Allowing for precession reduced the inferred primary aligned spin, most noticeably at the later start time, while the secondary aligned spin and both in-plane spin components remained largely unconstrained.
At $\Delta\tStart=10.1\,\tMf$, their released posterior samples yield $\chi_{1,z}=\GWAnselmoTwentyFiveAlignedTwelveMsChiOneZ$ for the aligned model and $\chi_{1,z}=\GWAnselmoTwentyFivePrecessingTwelveMsChiOneZ$ for the precessing model.
At the same start time, their remnant-spin measurements are approximately $\chif=\GWAnselmoTwentyFiveAlignedTwelveMsRemnantSpin$ for the aligned model and $\chif=\GWAnselmoTwentyFivePrecessingTwelveMsRemnantSpin$ for the precessing model, as derived from the plotted histograms in their Figure~4; the precessing model is thus more consistent with the \textsc{NRSur7dq4} inferred remnant parameters (Figure \ref{fig:gw190521-mass-spin} top).
Their model comparison weakly favored aligned spins and provided no compelling evidence for precession from the ringdown alone, consistent with \citet{Miller:2023ncs}.
Finally, using the nonprecessing \textsc{TEOBPM} model, \citet{Gennari:2024Ringdown} inferred a primary aligned spin $\chi_{1,z}=0.4^{+0.3}_{-0.3}$ from the $\ell=|m|=2$ harmonic at $\Delta\tStart=0.7\,\tMf$ [their fiducial peak].

\subsection{GW231123}

In many respects, GW231123~\cite{LIGOScientific:2025rsn} is a more extreme version of GW190521: a merger-ringdown-dominated signal from a heavier binary, with larger inferred component spins; however, it presents its own unique complications.
Combining five quasicircular, precessing \ac{IMR} models with equal weight, \citet{LIGOScientific:2025rsn} inferred a source-frame total mass $M=236^{+30}_{-47}\,M_\odot$ and component spins $\chi_1=0.90^{+0.10}_{-0.19}$ and $\chi_2=0.80^{+0.20}_{-0.52}$; the \ac{IMR}-inferred remnant spin was $\chif=0.84^{+0.08}_{-0.16}$.%
\footnote{The \ac{LVK} spin intervals quoted in this subsection are $90\%$ \ac{HPD} intervals, as specified in the published Tables~2 and~3; the mass intervals are symmetric.}
The final spin measurement depends appreciably on the waveform: \textsc{NRSur7dq4} yields $\chif=0.82^{+0.06}_{-0.11}$, while the median ranges from $\chif = 0.70$ for \textsc{IMRPhenomXPHM} to $\chif = 0.88$ for \textsc{IMRPhenomTPHM} and \textsc{SEOBNRv5PHM}~\cite{LIGOScientific:2025rsn}.
The effective precessing spin is measured away from its prior, $\chi_{\rm p}=0.77^{+0.18}_{-0.19}$ from the combined waveforms, and $\chi_{\rm p}=0.76^{+0.19}_{-0.17}$ from \textsc{NRSur7dq4} alone \cite{LIGOScientific:2025rsn}.
As for GW190521, the ringdown provides an important check on an unusually demanding \ac{IMR} inference.
In fact, the ringdown is arguably even more crucial here given the systematic differences between \ac{IMR} waveforms, which have raised questions about potential instrumental artifacts or the source being eccentric or something else \cite{LIGOScientific:2025rsn,Ray:2025GW231123,Bini:2026kwz,Chandra:2026voe,Jan:2026GW231123,Wang:2026GW231123Eccentricity}.

I measure fixed start times at Hanford from $\tRefSymbol^{\rm H1}=1384782888.604288\,\mathrm{s}$ GPS, the peak of the rotation-invariant strain as inferred by \citet{Siegel:2025xgb}. 
The discovery analysis and \citet{Wang:2025GW231123} use the line-of-sight polarization peak at Hanford, $1384782888.5998\,\mathrm{s}$ GPS. In this case, the polarization peak arrives $4.49\,\mathrm{ms}$ earlier at Hanford than the invariant peak~\cite{LIGOScientific:2025rsn}.
I give $\Delta\tStart\equiv\tStart^{\rm H1}-\tRefSymbol^{\rm H1}$ in units of $\tMf = 1.468\,\mathrm{ms}$ for $(1+z)\mf=298\,M_\odot$, the median of the released \textsc{NRSur7dq4} posterior~\cite{GW231123:data};%
\footnote{\citet{Siegel:2025xgb} instead used $t_M\simeq1.459\,\mathrm{ms}$, corresponding to the median remnant mass, $296.16\,M_\odot$, of an earlier version of the \textsc{NRSur7dq4} posterior.}
brackets give the offsets quoted by each publication.
For context, the arrival time of the invariant peak in that posterior has a standard deviation of $1.6\,\mathrm{ms}$ ($1.1\,\tMf$) at Hanford and $1.4\,\mathrm{ms}$ ($1.0\,\tMf$) at Livingston.

\subsubsection{Remnant spin}

The initial ringdown analysis by \citet{LIGOScientific:2025rsn} found evidence for more than one long-lived damped sinusoid, but did not state a unique mode identification or a precise remnant spin.
It reported evidence for two damped sinusoids with comparable amplitudes and damping times for start times up to $\Delta\tStart\simeq18.9\,\tMf$ [$32.3\,\mathrm{ms}$].
\citet{LIGOScientific:2025rsn} evaluated several possible mode attributions, all including the $(2,2,0)$ plus a secondary mode; out of all options considered for the extra mode, $(3,2,0)$, $(2,1,0)$ and $(2,0,0)$ were found to fit the data best.
Each of those options implies a different remnant: Ref.~\cite{LIGOScientific:2025rsn} reports that the $(2,2,0)+(3,2,0)$ posterior does not overlap the \ac{IMR} estimates, $(2,2,0)+(2,1,0)$ overlaps them only partially, and $(2,2,0)+(2,0,0)$ overlaps them most, with a $(2,0,0)$ amplitude comparable to that of the $(2,2,0)$; all models favor a large remnant mass $(1+z)\mf \gtrsim 200\,M_\odot$.\footnote{\citet{LIGOScientific:2025rsn} did not report or release quantitative ringdown measurements of the GW231123 remnant mass and spin.}
At later times, starting around $\Delta\tStart=24.9\,\tMf$ [$41\,\mathrm{ms}$], the Bayes factors favor a single mode. The single-mode posterior is nevertheless strongly multimodal, and only one branch overlaps the \ac{IMR} expectation for the $(2,2,0)$ mode~\cite{LIGOScientific:2025rsn}.
In fact, from the data release~\cite{GW231123:data}, it appears that a significant fraction of the parameter space favored by those fits is not consistent with \emph{any} $\ell=2$ Kerr mode (Appendix~\ref{app:gw231123-ringdown}).
These results suggest that the only standard-quasinormal-mode interpretation consistent with \ac{IMR} waveforms at the times analyzed is one in which both the $(2,2,0)$ and $(2,0,0)$ modes are significantly excited.

A followup study by \citet{Wang:2025GW231123} advanced the $(2,2,0)+(2,0,0)$ interpretation, using both a time-domain Bayesian analysis and the $\mathcal{F}$-statistic.
At $\Delta\tStart=8.9\,\tMf$ [$12M$], they report strong evidence for the $(2,2,0)+(2,0,0)$ model over the $(2,2,0)$ model. The time-domain method yielded $(1+z)\mf=276.8^{+47.1}_{-71.9}\,M_\odot$ and $\chif=0.77^{+0.11}_{-0.55}$, while the $\mathcal{F}$-statistic yielded $(1+z)\mf=305.6^{+35.7}_{-47.3}\,M_\odot$ and $\chif=0.84^{+0.07}_{-0.14}$---both compatible with the \textsc{NRSur7dq4} \ac{IMR} inference.
The recovered $(2,0,0)$ amplitude is larger than that of the $(2,2,0)$ mode.
This study also finds the $(3,2,0)$ and $(2,1,0)$ modes to be viable, but they single out $(2,0,0)$ largely because the other combinations do not yield remnant posteriors consistent with the \ac{IMR} analysis.
In their study, the preference for a second mode vanishes by $\Delta\tStart\simeq12.9\,\tMf$ [$16M$].
At $\Delta\tStart=14.9\,\tMf$ [$18M$], their single-$(2,2,0)$ fit yields $\chif=0.66^{+0.20}_{-0.45}$ with the time-domain method and $\chif=0.73^{+0.15}_{-0.37}$ with the $\mathcal{F}$-statistic, both consistent with the \ac{IMR} estimates~\cite{Wang:2025GW231123}.

\begin{figure}[tbp]
\begin{adjustwidth}{-\extralength}{0cm}
\centering
\includegraphics[width=\linewidth]{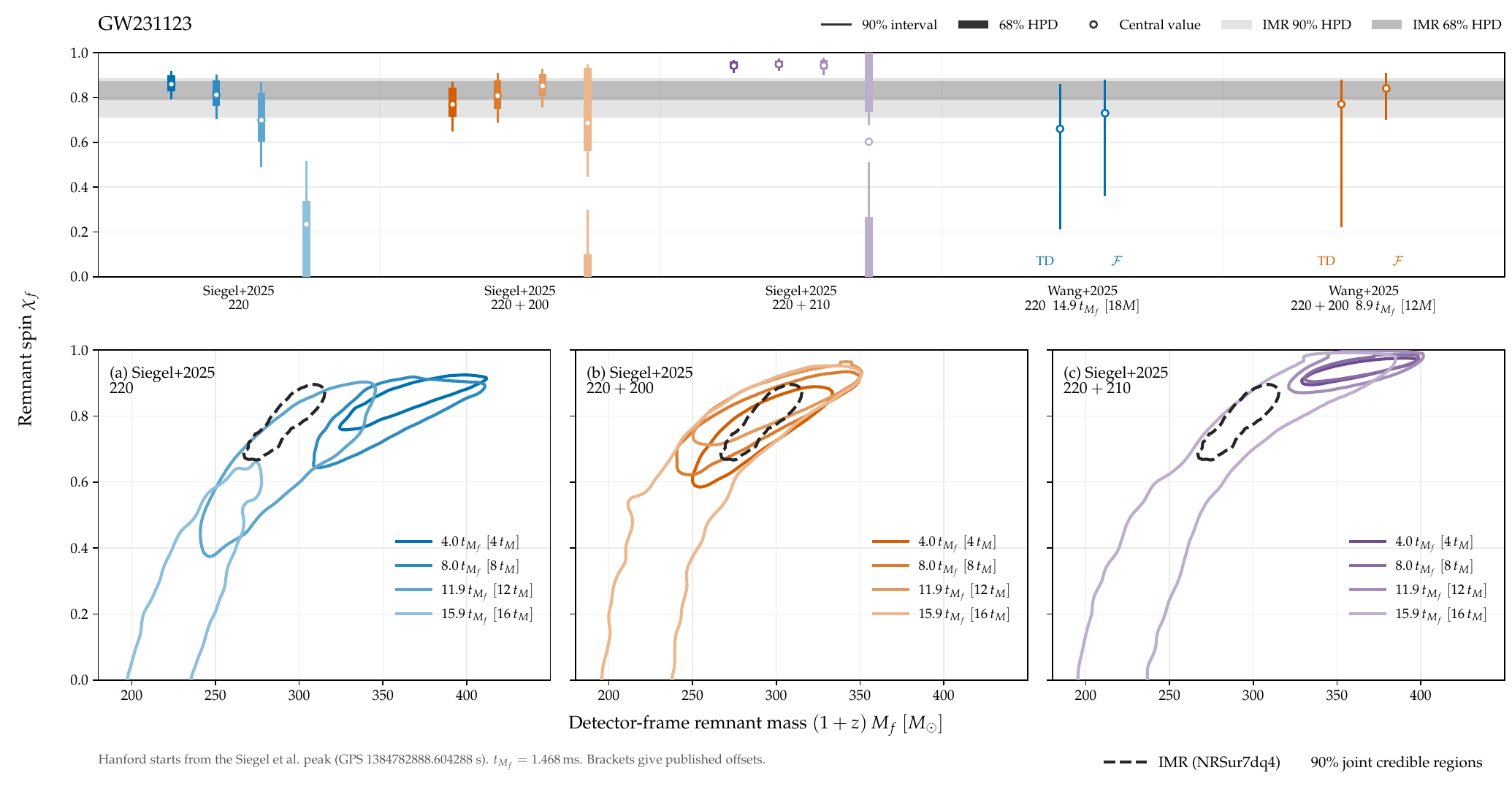}
\caption{GW231123 remnant spin and mass from the one- and two-mode Kerr fits of \citet{Siegel:2025xgb} and \citet{Wang:2025GW231123}.
Times are measured from the Siegel et al.\ rotation-invariant peak at Hanford, $\tRefSymbol^{\rm H1} = 1384782888.604288\,\mathrm{s}$ GPS, in units of $\tMf\simeq1.468\,\mathrm{ms}$ ($298\,M_\odot$). Brackets give each paper's original offset label.
\emph{Top:} marginal remnant-spin constraints for each start time.
The Siegel et al.\ results show posterior medians (open circles) and 90\% (thin) and 68\% (thick) \ac{HPD} intervals.
The Wang et al.\ results show their reported central values and 90\% credible intervals for the time-domain (``TD'', left) and $\mathcal{F}$-statistic (``$\mathcal{F}$'', right) methods, with no 68\% intervals inferred.
Their $220$ and $220+200$ fits start at $\Delta\tStart=14.9\,\tMf$ [$18M$] and $8.9\,\tMf$ [$12M$], respectively.
Gray bands show the corresponding 90\% (light) and 68\% (dark) intervals from the \textsc{NRSur7dq4} \ac{IMR} posterior~\cite{GW231123:data}.
\emph{Bottom:} joint 90\% credible regions in detector-frame mass $(1+z)\mf$ and spin $\chif$ for (a)~$220$ alone, (b)~$220+200$ and (c)~$220+210$, starting at $\Delta\tStart/\tMf=4.0$, $8.0$, $11.9$ and $15.9$ [$4$, $8$, $12$ and $16\,t_M$] (\citealp[Figs.~3 and~4]{Siegel:2025xgb}).
Blue, orange and purple distinguish the three mode combinations, respectively, with lighter shades indicating later start times for the Siegel et al.\ fits in both rows.
The $220+210$ regions at the first three starts reach the $\chif \leq 0.99$ prior bound.
All ringdown contours use the posterior samples of Ref.~\cite{Siegel:2025xgb}, obtained from the authors.
The black dashed contour in all panels is the same \textsc{NRSur7dq4} \ac{IMR} posterior used in the top panel.}
\label{fig:gw231123-mass-spin}
\end{adjustwidth}
\end{figure}

\citet{Siegel:2025xgb} independently found that two modes improve the fit through $\Delta\tStart=13.9\,\tMf$ [$14\,t_M$], about $20.4\,\mathrm{ms}$ after the peak of Refs.~\cite{LIGOScientific:2025rsn,Wang:2025GW231123}. The two studies thus find support for multiple modes over a similar range of Hanford times~\cite{Wang:2025GW231123}.
In Ref.~\cite{Siegel:2025xgb}, the remnant mass and spin inferred from a $(2,2,0)$ mode alone fall steadily as the start is delayed, from $(1+z)\mf \approx 400\,M_\odot$ and $\chif \approx 0.9$ at the peak to values well below the \ac{IMR} estimates by $\Delta\tStart=15.9\,\tMf$ [$16\,t_M$] (Figure~\ref{fig:gw231123-mass-spin}a).
The $(2,2,0)+(2,0,0)$ model overlaps with \textsc{NRSur7dq4} from $\Delta\tStart=4.0\,\tMf$ [$4\,t_M$] onwards (Figure~\ref{fig:gw231123-mass-spin}b). Spin is best constrained at $\Delta\tStart=11.9\,\tMf$ [$12\,t_M$], where \citet{Siegel:2025xgb} find $\chif = 0.85^{+0.06}_{-0.11}$.
At that same start, $(2,2,0)+(2,1,0)$ yields a higher remnant mass and spin (Figure~\ref{fig:gw231123-mass-spin}c), returning $\chif=0.94^{+0.03}_{-0.06}$ and $(1+z)\mf=359^{+27}_{-33}\,M_\odot$.
By the metric in Ref.~\cite{Siegel:2025xgb}, the $(2,2,0)+(2,1,0)$ model fits somewhat better through $\Delta\tStart=8.0\,\tMf$ [$8\,t_M$], but that preference disappears at later times and the resulting remnant parameters are inconsistent with the \ac{IMR} measurement (Table~\ref{tab:gw231123-fits}).
Models pairing $(2,2,0)$ with $(3,2,0)$ fit at least as well as either alternative, but the authors disfavor them because their results vary irregularly with $\Delta\tStart$. By $\Delta\tStart=9.9\,\tMf$ [$10\,t_M$], there is no meaningful goodness-of-fit preference among the $(2,2,0)+(2,0,0)$, $(2,2,0)+(2,1,0)$ and $(2,2,0)+(3,2,0)$ models.
These results support multimode structure while leaving a consequential ambiguity in their interpretation and, therefore, in the remnant-spin measurement---other than the fact that it was likely $\chif \gtrsim 0.6$.

\subsection{Component spins (and caveats)}

The presence of a significant $(2,0,0)$ mode could be a sign of misaligned spins and precession in the inspiral \cite{Zhu:2023fnf}.
However, obtaining such a high $(2,0,0)$ relative amplitude at the detector as inferred by the ringdown measurements \cite{LIGOScientific:2025rsn,Siegel:2025xgb,Wang:2025GW231123}, while not impossible, would require invoking viewing angle effects with a degree of fine-tuning.
Additionally, \citet{LIGOScientific:2025rsn} argued that a significant excitation of the $(2,0,0)$ or $(2,1,0)$ modes is in tension with the spherical-harmonic multipole content of the \textsc{NRSur7dq4} templates, and that the degree of remnant-frame misalignment was likely small;
\citet{Siegel:2025xgb} countered that the harmonic decomposition in question was not expressed in the remnant frame and combines the $\pm m$ harmonics, which can differ strongly for precessing systems, so that a large perceived $(2,0,0)$ quasinormal-mode amplitude cannot be ruled out.

If not for the $(2,0,0)$ possibility, the lack of stable fits that agree with \ac{IMR} waveforms would point to significant systematics or non-Gaussian noise artifacts.
\citet[Fig.~3]{Siegel:2025xgb} recover a nonzero single-mode amplitude at $2\sigma$ through $\Delta\tStart=27.8\,\tMf$ [$28\,t_M$], even as the inferred remnant parameters vary with start time. This leaves three possibilities. Multiple modes may contribute, \ac{IMR} systematics may shift the peak time or mass scale enough to place the fits outside the ringdown regime, or the noise may depart from the Gaussian likelihood.
Similarly, if there are multiple modes at play but not $(2,2,0)$+$(2,0,0)$, then the true remnant parameters are not as \textsc{NRSur7dq4} infers at all, so waveform systematics or nonstandard noise must again be at play.
The fact that the single mode fits appear to favor a part of parameter space that is inaccessible to $\ell=2$ modes may lend credence to this possibility (Appendix \ref{app:gw231123-ringdown}).
The systematics could be caused by mismodeling of the quasicircular case, or because the source is truly not quasicircular---perhaps being eccentric, or not black holes at all.

\citet{Bini:2026kwz} investigated the \ac{IMR} side of this uncertainty with simulated GW231123-like signals and concluded that there is no positive evidence that \textsc{NRSur7dq4} is falling short, even though this cannot be strictly ruled out.
On the other hand, \citet{Ray:2025GW231123} argue that low-amplitude glitches could bias the inferred spin magnitudes toward extremal values.
\citet{Chandra:2026voe} considered the possibility of eccentricity. Adopting the discovery paper's Hanford polarization peak and mass scale, I place their two $(2,2,0)$ fits at approximately $\Delta \tStart = 9\,\tMf$ [$12\,t_M$] and $\Delta\tStart = 17\,\tMf$ [$20\,t_M$]. The earlier fit favors a heavier, more rapidly spinning remnant, in line with the eccentric simulations. The later fit, chosen to lie sufficiently after the strain peak, agrees with \textsc{NRSur7dq4}. The authors regard the eccentric interpretation as speculative.
In both cases the spin is weakly constrained.

\subsection{GW250114}

\begin{figure}[tbp]
\begin{adjustwidth}{-\extralength}{0cm}
\centering
\includegraphics[width=\linewidth]{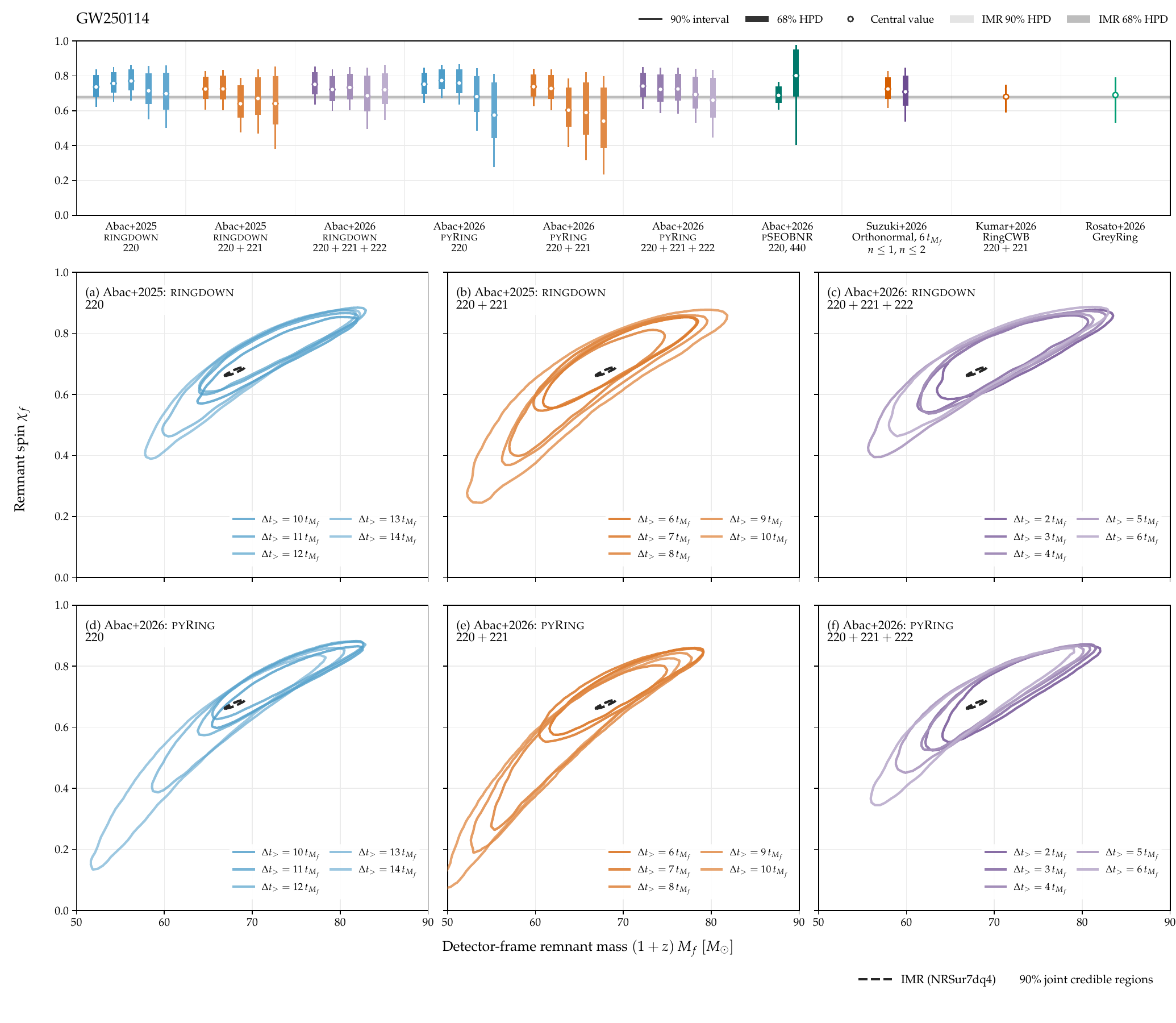}
\caption{GW250114 remnant spin and mass from selected ringdown analyses.
\emph{Top:} marginal spin constraints, with posterior medians (open circles) and 90\% (thin) and 68\% (thick) \ac{HPD} intervals for the \ac{LVK} \textsc{ringdown} and \textsc{PyRing} fits shown below, as well as
\textsc{pSEOBNR} bars showing the remnant spins inferred from the $220$ (green left) and $440$ (green right) complex frequencies in the same full-signal fit~\cite{GW250114:TGRdata}.
Additional results include fits by \citet{Suzuki:2026Orthonormal} to $220+221$ and $220+221+222$ at $\Delta\tStart = 6\,\tMf$ computed from released samples~\cite{Suzuki:2026OrthonormalData}, as well as
published constraints from \textsc{RingCWB}~\cite{Kumar:2026GW250114} and \textsc{GreyRing}~\cite{Rosato:2026apq}.
Gray bands show the 90\% (light) and 68\% (dark) spin \ac{HPD} intervals from the \textsc{NRSur7dq4} \ac{IMR} posterior.
\emph{Mass--spin panels:} joint 90\% credible regions in detector-frame mass $(1+z)\mf$ and spin $\chif$, with $220$, $220+221$, and $220+221+222$ from left to right.
The first row shows \textsc{ringdown} fits from \citet{LIGOScientific:2025rid} for $220$ and $220+221$ and from the companion release of \citet{LIGOScientific:2025wao} for $220+221+222$. The second row shows the companion \textsc{PyRing} fits.
Blue, orange, and purple denote the $220$, $220+221$, and $220+221+222$ models, respectively. For \textsc{ringdown} and \textsc{PyRing}, lighter shades and left-to-right ordering within each top-panel group denote later start times.
These two codes use the reference rotation-invariant strain peak and $\tMf=0.337\,\mathrm{ms}$ for their start times $\Delta\tStart$, each with its own data-conditioning conventions (see Appendix \ref{app:gw250114-fits}).
}
\label{fig:gw250114-mass-spin}
\end{adjustwidth}
\end{figure}

GW250114~\cite{LIGOScientific:2025rid} resembles GW150914, but was observed with a much higher network \ac{SNR} $\sim 80$.
An \ac{IMR} analysis with \textsc{NRSur7dq4} inferred nearly equal source-frame masses, $m_1=33.6^{+1.2}_{-0.8}\,M_\odot$ and $m_2=32.2^{+0.8}_{-1.3}\,M_\odot$, and small component spins, $\chi_1\leq0.24$ and $\chi_2\leq0.26$, with no evidence for precession.
The same analysis predicted a remnant source-frame mass $\mf=62.7^{+1.0}_{-1.1}\,M_\odot$ and spin $\chif=0.68^{+0.01}_{-0.01}$~\cite{LIGOScientific:2025rid}.
As for GW150914, the remnant's angular momentum is supplied primarily by the binary orbit.
The loud signal allows this prediction to be tested directly by independently analyzing the inspiral and ringdown portions with notable precision.
Following the \ac{LVK}, I adopt a reference detector-frame remnant mass $(1+z)\mf=68.409\,M_\odot$, corresponding to $\tMf=0.337\,\mathrm{ms}$, and measure start times from the inferred peak of the rotation-invariant strain amplitude~\cite{LIGOScientific:2025rid,LIGOScientific:2025wao}.
The standard deviation on the reconstructed peak time is $\pm0.22\,\tMf$ \cite[Supplement in][]{LIGOScientific:2025rid}.
Figure~\ref{fig:gw250114-mass-spin} compares selected ringdown measurements with the \textsc{NRSur7dq4} \ac{IMR} prediction.
Table~\ref{tab:gw250114-fits} gives the corresponding spin intervals and fit conventions.

\subsubsection{Remnant spin}

\citet{LIGOScientific:2025rid} identified a late-time ringdown consistent with the prograde $(\ell, |m|, n) = (2,2,0)$ mode starting at $\Delta \tStart \simeq 10.5\, \tMf$ and an earlier contribution compatible with the $(2,2,1)$ overtone starting at $\Delta \tStart \simeq 6\, \tMf$;
a companion paper showed that earlier data was consistent with additional overtones, but their presence or absence could not be unequivocally determined \cite{LIGOScientific:2025wao}.
The \textsc{ringdown} posteriors in the companion data release~\cite{GW250114:TGRdata} yield $\chif = \GWAbacTwentyFiveFundamentalTenSpin$ for the fundamental alone at $\Delta\tStart = 10\,\tMf$,
$\GWAbacTwentyFiveOvertoneSixSpin$ with one overtone at $\Delta\tStart = 6\,\tMf$, and $\GWAbacTwoOvertonesThreeSpin$ with two overtones at $\Delta\tStart = 3\,\tMf$ (medians and $90\%$ \ac{HPD} intervals).
For the same mode sets and nominal start times, the \textsc{PyRing} posteriors in that release yield $\chif = \GWAbacPyRingFundamentalTenSpin$, $\GWAbacPyRingOvertoneSixSpin$, and $\GWAbacPyRingTwoOvertonesThreeSpin$, respectively.
\citet{LIGOScientific:2025wao} also considered other angular harmonics for GW250114.
Their full-signal \textsc{pSEOBNR} fit allowed the frequencies and damping times of the $(2,2,0)$ and $(4,4,0)$ modes to vary simultaneously.
Mapping each mode's complex frequency separately to Kerr mass and spin yields $\chif=\GWAbacPSEOBNRTwoTwoZeroSpin$ from $(2,2,0)$ and $\chif=\GWAbacPSEOBNRFourFourZeroSpin$ from $(4,4,0)$, quoting medians and symmetric $90\%$ credible intervals from the released samples~\cite{GW250114:TGRdata}.
Both estimates are consistent with the \ac{IMR} result, although the $(4,4,0)$ damping time was weakly constrained.
These estimates incorporate a merger model calibrated to numerical relativity.

Follow-up ringdown spin measurements for this event include work by \citet{Suzuki:2026Orthonormal}, who reconsidered the overtone models using an orthonormalized waveform basis;
at $\Delta\tStart = 6\,\tMf$, their released samples give $\chif = \GWSuzukiTwentySixOneOvertoneSpin$ with one overtone and $\chif = \GWSuzukiTwentySixTwoOvertonesSpin$ with two overtones~\cite{Suzuki:2026OrthonormalData}.
Using \textsc{RingCWB} with an overtone template, \citet{Kumar:2026GW250114} obtain $\chif=0.68^{+0.07}_{-0.09}$, including their reported systematic uncertainties and starting approximately $2\,\tMf$ after their signal-amplitude peak.
Using gray-body factors, \citet{Rosato:2026apq} obtained $\chif=0.69^{+0.10}_{-0.16}$ and detector-frame mass $(1+z)\mf=66.9^{+6.1}_{-6.4}\,M_\odot$.
Their model describes the Fourier-domain signal starting from $100\,\mathrm{Hz}$, with a template based on linear perturbation theory that subsumes all tones ($n\geq 0$) of the $\ell = |m| = 2$ harmonic; due to the low starting frequency this template is active well before the peak.

\subsubsection{Component spins}

The area-law test of \citet{LIGOScientific:2025rid} provides an indirect consistency check on the component spins.
In that test, the initial horizon area $\mathcal{A}_i=\mathcal{A}_1+\mathcal{A}_2$ follows from the component masses and spins inferred with \textsc{NRSur7dq4}, allowing for generic precessing spins, using only data that end $40\,\tMtot$ before the peak, where $\tMtot$ is the timescale of the detector-frame total binary mass~\cite{Miller:2023ncs,Miller:2025eak}; the final area $\mathcal{A}_f$ follows from the remnant mass and spin inferred from the $(2,2,0)$ mode alone at $\Delta\tStart=10.5\,\tMf$, so the merger itself is excluded from both analyses.
Besides establishing $\mathcal{A}_f>\mathcal{A}_i$ at the $4.4\sigma$ level, the measured fractional increase $(\mathcal{A}_f-\mathcal{A}_i)/\mathcal{A}_i$ agrees with the expectation from the full-signal \ac{IMR} analysis, as does each area individually, across the range of truncation and start times explored.
Since general relativity determines the remnant, and hence the area increase, from the binary parameters, this agreement implies that the binary inferred from the inspiral and the remnant inferred from the ringdown are mutually consistent, despite coming from disjoint segments of data.
The GW250114 ringdown is therefore consistent with the nearly equal-mass, low-spin, nonprecessing binary inferred from the full signal.
This is a statement of consistency rather than an independent constraint: the quasinormal-mode fits measure only the remnant mass and spin, and since the Kerr area scales as $m^2\big(1+\sqrt{1-\chi^2}\big)$, it varies by less than $2\%$ for $\chi\leq0.26$, so the initial area is set mostly by the masses.

\subsection{Other events}

\begin{figure}[tbp]
\begin{adjustwidth}{-\extralength}{0cm}
\centering
\includegraphics[width=\linewidth]{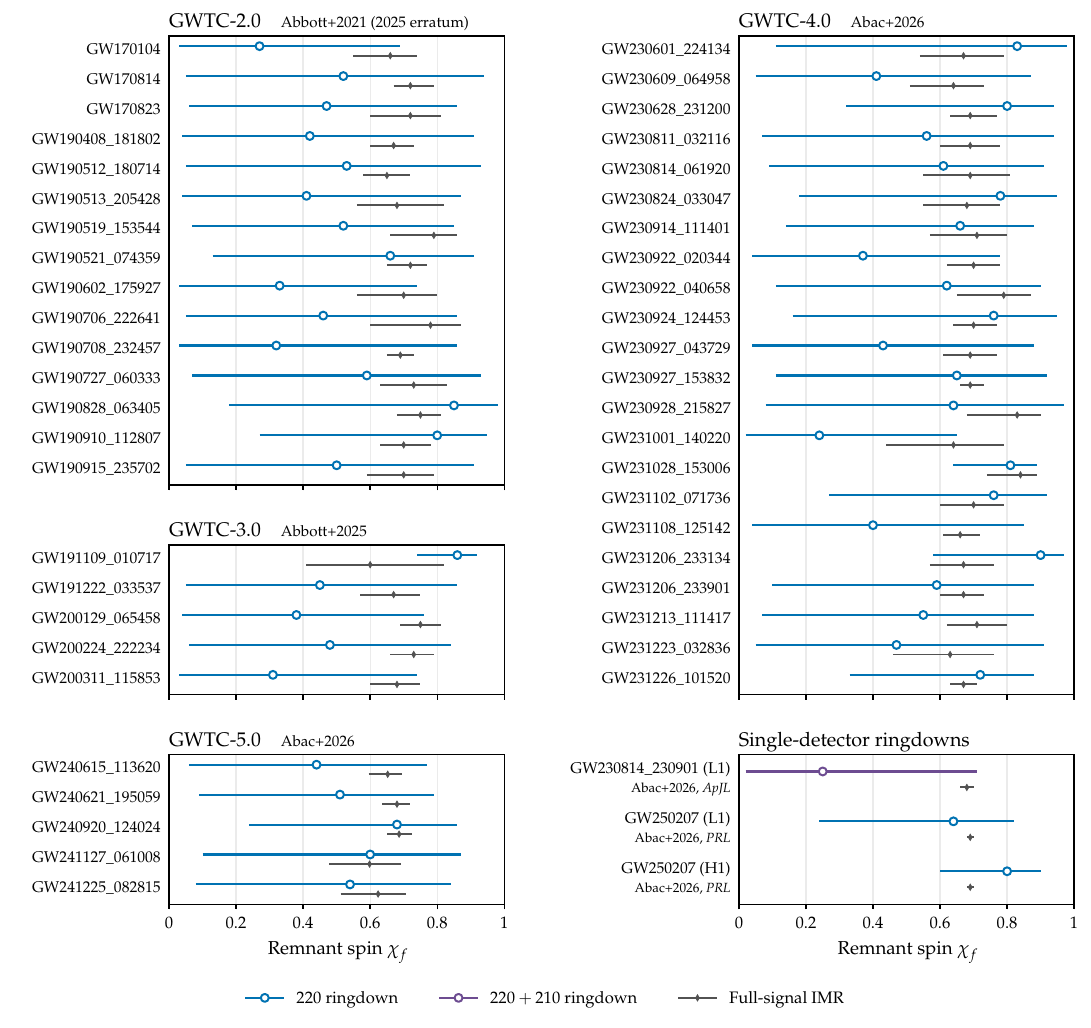}
\caption{Remnant spin from the ringdown and from the full signal. For each event, the open circle marks the median of the post-peak Kerr fit and the gray diamond below it marks the median of the full-signal \ac{IMR} prediction. Both bars span symmetric 90\% intervals.
The catalog panels show $220$-only fits (blue) starting nominally $\Delta \tStart = 10\,\tMf$ after each analysis's reference peak~\cite{LIGOScientific:2020tif,LIGOScientific:2025GWTC2Erratum,LIGOScientific:2021sio,LIGOScientific:2026wpt,LIGOScientific:2026oim,GWTC5:TGRdata}. The \ac{IMR} intervals come from the corresponding ringdown tables for GWTC-2.0 through GWTC-4.0 and from the \textsc{NRSur7dq4} catalog posteriors for GWTC-5.0~\cite{GWTC5:PEdata}. Glitches affected the GW191109\_010717 measurement.
For GW230814\_230901, the Livingston (L1) interval comes from the $220+210$ fit (purple) at $\Delta \tStart = 10\,\tMf$~\cite{LVK:GW230814,GW230814:data}.
For GW250207, calibration uncertainty at Hanford (H1) motivated separate $220$ fits at $\Delta \tStart = 8\,\tMf$. Both share the network \ac{IMR} estimate $\chif=0.69\pm0.01$, obtained with a wide prior on the Hanford calibration uncertainty. GW240925 had insufficient post-peak power to constrain $\chif$~\cite{LIGOScientific:2026qqv,GW240925GW250207:data}.}
\label{fig:other-events-spin}
\end{adjustwidth}
\end{figure}

Most other events provide uninformative or only weakly informative spin constraints.
Figure~\ref{fig:other-events-spin} compares post-peak spin measurements with full-signal \ac{IMR} predictions for 49 additional mergers studied by the \ac{LVK} collaboration.
The GWTC-2.0 LIGO-Virgo and GWTC-3.0 \ac{LVK} tests-of-GR papers report remnant spins for 20 of these mergers, mostly with broad uncertainties~\cite{LIGOScientific:2020tif,LIGOScientific:2025GWTC2Erratum,LIGOScientific:2021sio}.
The $(2,2,0)+(2,2,1)$ fit from the peak of GW190521\_074359, the second merger on that date, gives $\chif=0.72^{+0.16}_{-0.33}$.
GW191109\_010717 gives a tighter $(2,2,0)$ measurement at $\Delta \tStart = 10\,\tMf$, $\chif=0.86^{+0.06}_{-0.12}$. Glitches overlapped the signal in both detectors, prompting its exclusion from the combined ringdown tests~\cite{LIGOScientific:2021sio}.

For GWTC-4.0, \ac{LVK} reported \textsc{pyRing} remnant spins for 22 mergers and released aligned component-spin samples from its NR-calibrated post-peak fits. For GW231028\_153006, the $(2,2,0)$ fit at $\Delta \tStart = 10\,\tMf$ gives $\chif=0.81^{+0.08}_{-0.17}$. Adding $(2,0,0)$ broadens the result to $0.64^{+0.25}_{-0.43}$ with negligible change in the evidence. A rational filter favored $(2,2,1)$ only within $\Delta\tStart = 2\,\tMf$ of the inferred peak, well inside the peak-time uncertainty~\cite{LIGOScientific:2026wpt,GWTC4:remnantdata}.
For the Livingston-only event GW230814\_230901, \ac{LVK} inferred $\chif=0.25^{+0.46}_{-0.23}$, computed from the released $(2,2,0)+(2,1,0)$ fit at $\Delta \tStart = 10\,\tMf$. Detector noise could reproduce the short damping time that favored low spins, and the data did not favor a second mode~\cite{LVK:GW230814,GW230814:data}.

In GWTC-5.0, late-time $(2,2,0)$ fits to five additional mergers agree with their \ac{IMR} predictions. GW240621\_195059 showed early power consistent with $(2,2,1)$, although noise complicated its identification. Released posteriors give $\chif=0.62^{+0.19}_{-0.31}$ for $(2,2,0)+(2,2,1)$ at $\Delta \tStart = 2\,\tMf$ and $0.51^{+0.28}_{-0.42}$ for $(2,2,0)$ alone at $\Delta \tStart = 10\,\tMf$~\cite{LIGOScientific:2026oim,GWTC5:TGRdata}.
The catalogs also tabulate spins inferred from the complex $(2,2,0)$ frequency in full-signal \textsc{pSEOBNR} fits~\cite{LIGOScientific:2021sio,LIGOScientific:2026wpt,LIGOScientific:2026oim}.
A few other events were the subject of dedicated ringdown analyses.
GW240925 had too little post-peak power to constrain the spin. For GW250207, calibration uncertainty at Hanford motivated separate detector fits~\cite{LIGOScientific:2026qqv}.
The released $(2,2,0)$ posteriors at $\Delta \tStart = 8\,\tMf$ give $\chif=0.64^{+0.18}_{-0.40}$ at Livingston and $0.80^{+0.10}_{-0.20}$ at Hanford. The Livingston frequency and damping time agree with the \ac{IMR} prediction, while Hanford favors a lower frequency and longer damping time~\cite{LIGOScientific:2026qqv,GW240925GW250207:data}.
Unlike the \ac{IMR} analysis, which used a wide prior on the Hanford calibration uncertainty, the ringdown fits do not marginalize over calibration, which is understood to explain the Hanford discrepancy~\cite{Nathan:2026zjx,Dzingeleski:2026emj}.

\section{Conclusions}
\label{sec:conclusion}

Translating black-hole quasinormal-mode frequencies into masses and spins relies on the mapping from the parameters of a Kerr black hole to the predicted ringdown spectrum. 
Therefore, measuring spins with ringdowns requires identifying \emph{which} quasinormal modes may be contributing to a given signal.
In principle, there are infinitely many such modes for any given Kerr black hole, and tuning the black hole parameters can make any mode match almost any observed frequency and damping rate, with few constraints (e.g., for $\ell =2$ fundamental modes, the quality factor must be greater than $\Qmin = 2.1$).
But the task is not hopeless: with a few reasonable assumptions about the source, the space of possible modes is greatly reduced.
In the case of black hole mergers in the LIGO-Virgo-KAGRA regime, there are only a handful of likely relevant options, including prograde $(\ell, |m|, n)=(2,2,0)$, $(2,2,1)$, $(2,1,0)$, $(2,0,0)$, $(3,3,0)$, and $(3,2,0)$.
With those constraints, one can often find a self-consistent description of the observed ringdown data over time and infer the implied black hole spin and mass; additionally, the specific mode content can be used to infer something about the binary component spins.
This was the case for GW150914, GW250114 and, perhaps, GW190521; other cases are more challenging, like GW231123, where the mode content and interpretation are difficult to reconcile.
Uncertainty about the start of the ringdown regime, as well as modeling systematics and noise transients, further complicate the picture.

In this review, I have covered the most salient instances of ringdown measurements, with a focus on what they imply for black hole spins, up to and including the fifth LIGO-Virgo-KAGRA transient catalog, GWTC-5.0.
I have also covered the fundamentals behind the theory and practice of ringdown measurements, and how they may differ from other gravitational-wave inferences of spin.
Besides the exceptional events mentioned above, I briefly summarized observations of other events whose ringdowns have been analyzed, although most are only weakly informative.
All these measurements have helped the community refine our understanding and tools.
As the detectors continue to improve, we are certain to see much richer phenomenology that allows us to learn more about black holes and their spins with ringdowns.

\vspace{6pt} 





\funding{M.I. is supported by the Simons Foundation.}

\dataavailability{The event and catalog data releases are cited alongside the measurements, including those for GW150914, GW190521, GW231123, and GW250114~\cite{NRSurCat1:data,GW190521:data,GW231123:data,GW250114:data,GW250114:TGRdata}.
Appendices~\ref{app:gw150914-fits}--\ref{app:gw250114-fits} list the spin estimates and their sources.
The GW150914 overtone samples of Ref.~\cite{Isi:2019aib} come from the authors' archive.
For GW231123, \citet{Siegel:2025xgb} supplied the ringdown posterior samples used here. Their public release includes two example chains~\cite{Siegel:2025GW231123Data}.}


%
%
\useofartificialintelligence{Large language models GPT-6 Astra by OpenAI and Opus 5.5 by Anthropic facilitated plotting and tabulation.}

\acknowledgments{
  This material is based upon work supported by NSF's LIGO Laboratory which is a major facility fully funded by the National Science Foundation. LIGO was constructed by the California Institute of Technology and Massachusetts Institute of Technology with funding from the National Science Foundation and operates under cooperative agreement PHY-0757058. This paper carries LIGO document number LIGO-P2600651.
}

\conflictsofinterest{The author declares no conflicts of interest. The funders had no role in the collection, analyses, or interpretation of data; in the writing of the manuscript; or in the decision to publish the~results.} 


\clearpage
\appendixtitles{yes}
\appendixstart
\appendix
\section{GW150914 fit conventions and spin intervals}
\label{app:gw150914-fits}

\begin{table}[H]
\begin{adjustwidth}{-\extralength}{0cm}
\caption{Reference settings and remnant spins for the GW150914 fits in Figure~\ref{fig:gw150914-mass-spin} and the text.
The first three time columns give the nominal reference epochs at the geocenter, Hanford (H1), and Livingston (L1) as GPS offsets from $1126259462\,\mathrm{s}$. Angles are in radians.
\fitOnsetCaption{} This review uses $\tRefSymbol^{\rm H1} = 1126259462.423\,\mathrm{s}$ GPS and $\tMf = 0.340\,\mathrm{ms}$ for a $69\,M_\odot$ detector-frame remnant.
For marginalized start times and the \ac{IMR} reference, the onset columns give the ranges described below.
``$\centerdot$'' denotes a marginalized parameter, ``--'' a quantity not used as a fixed parameter, and ``n.r.''\ a value not explicitly reported.
Mode labels denote $(\ell,|m|,n)$.
Spin entries give medians and symmetric 90\% intervals unless otherwise marked. A ``$\dagger$'' marks published intervals, ``$\simeq$'' marks reconstructed spins and, in the time columns, epochs and onsets propagated from rounded published values, and a ``$\ddagger$'' marks the projections of Crisostomi et al.'s calibrated 68\% and 95\% joint mass--spin regions.}
\label{tab:gw150914-fits}
\centering
\begingroup
\fitTableStyle
\renewcommand{\arraystretch}{1.03}
\begin{fitSettingsTable}
Abbott et al. (2016) & -- & $0.423000$ & $0.416000$ & -- & -- & -- \\
Carullo et al. (2019) & -- & $0.423000$ & -- & $\centerdot$ & $\centerdot$ & $\centerdot$ \\
Isi et al. (2019) & -- & $0.423000$ & $0.416000$ & $1.95$ & $-1.27$ & $0.82$ \\
Ghosh et al. (2021) & -- & -- & -- & $\centerdot$ & $\centerdot$ & $\centerdot$ \\
Abbott et al. (2021) & $0.412823$ & $0.423227$ & $0.416291$ & $1.15788$ & $-1.19108$ & $\centerdot$ \\
Finch \& Moore (2022) & -- & $0.423000$ & -- & $\centerdot$ & $\centerdot$ & $\centerdot$ \\
Isi \& Farr (2023) & $0.408315$ & $0.423000$ & $0.416016$ & $1.95$ & $-1.27$ & $0.82$ \\
Ma et al. (2023, PRL) & $0.408315$ & $0.423000$ & $0.416016$ & $1.95$ & $-1.27$ & -- \\
Ma et al. (2023, PRD) & $0.4083$ & $\simeq0.4230$ & $\simeq0.4160$ & $1.95$ & $-1.27$ & n.r. \\
Crisostomi et al. (2023) & $0.408545$ & $0.423230$ & $0.416246$ & $1.95$ & $-1.27$ & $0.82$ \\
Correia et al. (2024) & $0.407797$ & $0.423701$ & $0.416674$ & $\centerdot$ & $\centerdot$ & $\centerdot$ \\
Pacilio et al. (2024) & $0.408545$ & $0.423230$ & $0.416246$ & $1.95$ & $-1.27$ & $0.82$ \\
Wang et al. (2025, gating) & $0.408555$ & $0.423240$ & $0.416256$ & $1.95$ & $-1.27$ & $0.82$ \\
Wang et al. (2025) & $0.408545$ & $0.423230$ & $0.416245$ & $1.95$ & $-1.27$ & $0.82$ \\
\end{fitSettingsTable}
\begin{fitResultsTable}
Analysis & Modes & \fitOnsetHeaders & $\chif$ \\
\midrule
Abbott et al. (2016)~\cite{LIGOScientific:2016lio} & $220$ & $3$ & $[3\,\mathrm{ms}]$ & $8.8$ & $0.82^{+0.11}_{-0.30}$ \\
 & $220$ & $5$ & $[5\,\mathrm{ms}]$ & $14.7$ & $0.73^{+0.22}_{-0.56}$ \\
 & $220$ & $6.5$ & $[6.5\,\mathrm{ms}]$ & $19.1$ & $0.69^{+0.27}_{-0.60}$ \\
\addlinespace[1.5pt]
Carullo et al. (2019)~\cite{Carullo:2019flw} & $220$ & $3.3\mbox{--}6.6$ & $[3.3\mbox{--}6.6\,\mathrm{ms}]$ & $9.7\mbox{--}19.4$ & $0.50^{+0.28}_{-0.40}$\textsuperscript{$\dagger$} \\
\addlinespace[1.5pt]
Isi et al. (2019)~\cite{Isi:2019aib} & $220$ & $3$ & $[3\,\mathrm{ms}]$ & $8.8$ & $0.74^{+0.16}_{-0.40}$ \\
 & $220+221$ & $0$ & $[0\,\mathrm{ms}]$ & $0$ & $0.63^{+0.19}_{-0.35}$ \\
 & $220+221+222$ & $0$ & $[0\,\mathrm{ms}]$ & $0$ & $0.65^{+0.22}_{-0.35}$ \\
\addlinespace[1.5pt]
Ghosh et al. (2021)~\cite{Ghosh:2021mrv} & $220\;(\mathrm{pSEOB})$ & -- & -- & -- & $0.77^{+0.09}_{-0.18}$\textsuperscript{$\dagger$} \\
\addlinespace[1.5pt]
Abbott et al. (2021)~\cite{LIGOScientific:2020tif,LIGOScientific:2025GWTC2Erratum} & $220$ & $3.346$ & $[10M]$ & $10.5$ & $0.44^{+0.39}_{-0.39}$ \\
 & $220+221$ & $0$ & $[0M]$ & $0.7$ & $0.61^{+0.24}_{-0.43}$ \\
\addlinespace[1.5pt]
Finch \& Moore (2022)~\cite{Finch:2022ynt} & $220$ & $-0.461\mbox{--}1.496$ & $[\mathrm{IMRP}\ t_{\rm peak},\ 90\%]$ & $-1.4\mbox{--}4.4$ & $0.76^{+0.13}_{-0.40}$ \\
 & $220+221$ & $-0.461\mbox{--}1.496$ & $[\mathrm{IMRP}\ t_{\rm peak},\ 90\%]$ & $-1.4\mbox{--}4.4$ & $0.63^{+0.18}_{-0.31}$ \\
\addlinespace[1.5pt]
Isi \& Farr (2023)~\cite{Isi:2023nif} & $220+221$ & $0$ & $[0M]$ & $0$ & $0.67^{+0.18}_{-0.33}$ \\
\addlinespace[1.5pt]
Ma et al. (2023, PRL)~\cite{Ma:2023cwe} & $220+221$ & $0.77$ & $[0.77\,\mathrm{ms}]$ & $\simeq 2.3$ & $\simeq 0.55^{+0.26}_{-0.42}$ \\
\addlinespace[1.5pt]
Ma et al. (2023, PRD)~\cite{Ma:2023vvr} & $220\;(221\ \mathrm{cleaned})$ & $0.77$ & $[0.77\,\mathrm{ms}]$ & $\simeq 2.3$ & $\simeq 0.50^{+0.34}_{-0.41}$ \\
\addlinespace[1.5pt]
Crisostomi et al. (2023)~\cite{Crisostomi:2023SBI} & $220+221\;(\mathrm{SBI})$ & $0$ & $[t_{\rm peak}]$ & $0.7$ & $\simeq \substack{{[0.17,0.77]\ (68\%)}\\{[0.01,0.85]\ (95\%)}}$\textsuperscript{$\ddagger$} \\
\addlinespace[1.5pt]
Correia et al. (2024)~\cite{Correia:2023bfn} & $220+221$ & $-44\mbox{--}57$ & $[\pm 50\,\mathrm{ms},\ 90\%]$ & $-128\mbox{--}170$\textsuperscript{$\ast$} & $0.70^{+0.25}_{-0.47}$ \\
\addlinespace[1.5pt]
Pacilio et al. (2024)~\cite{Pacilio:2024SBI} & $220\;(\mathrm{SBI})$ & $3$ & $[3\,\mathrm{ms}]$ & $9.5$ & $\simeq 0.72^{+0.21}_{-0.51}$ \\
\addlinespace[1.5pt]
Wang et al. (2025, gating)~\cite{Wang:2023ljx} & $220+221$ & $0$ & $[0\,\mathrm{ms}]$ & $0.7$ & $0.53^{+0.25}_{-0.39}$ \\
\addlinespace[1.5pt]
Wang et al. (2025)~\cite{Wang:2025Reanalyzing} & $220$ & $2.711$ & $[8M]$ & $8.7$ & $0.75^{+0.16}_{-0.42}$ \\
 & $220+221$ & $0$ & $[0M]$ & $0.7$ & $0.66^{+0.21}_{-0.41}$ \\
\midrule
IMR reference~\cite{Islam:2025nrs} & \textsc{NRSur7dq4} & $0.16\mbox{--}1.14$ & -- & $0.5\mbox{--}3.4$ & $0.67^{+0.04}_{-0.04}$ \\
\end{fitResultsTable}

\par\vspace{1pt}
\raggedright\footnotesize\textsuperscript{$\ast$}\,Range of the start-time prior at Hanford; the released posterior spans $-1.1$ to $1.0\,\mathrm{ms}$, or $-1.1$ to $5.1\,\tMf$, at 90\% credibility.\par
\endgroup
\end{adjustwidth}
\end{table}

\noindent\textit{Timing conventions.}
Reference times are specific to each analysis; unreported arrival times are derived geometrically from the stated sky position where possible.
Abbott et al.\ (2016) and Isi et al.\ (2019) instead impose a 7 ms Hanford--Livingston delay~\cite{Prix:2016T1500618,Isi:2019aib}; no geocenter time is quoted for either analysis.
The Ma PRD geocenter epoch is given to its published 0.1 ms precision, so the Hanford and Livingston epochs propagated from it are approximate. For the shared nominal onset of the two Ma fits, the review uses the more precise peak from the PRL notebook~\cite{Ma:2023FilterNotebook}, as in Figure~\ref{fig:gw150914-mass-spin}f, and marks it as approximate in both rows.
GWTC-2 uses the released configurations~\cite{GWTC2:TGRdata} and corrected posteriors consistent with the 2025 erratum~\cite{LIGOScientific:2025GWTC2Erratum}.
For Carullo, Finch \& Moore, and Correia et al., reference times are coordinate origins for marginalized onsets~\cite{Carullo:2019flw,Finch:2022ynt,Correia:2023bfn}, and the onset columns give the range of the start time instead of a single value.
Carullo et al.\ vary it uniformly between 3.3 and 6.6 ms after the Hanford reference.
The Finch intervals retain the reweighting to the \textsc{IMRPhenomPv2} (``IMRP'') Hanford peak-time prior, and I quote the symmetric 90\% interval.
Correia et al.\ sample a geocentric time uniformly within $\pm50\,\mathrm{ms}$ of $1126259462.43\,\mathrm{s}$ GPS and an isotropic sky position; the range quoted is the symmetric 90\% interval of the resulting prior on the Hanford start time.
The released configuration uses this $\pm50\,\mathrm{ms}$ window \cite{Correia:2024SkyMargData}, although the paper reports $\pm0.1\,\mathrm{s}$ around the 4-OGC maximum-likelihood coalescence time instead \cite[Sec.~II]{Correia:2023bfn}.
In their released posterior, the Hanford start time lies between $-1.1$ and $5.1\,\tMf$ from this review's reference at 90\% credibility.
For the \ac{IMR} reference, the onset columns give the 90\% credible range of the Hanford peak time in the \textsc{NRSur7dq4} posterior~\cite{NRSurCat1:data}, measured from this review's reference in both columns.
The tabulated epochs are nominal: in practice, start times further differ because different codes handle time discretization differently; selecting the start time after downsampling can lead to biases by misaligning the two detectors \cite[e.g.,][]{Isi:2023nif}.

\noindent\textit{Reconstructed and conditional results.}
This review uses posterior samples to reproduce 90\%-credible intervals when possible, and otherwise derives values from quantities reported in the original publications.
Table~\ref{tab:gw150914-fits} shows symmetric ranges, while Figure~\ref{fig:gw150914-mass-spin} shows \ac{HPD} intervals to avoid edge effects near $\chi = 1$.
The Abbott (2016) spin intervals map the original frequency--damping grids to the prograde $(2,2,0)$ Kerr domain, excluding 0.27\%, 12.79\%, and 61.19\% of the probability at 3, 5, and 6.5 ms, respectively; they inherit the original frequency--damping prior~\cite{Prix:2016T1500618}.
The Ma PRL row lists the modes removed by the filter, and the PRD row lists the mode fitted after cleaning. The approximate Ma and Pacilio intervals integrate published spin densities and a histogram, respectively~\cite{Ma:2023cwe,Ma:2023vvr,Pacilio:2024SBI}.
The Ma PRL reconstruction is limited to the plotted domain, approximately $35\leq(1+z)\mf/M_\odot<100$ and $0\leq\chif\leq0.945$; the PRD density is restricted to its spin prior $0\leq\chif\leq0.99$.
The latter fit first filters out the $(2,2,1)$ mode using fixed \ac{IMR} estimates $(1+z)\mf=68.5\,M_\odot$, $\chif=0.69$, making the subsequent $(2,2,0)$ inference conditional on these values~\cite[Sec.~IV B]{Ma:2023vvr}.
The Crisostomi projections use the calibrated regions in their Figure~1~\cite{Crisostomi:2023SBI}.

\noindent\textit{Sample provenance and waveform scope.}
Spin intervals are computed from publicly released posterior samples for Abbott et al.\ (2021)~\cite{GWTC2:TGRdata}, Finch \& Moore~\cite{Finch:2022Data}, Isi \& Farr~\cite{Isi:2023CommentData}, Correia et al.~\cite{Correia:2024SkyMargData}, and both Wang et al.\ analyses~\cite{Wang:2023GatingData,Wang:2024FstatData}, and from the released frequency--damping grids for Abbott et al.\ (2016)~\cite{Prix:2016QNMData}; they are quoted as published for Carullo et al.\ and Ghosh et al., and reconstructed from published figures for Ma et al., Crisostomi et al., and Pacilio et al., as described above.
The Isi et al.\ (2019) intervals use original samples from the author; the $(2,2,0)$ and $(2,2,0)+(2,2,1)$ results were reused and tabulated in the area-law paper~\cite[Table~I]{Isi:2020AreaLaw}.
Ghosh et al.'s spin comes from the $(2,2,0)$ frequency and damping time inferred with the full \textsc{pSEOBNRv4HM} waveform, including higher multipoles and no independent ringdown cut~\cite{Ghosh:2021mrv}.
The final row is the \textsc{NRSur7dq4} \ac{IMR} remnant posterior from the NRSurCat-1 release~\cite{Islam:2025nrs,NRSurCat1:data}, the same reference shown in Figure~\ref{fig:gw150914-mass-spin}; its spin interval is recomputed from all released samples.

\clearpage
\section{GW190521 fit conventions and spin intervals}
\label{app:gw190521-fits}

\begin{table}[H]
\begin{adjustwidth}{-\extralength}{0cm}
\caption{Reference settings and remnant spins for the ten GW190521 ringdown fits and the \ac{IMR} reference in Figure~\ref{fig:gw190521-mass-spin}. Spin entries give medians and symmetric 90\% intervals.
The first three time columns give nominal geocenter, Hanford (H1), and Livingston (L1) offsets $\Delta t_{\rm ref}^D\equiv t_{\rm ref}^D-1242442967\,\mathrm{s}$, where $t_{\rm ref}^D$ is the GPS reference time.
\fitOnsetCaption{} The review uses the Siegel et al.\ peak, $\tRefSymbol^{\rm H1} = 1242442967.4278\,\mathrm{s}$ GPS, and $\tMf\simeq1.276\,\mathrm{ms}$ for a $259\,M_\odot$ detector-frame remnant.
The labels ``$M$'' and ``$t_M$'' denote the respective authors' remnant-mass time units.
Angles are in radians. ``$\centerdot$'' denotes marginalization, ``--'' a full-signal fit, and ``n.r.''\ an unreported setting.
``$\simeq$'' marks times propagated from rounded published settings.
Mode labels denote $(\ell,|m|,n)$. ``Kerr$_{\rm HM}$'' denotes the NR-informed higher-mode model.}
\label{tab:gw190521-fits}
\centering
\begingroup
\fitTableStyle
\begin{fitSettingsTable}
Abbott et al. (2020) & $0.41087$ & $0.43056$ & $0.42829$ & $0.102206$ & $-1.13514$ & $\centerdot$ \\
Abbott et al. (2021) & $0.40922$ & $0.42871$ & $0.42659$ & $0.164161$ & $-1.14343$ & $\centerdot$ \\
Siegel et al. (2023, LVC peak) & $\simeq0.4109$ & $0.4306$ & $\simeq0.4283$ & $0.10$ & $-1.14$ & n.r. \\
Siegel et al. (2023, invariant peak) & $\simeq0.4086$ & $0.4278$ & $\simeq0.4251$ & $5.75$ & $-0.42$ & n.r. \\
Capano et al. (2023) & $0.445000$ & $0.425898$ & $0.424273$ & $3.50$ & $0.73$ & $\centerdot$ \\
IMR reference & -- & -- & -- & $\centerdot$ & $\centerdot$ & $\centerdot$ \\
\end{fitSettingsTable}
\begin{fitResultsTable}
Analysis & Modes & \fitOnsetHeaders & $\chif$ \\
\midrule
Abbott et al. (2020)~\cite{LIGOScientific:2020iuh,LIGOScientific:2020ufj} & $220$ & $12.722$ & $[12.7\,\mathrm{ms}]$ & $12.1$ & $0.65^{+0.22}_{-0.48}$ \\
 & $220+221+222$ & $0$ & $[0\,\mathrm{ms}]$ & $2.2$ & $0.74^{+0.15}_{-0.30}$ \\
 & Kerr$_{\rm HM}$ & $12.722$ & $[12.7\,\mathrm{ms}]$ & $12.1$ & $0.79^{+0.12}_{-0.30}$ \\
\addlinespace[3pt]
Abbott et al. (2021)~\cite{LIGOScientific:2020tif,LIGOScientific:2025GWTC2Erratum} & $220$ & $12.748$ & $[10M]$ & $10.7$ & $0.79^{+0.12}_{-0.31}$ \\
 & $220+221$ & $0$ & $[0M]$ & $0.7$ & $0.82^{+0.09}_{-0.16}$ \\
 & Kerr$_{\rm HM}$ & $19.121$ & $[15M]$ & $15.7$ & $0.81^{+0.07}_{-0.17}$ \\
\addlinespace[3pt]
Siegel et al. (2023, LVC peak)~\cite{Siegel:2023lxl} & $220+221+222$ & $0$ & $[0\,\mathrm{ms}]$ & $2.2$ & $0.84^{+0.10}_{-0.18}$ \\
\addlinespace[3pt]
Siegel et al. (2023, invariant peak)~\cite{Siegel:2023lxl} & $220$ & $12.7$ & $[10\,t_M]$ & $10.0$ & $0.79^{+0.12}_{-0.29}$ \\
 & $220+210+320$ & $0$ & $[0\,t_M]$ & $0$ & $0.69^{+0.17}_{-0.30}$ \\
\addlinespace[3pt]
Capano et al. (2023)~\cite{Capano:2021etf} & $220+330$ & $6$ & $[6\,\mathrm{ms}]$ & $3.2$ & $0.86^{+0.06}_{-0.11}$ \\
\midrule
IMR reference~\cite{GW190521:data} & \textsc{NRSur7dq4} & -- & -- & -- & $0.72^{+0.09}_{-0.12}$ \\
\end{fitResultsTable}

\endgroup
\end{adjustwidth}
\end{table}

\begin{adjustwidth}{-\extralength}{0cm}
\noindent\textit{Reference times and waveform conventions.}
The original Abbott et al.\ fits sample $\psi$, and the two Kerr fits fix $\cos\iota=1$. The $(2,2,0)$ and Kerr$_{\rm HM}$ fits start 12.722 ms after the \ac{LVC} peak~\cite{GW190521:data}.
The GWTC-2 configurations use Hanford time $1242442967.4287114\,\mathrm{s}$ GPS and sample $\psi$~\cite{GWTC2:TGRdata}. Their offsets are 0, 12.748, and 19.121 ms for $(2,2,0)+(2,2,1)$, $(2,2,0)$, and Kerr$_{\rm HM}$, respectively. The $15M$ higher-mode onset and all three spin intervals agree with the erratum~\cite[Table~VIII]{LIGOScientific:2025GWTC2Erratum}.

Siegel et al.\ use flat amplitude priors and fixed onsets. The overtone fit uses the \ac{LVC} peak and sky. The $(2,2,0)+(2,1,0)+(3,2,0)$ and $(2,2,0)$ fits start 0 and 12.70 ms after the invariant-strain peak, respectively~\cite{Siegel:2023lxl}. The $(2,2,0)+(2,1,0)+(3,2,0)$ row retains the $f_{220}<75\,\mathrm{Hz}<f_{320}$ branch.
Capano et al.'s configuration places the data cut 6 ms after geocentric time $1242442967.445\,\mathrm{s}$ GPS, at $1242442967.4319\,\mathrm{s}$ GPS in Hanford for their fixed sky~\cite{Capano:2021etf,Capano:2023GW190521Data}. The tabulated onset refers to this cut. The released draws have equal weight.

\noindent\textit{Other start times quoted in the text.}
Anselmo et al.~\cite[Eq.~(16)]{Anselmo:2025ehx} and Gennari et al.~\cite[Table~4]{Gennari:2024Ringdown} use the same Hanford reference as GWTC-2.
Miller et al.'s post-$20M_{\rm ref}$ cut corresponds to Hanford time $1242442967.4524\,\mathrm{s}$ GPS, using their geocentric coalescence time $1242442967.405764\,\mathrm{s}$ GPS, fixed sky, and $M_{\rm ref}=1.27\,\mathrm{ms}$~\cite[Table~II]{Miller:2023ncs}.
Khusid et al.'s cut five mass units before their estimate of the Livingston peak corresponds to Hanford time $1242442967.4224\,\mathrm{s}$ GPS~\cite[Table~II]{Khusid:2026rka}.
\end{adjustwidth}

\clearpage
\section{GW231123}
\label{app:gw231123-ringdown}

\begin{table}[H]
\begin{adjustwidth}{-\extralength}{0cm}
\caption{Reference settings and remnant spins for the 16 GW231123 ringdown fits in Figure~\ref{fig:gw231123-mass-spin}, the single-$(2,2,0)$ fit at the Siegel et al.\ peak, and the \textsc{NRSur7dq4} \ac{IMR} reference.
The first three time columns give nominal offsets $\Delta t_{\rm ref}^D\equiv t_{\rm ref}^D-1384782888\,\mathrm{s}$ at the geocenter, Hanford (H1), and Livingston (L1).
\fitOnsetCaption{} The review uses the Siegel et al.\ peak, $\tRefSymbol^{\rm H1} = 1384782888.604288\,\mathrm{s}$ GPS~\cite{Siegel:2025xgb}, and $\tMf\simeq1.468\,\mathrm{ms}$ for a $298\,M_\odot$ detector-frame remnant.
The labels ``$t_M$'' and ``$M$'' denote the respective authors' remnant-mass time units.
Angles are in radians. ``$\centerdot$'' denotes marginalization and ``--'' denotes a full-signal fit.
Mode labels denote $(\ell,|m|,n)$.
``TD'' and ``$\mathcal{F}$'' distinguish Wang et al.'s time-domain and $\mathcal{F}$-statistic analyses.
``$\simeq$'' marks the Livingston epoch, propagated at Wang et al.'s rounded sky position.
Spin entries are medians with symmetric 90\% intervals. Figure~\ref{fig:gw231123-mass-spin} displays \ac{HPD} intervals. A ``$\dagger$'' marks a published central value and 90\% interval with unspecified quantile convention~\cite[Sec.~II]{Wang:2025GW231123}.}
\label{tab:gw231123-fits}
\centering
\begingroup
\fitTableStyle
\begin{fitSettingsTable}
Siegel et al. & $0.618230$ & $0.604288$ & $0.600152$ & $3.799783$ & $0.643128$ & $1.805273$ \\
Wang et al. (TD) & $0.615373$ & $0.5998$ & $\simeq0.5950$ & $3.24$ & $0.25$ & $2.23$ \\
Wang et al. ($\mathcal{F}$) & $0.615373$ & $0.5998$ & $\simeq0.5950$ & $3.24$ & $0.25$ & $2.23$ \\
IMR reference & -- & -- & -- & $\centerdot$ & $\centerdot$ & $\centerdot$ \\
\end{fitSettingsTable}
\begin{fitResultsTable}
Analysis & Modes & \fitOnsetHeaders & $\chif$ \\
\midrule
Siegel et al.~\cite{Siegel:2025xgb} & $220$ & $0$ & $[0\,t_M]$ & $0$ & $0.91^{+0.03}_{-0.05}$ \\
 & $220$ & $5.835$ & $[4\,t_M]$ & $4.0$ & $0.86^{+0.05}_{-0.08}$ \\
 & $220$ & $11.67$ & $[8\,t_M]$ & $8.0$ & $0.81^{+0.08}_{-0.12}$ \\
 & $220$ & $17.504$ & $[12\,t_M]$ & $11.9$ & $0.70^{+0.14}_{-0.25}$ \\
 & $220$ & $23.34$ & $[16\,t_M]$ & $15.9$ & $0.23^{+0.35}_{-0.21}$ \\
\addlinespace[3pt]
Siegel et al.~\cite{Siegel:2025xgb} & $220+200$ & $5.835$ & $[4\,t_M]$ & $4.0$ & $0.77^{+0.08}_{-0.15}$ \\
 & $220+200$ & $11.67$ & $[8\,t_M]$ & $8.0$ & $0.81^{+0.08}_{-0.15}$ \\
 & $220+200$ & $17.504$ & $[12\,t_M]$ & $11.9$ & $0.85^{+0.06}_{-0.11}$ \\
 & $220+200$ & $23.34$ & $[16\,t_M]$ & $15.9$ & $0.69^{+0.20}_{-0.64}$ \\
\addlinespace[3pt]
Siegel et al.~\cite{Siegel:2025xgb} & $220+210$ & $5.835$ & $[4\,t_M]$ & $4.0$ & $0.94^{+0.02}_{-0.04}$ \\
 & $220+210$ & $11.67$ & $[8\,t_M]$ & $8.0$ & $0.95^{+0.02}_{-0.04}$ \\
 & $220+210$ & $17.504$ & $[12\,t_M]$ & $11.9$ & $0.94^{+0.03}_{-0.06}$ \\
 & $220+210$ & $23.34$ & $[16\,t_M]$ & $15.9$ & $0.60^{+0.33}_{-0.56}$ \\
\addlinespace[3pt]
Wang et al. (TD)~\cite{Wang:2025GW231123} & $220$ & $26.42$ & $[18M]$ & $14.9$ & $0.66^{+0.20}_{-0.45}\,^{\dagger}$ \\
\addlinespace[3pt]
Wang et al. ($\mathcal{F}$)~\cite{Wang:2025GW231123} & $220$ & $26.42$ & $[18M]$ & $14.9$ & $0.73^{+0.15}_{-0.37}\,^{\dagger}$ \\
\addlinespace[3pt]
Wang et al. (TD)~\cite{Wang:2025GW231123} & $220+200$ & $17.614$ & $[12M]$ & $8.9$ & $0.77^{+0.11}_{-0.55}\,^{\dagger}$ \\
\addlinespace[3pt]
Wang et al. ($\mathcal{F}$)~\cite{Wang:2025GW231123} & $220+200$ & $17.614$ & $[12M]$ & $8.9$ & $0.84^{+0.07}_{-0.14}\,^{\dagger}$ \\
\midrule
IMR reference~\cite{GW231123:data} & \textsc{NRSur7dq4} & -- & -- & -- & $0.82^{+0.05}_{-0.13}$ \\
\end{fitResultsTable}

\endgroup
\end{adjustwidth}
\end{table}

\noindent\textit{Timing and sample provenance.}
Siegel et al.\ fix the geocentric reference to the median peak of the rotation-invariant strain power, $1384782888.618230104\,\mathrm{s}$ GPS in their configuration~\cite[Sec.~II]{Siegel:2025xgb}. Propagation at their fixed sky gives the Hanford reference above. Their native unit is $t_M\simeq1.459\,\mathrm{ms}$ ($296.16\,M_\odot$).
The public release~\cite{Siegel:2025GW231123Data} contains example $(2,2,0)+(2,1,0)$ chains at $\Delta\tStart/\tMf=4.0$ and $11.9$ [$4$ and $12\,t_M$].

Wang et al.\ use the polarization peak at the geocenter, $1384782888.615373\,\mathrm{s}$ GPS, and report $1384782888.5998\,\mathrm{s}$ GPS at Hanford~\cite[Sec.~II]{Wang:2025GW231123}. I use their reported Hanford epoch and propagate the Livingston epoch at their rounded sky position. Their $M$ corresponds to $298\,M_\odot$. Their published $12M$ is $17.61\,\mathrm{ms}$ after the polarization peak, or $13.13\,\mathrm{ms}$ after the Siegel et al.\ peak. The tabulated onsets are the intended start times, which need not coincide with the first data sample analyzed by each code.

The \ac{IMR} reference row uses \textsc{NRSur7dq4} samples from the corrected LVK release v3~\cite{GW231123:data}, recomputing symmetric intervals from its \texttt{final\_spin} field.
It is distinct from the combined-waveform result quoted in the discovery paper and from the earlier \ac{IMR} posterior used by Siegel et al.
The discovery release supplies free-damped-sinusoid posteriors, but no Kerr remnant-spin samples or numerical Kerr spin intervals for its ringdown analyses~\cite{GW231123:data,LIGOScientific:2025rsn}.
For the real-event $(2,2,0)$ fits of \citet[Sec.~4.1]{Chandra:2026voe}, the paper gives $12$ and $20\,t_M$ after the \textsc{NRSur7dq4} polarization peak. Adopting the discovery study's Hanford epoch and $298\,M_\odot$ gives approximate common onsets of $9$ and $17\,\tMf$, respectively. The authors show contours for these fits without quoting numerical spin intervals.

\begin{figure}[htbp]
\begin{adjustwidth}{-\extralength}{0cm}
\centering
\includegraphics[width=\linewidth]{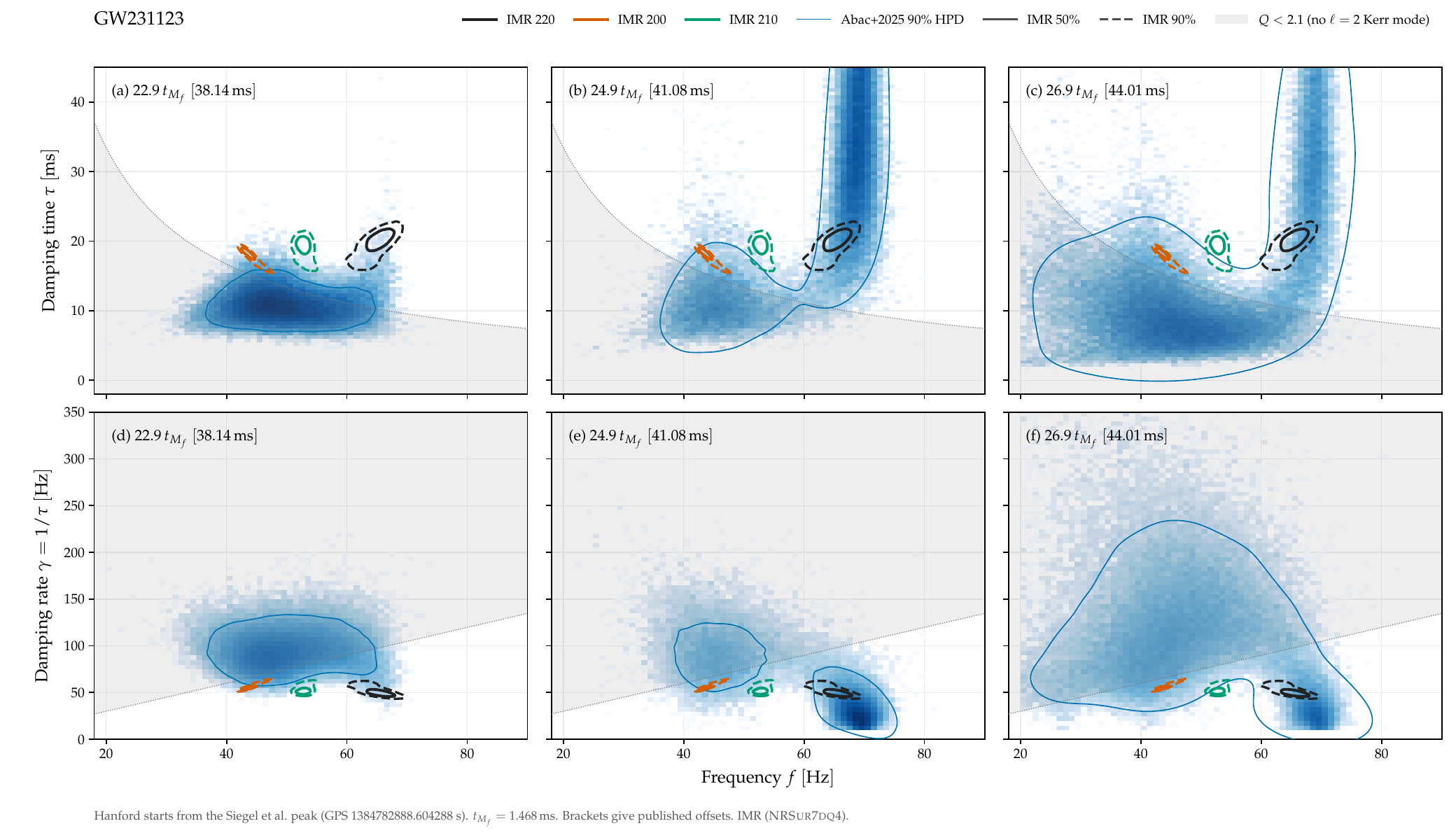}
\caption{GW231123 frequency and damping measurements.
\emph{Top:} frequency $f$ and damping time $\tau$.
\emph{Bottom:} frequency $f$ and damping rate $\gamma=1/\tau$, expressed in Hz.
Columns give nominal Hanford starts from the Siegel et al.\ peak ($\tRefSymbol^{\rm H1} = 1384782888.604288\,\mathrm{s}$ GPS) at $\Delta\tStart/\tMf=22.9$, $24.9$ and $26.9$, with $\tMf\simeq1.468\,\mathrm{ms}$. Brackets give the published delays of $38.14$, $41.08$ and $44.01\,\mathrm{ms}$ from the polarization peak (release files $26M$, $28M$ and $30M$)~\cite{GW231123:data}.
Blue shading shows the single-damped-sinusoid posterior, with a common logarithmic probability-per-bin scale within each row; thin blue contours enclose its joint 90\% \ac{HPD} region.
Black, orange, and green contours show the prograde $220$, $200$, and $210$ predictions obtained from paired \textsc{NRSur7dq4} \ac{IMR} remnant mass and spin samples, with solid and dashed curves enclosing 50\% and 90\% probability, respectively.
Contours are estimated with Gaussian kernel densities separately in each coordinate system and normalized using the full posteriors, including tails outside the displayed limits.
Gray shading marks $Q=\pi f\tau=\pi f/\gamma<2.1$, below the minimum quality factor of the three fundamental Kerr branches shown.}
\label{fig:gw231123-frequency-damping}
\end{adjustwidth}
\end{figure}

Figure~\ref{fig:gw231123-frequency-damping} compares the single-damped-sinusoid posteriors from the GW231123 discovery analysis~\cite{LIGOScientific:2025rsn,GW231123:data} with the Kerr frequencies and damping inferred from the \textsc{NRSur7dq4} \ac{IMR} remnant posterior.
The same samples are displayed in frequency--damping-time and frequency--damping-rate coordinates, retaining all released draws with equal weight.
Restricting to $Q>\Qmin = 2.1$ excludes 87\%, 15\% and 68\% of the posterior volume at $\Delta\tStart/\tMf=22.9$, $24.9$ and $26.9$, respectively (Figure~\ref{fig:gw231123-frequency-damping}).

\begin{figure}[htbp]
\begin{adjustwidth}{-\extralength}{0cm}
\centering
\includegraphics[width=\linewidth]{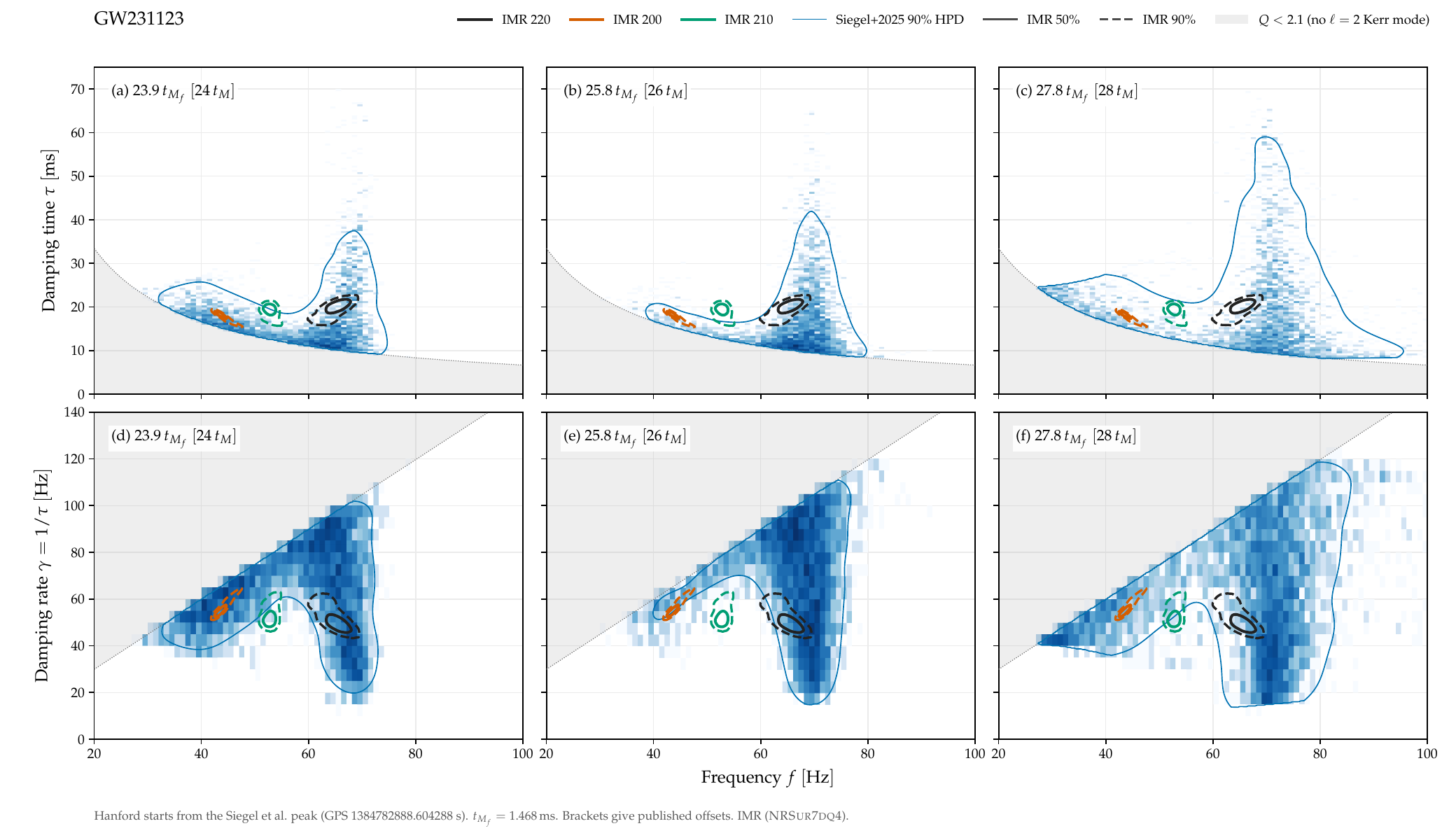}
\caption{GW231123 frequency and damping inferred from the single-$220$ Kerr fits of \citet{Siegel:2025xgb}.
The rows and \ac{IMR} overlays follow Figure~\ref{fig:gw231123-frequency-damping}, with expanded frequency and damping-time ranges.
Columns give nominal Hanford starts from the Siegel et al.\ peak ($\tRefSymbol^{\rm H1} = 1384782888.604288\,\mathrm{s}$ GPS) at $\Delta\tStart/\tMf=23.9$, $25.8$ and $27.8$, with $\tMf\simeq1.468\,\mathrm{ms}$. Brackets give their published starts of $24$, $26$ and $28\,t_M$, or $35.01$, $37.93$ and $40.84\,\mathrm{ms}$.
For each fit, all 4000 paired mass--spin draws are mapped to the prograde $220$ frequency $f$ and damping rate $\gamma=1/\tau$, retaining equal weights.
Blue shading shows unsmoothed histograms, with a common logarithmic probability-per-bin scale within each row; histogram normalization and contour thresholds use all draws, including tails outside the displayed axes.
Thin blue contours enclose approximate joint 90\% \ac{HPD} regions estimated with Gaussian kernel densities separately in each coordinate system, restricted to the transformed support of the original mass--spin prior and renormalized.
The black, orange, and green \ac{IMR} contours and the gray $Q<2.1$ region are the same as in Figure~\ref{fig:gw231123-frequency-damping}.
The Kerr model imposes the lower quality-factor bound on the mapped samples.}
\label{fig:gw231123-siegel-frequency-damping}
\end{adjustwidth}
\end{figure}

Figure~\ref{fig:gw231123-siegel-frequency-damping} shows the corresponding frequency and damping posteriors obtained by mapping the single-$(2,2,0)$ Kerr fits of \citet{Siegel:2025xgb} at late start times.
The transformation retains the original mass--spin prior, so the lower quality-factor bound is built into these posteriors.

\clearpage
\section{GW250114 fit conventions and spin intervals}
\label{app:gw250114-fits}

\begin{table}[H]
\begin{adjustwidth}{-\extralength}{0cm}
\caption{Reference settings and remnant spins for the GW250114 fits in Figure~\ref{fig:gw250114-mass-spin} and the single-mode discovery fit at $10.5\,\tMf$~\cite{LIGOScientific:2025rid,GW250114:data}.
Reference epochs are GPS seconds past $1420878141\,\mathrm{s}$. Angles are in radians.
\fitOnsetCaption{} The review adopts the \ac{LVK} peak, $\tRefSymbol^{\rm H1} = 1420878141.2190118\,\mathrm{s}$ GPS, and $\tMf\simeq0.337\,\mathrm{ms}$ ($68.409\,M_\odot$).
``$\centerdot$'' denotes marginalization, ``n.r.''\ an unreported value, ``--'' an inapplicable or untabulated entry, and ``$\simeq$'' an onset published only approximately. Modes give $(\ell,|m|,n)$.
Spins are medians with symmetric 90\% intervals (the figure shows \ac{HPD} intervals). A ``$\dagger$'' marks a published central value and 90\% interval with unspecified tail convention.}
\label{tab:gw250114-fits}
\centering
\begingroup
\fitTableStyle
\renewcommand{\arraystretch}{1.10}
\begin{fitSettingsTable}
\textsc{ringdown}, Suzuki et al. & 0.235932 & 0.2190118 & 0.2165165 & 2.333 & 0.190 & 1.329 \\
\textsc{PyRing} & 0.235932 & 0.2190118 & 0.2165165 & 2.333 & 0.190 & $\centerdot$ \\
\textsc{RingCWB} & n.r. & n.r. & n.r. & n.r. & n.r. & n.r. \\
\textsc{GreyRing} & -- & -- & -- & 2.333 & 0.190 & 1.329 \\
\textsc{pSEOBNR}, IMR reference & -- & -- & -- & $\centerdot$ & $\centerdot$ & $\centerdot$ \\
\end{fitSettingsTable}
\begin{fitResultsTable}[2]
Analysis & Modes & \fitOnsetHeaders & $\chif$ (\textsc{ringdown}) & $\chif$ (\textsc{PyRing}) \\
\midrule
LVK~\cite{LIGOScientific:2025rid,LIGOScientific:2025wao} & $220$ & $3.369$ & $[10\,\tMf]$ & $10.0$ & \(0.74^{+0.09}_{-0.13}\) & \(0.75^{+0.08}_{-0.13}\) \\
 &  & $3.538$ & $[10.5\,\tMf]$ & $10.5$ & \(0.74^{+0.08}_{-0.14}\) & -- \\
 &  & $3.706$ & $[11\,\tMf]$ & $11.0$ & \(0.76^{+0.08}_{-0.12}\) & \(0.77^{+0.08}_{-0.12}\) \\
 &  & $4.043$ & $[12\,\tMf]$ & $12.0$ & \(0.77^{+0.08}_{-0.13}\) & \(0.76^{+0.09}_{-0.15}\) \\
 &  & $4.38$ & $[13\,\tMf]$ & $13.0$ & \(0.71^{+0.12}_{-0.20}\) & \(0.68^{+0.13}_{-0.25}\) \\
 &  & $4.717$ & $[14\,\tMf]$ & $14.0$ & \(0.70^{+0.13}_{-0.24}\) & \(0.57^{+0.20}_{-0.36}\) \\
\addlinespace[3pt]
 & $220+221$ & $2.022$ & $[6\,\tMf]$ & $6.0$ & \(0.72^{+0.09}_{-0.13}\) & \(0.74^{+0.09}_{-0.13}\) \\
 &  & $2.359$ & $[7\,\tMf]$ & $7.0$ & \(0.72^{+0.09}_{-0.14}\) & \(0.73^{+0.09}_{-0.15}\) \\
 &  & $2.696$ & $[8\,\tMf]$ & $8.0$ & \(0.64^{+0.13}_{-0.19}\) & \(0.60^{+0.15}_{-0.26}\) \\
 &  & $3.033$ & $[9\,\tMf]$ & $9.0$ & \(0.67^{+0.14}_{-0.23}\) & \(0.59^{+0.20}_{-0.32}\) \\
 &  & $3.369$ & $[10\,\tMf]$ & $10.0$ & \(0.64^{+0.18}_{-0.30}\) & \(0.54^{+0.22}_{-0.36}\) \\
\addlinespace[3pt]
 & $220+221+222$ & $0.674$ & $[2\,\tMf]$ & $2.0$ & \(0.75^{+0.09}_{-0.13}\) & \(0.74^{+0.10}_{-0.15}\) \\
 &  & $1.011$ & $[3\,\tMf]$ & $3.0$ & \(0.72^{+0.10}_{-0.14}\) & \(0.72^{+0.11}_{-0.15}\) \\
 &  & $1.348$ & $[4\,\tMf]$ & $4.0$ & \(0.73^{+0.10}_{-0.15}\) & \(0.72^{+0.11}_{-0.16}\) \\
 &  & $1.685$ & $[5\,\tMf]$ & $5.0$ & \(0.69^{+0.13}_{-0.23}\) & \(0.69^{+0.13}_{-0.19}\) \\
 &  & $2.022$ & $[6\,\tMf]$ & $6.0$ & \(0.72^{+0.12}_{-0.19}\) & \(0.66^{+0.15}_{-0.25}\) \\
\midrule
Analysis & Modes or model & \fitOnsetHeaders & \multicolumn{2}{l@{}}{$\chif$} \\
\midrule
Suzuki et al.~\cite{Suzuki:2026Orthonormal,Suzuki:2026OrthonormalData} & $220+221$ & $2.022$ & $[6\,\tMf]$ & $6.0$ & \multicolumn{2}{l@{}}{\(0.72^{+0.09}_{-0.12}\)} \\
 & $220+221+222$ & $2.022$ & $[6\,\tMf]$ & $6.0$ & \multicolumn{2}{l@{}}{\(0.71^{+0.12}_{-0.20}\)} \\
\textsc{RingCWB}~\cite{Kumar:2026GW250114} & $220+221$ & $\simeq 0.7$ & $[\simeq 2\,\tMf]$ & n.r. & \multicolumn{2}{l@{}}{\(0.68^{+0.07}_{-0.09}\,^{\dagger}\)} \\
\textsc{GreyRing}~\cite{Rosato:2026apq} & $(\ell,|m|)=(2,2)$, $100$--$512$ Hz & -- & -- & -- & \multicolumn{2}{l@{}}{\(0.69^{+0.10}_{-0.16}\,^{\dagger}\)} \\
\textsc{pSEOBNR}~\cite{LIGOScientific:2025wao,GW250114:TGRdata} & from $220$ & -- & -- & -- & \multicolumn{2}{l@{}}{\(0.69^{+0.07}_{-0.09}\)} \\
 & from $440$ & -- & -- & -- & \multicolumn{2}{l@{}}{\(0.80^{+0.12}_{-0.54}\)} \\
\midrule
IMR reference~\cite{GW250114:data} & \textsc{NRSur7dq4} & -- & -- & -- & \multicolumn{2}{l@{}}{\(0.68^{+0.01}_{-0.01}\)} \\
\end{fitResultsTable}

\endgroup
\par\smallskip
\begin{minipage}{\linewidth}
\fontsize{9.5}{12}\selectfont
\noindent\textit{Reference times.}
The 30 integer-start spectroscopy fits and both Suzuki et al.\ fits use the same rotation-invariant strain peak and mass scale~\cite{LIGOScientific:2025wao,GW250114:TGRdata,Suzuki:2026Orthonormal}.
\textsc{ringdown} selects the nearest detector sample before downsampling. \textsc{PyRing} selects its first sample after downsampling~\cite[Supplement, Sec.~IIB2]{LIGOScientific:2025rid}.
The released scripts by Suzuki et al.\ use $\psi=1.329$ rad \cite{Suzuki:2026OrthonormalData}, although the paper reports $0.190$ rad instead \cite[Sec.~II.B]{Suzuki:2026Orthonormal}.

\smallskip\noindent\textit{Other spin estimates.}
\textsc{RingCWB} starts about $0.7\,\mathrm{ms}$ after its reconstructed amplitude peak, using its reported $68.2\,M_\odot$ for the conversion; they do not report an epoch. 
The spin interval includes systematic uncertainties~\cite[Table~I]{Kumar:2026GW250114}.
\textsc{GreyRing} fits the quadrupolar graybody response in the stated frequency band~\cite[Fig.~3 and Appendix~D]{Rosato:2026apq}.
\textsc{pSEOBNR} maps the $220$ and $440$ complex frequencies from one full-signal fit separately to Kerr spin~\cite{LIGOScientific:2025wao,GW250114:TGRdata}.
The \ac{IMR} reference spin uses the calibrated \textsc{NRSur7dq4} posterior~\cite{GW250114:data}.
\end{minipage}
\end{adjustwidth}
\end{table}

\clearpage
\begin{adjustwidth}{-\extralength}{0cm}
\reftitle{References}


\bibliography{refs}

\begin{thebibliography}{999}

\bibitem[Aasi et~al.(2015)]{LIGOScientific:2014pky}
Aasi, J.;  et~al.
\newblock {Advanced LIGO}.
\newblock {\em Class. Quant. Grav.} {\bf 2015}, {\em 32},~074001,
  \href{https://arxiv.org/abs/1411.4547}{{\normalfont [arXiv:1411.4547]}}.
\newblock {\url{https://doi.org/10.1088/0264-9381/32/7/074001}}.

\bibitem[Acernese et~al.(2015)]{VIRGO:2014yos}
Acernese, F.;  et~al.
\newblock {Advanced Virgo: a second-generation interferometric gravitational
  wave detector}.
\newblock {\em Class. Quant. Grav.} {\bf 2015}, {\em 32},~024001,
  \href{https://arxiv.org/abs/1408.3978}{{\normalfont [arXiv:1408.3978]}}.
\newblock {\url{https://doi.org/10.1088/0264-9381/32/2/024001}}.

\bibitem[Akutsu et~al.(2021)]{KAGRA:2020tym}
Akutsu, T.;  et~al.
\newblock {Overview of KAGRA: Detector design and construction history}.
\newblock {\em PTEP} {\bf 2021}, {\em 2021},~05A101,
  \href{https://arxiv.org/abs/2005.05574}{{\normalfont [arXiv:2005.05574]}}.
\newblock {\url{https://doi.org/10.1093/ptep/ptaa125}}.

\bibitem[Biscoveanu(2026)]{Biscoveanu:2026ikx}
Biscoveanu, S.
\newblock {The First Decade of Gravitational-Wave Measurements of Black Hole
  Spins}.
\newblock {\em Galaxies} {\bf 2026}, {\em 14},~77,
  \href{https://arxiv.org/abs/2606.06209}{{\normalfont [arXiv:2606.06209]}}.
\newblock {\url{https://doi.org/10.3390/galaxies14040077}}.

\bibitem[Centrella et~al.(2010)Centrella, Baker, Kelly, and van
  Meter]{Centrella:2010mx}
Centrella, J.; Baker, J.G.; Kelly, B.J.; van Meter, J.R.
\newblock {Black-hole binaries, gravitational waves, and numerical relativity}.
\newblock {\em Rev. Mod. Phys.} {\bf 2010}, {\em 82},~3069,
  \href{https://arxiv.org/abs/1010.5260}{{\normalfont [arXiv:1010.5260]}}.
\newblock {\url{https://doi.org/10.1103/RevModPhys.82.3069}}.

\bibitem[Ohme(2012)]{Ohme:2011rm}
Ohme, F.
\newblock {Analytical meets numerical relativity - status of complete
  gravitational waveform models for binary black holes}.
\newblock {\em Class. Quant. Grav.} {\bf 2012}, {\em 29},~124002,
  \href{https://arxiv.org/abs/1111.3737}{{\normalfont [arXiv:1111.3737]}}.
\newblock {\url{https://doi.org/10.1088/0264-9381/29/12/124002}}.

\bibitem[Le~Tiec(2014)]{LeTiec:2014oez}
Le~Tiec, A.
\newblock {The Overlap of Numerical Relativity, Perturbation Theory and
  Post-Newtonian Theory in the Binary Black Hole Problem}.
\newblock {\em Int. J. Mod. Phys. D} {\bf 2014}, {\em 23},~1430022,
  \href{https://arxiv.org/abs/1408.5505}{{\normalfont [arXiv:1408.5505]}}.
\newblock {\url{https://doi.org/10.1142/S0218271814300225}}.

\bibitem[Buonanno and Sathyaprakash(2015)]{Buonanno:2014aza}
Buonanno, A.; Sathyaprakash, B.S.
\newblock {Sources of Gravitational Waves: Theory and Observations}. In {\em
  {General Relativity and Gravitation: A Centennial Perspective}}; Ashtekar,
  A.; Berger, B.K.; Isenberg, J.; MacCallum, M., Eds.; Cambridge University
  Press: Cambridge,  2015; pp. 287--346,
  \href{https://arxiv.org/abs/1410.7832}{{\normalfont [arXiv:1410.7832]}}.
\newblock {\url{https://doi.org/10.1017/CBO9781139583961.009}}.

\bibitem[Schmidt(2020)]{Schmidt:2020ekt}
Schmidt, P.
\newblock {Gravitational Waves From Binary Black Hole Mergers: Modeling and
  Observations}.
\newblock {\em Front. Astron. Space Sci.} {\bf 2020}, {\em 7},~28.
\newblock {\url{https://doi.org/10.3389/fspas.2020.00028}}.

\bibitem[Hamilton et~al.(2026)]{Hamilton:2025xru}
Hamilton, E.;  et~al.
\newblock {Improved gravitational wave model linking precessing inspirals and
  numerical-relativity-calibrated merger-ringdown}.
\newblock {\em Phys. Rev. D} {\bf 2026}, {\em 113},~084055,
  \href{https://arxiv.org/abs/2507.02604}{{\normalfont [arXiv:2507.02604]}}.
\newblock {\url{https://doi.org/10.1103/kxsf-23rr}}.

\bibitem[Estell{\'e}s et~al.(2026)Estell{\'e}s, Buonanno, Enficiaud, Foo, and
  Pompili]{Estelles:2025zah}
Estell{\'e}s, H.; Buonanno, A.; Enficiaud, R.; Foo, C.; Pompili, L.
\newblock {Adding equatorial-asymmetric effects for spin-precessing binaries
  into the SEOBNRv5PHM waveform model}.
\newblock {\em Phys. Rev. D} {\bf 2026}, {\em 113},~044049,
  \href{https://arxiv.org/abs/2506.19911}{{\normalfont [arXiv:2506.19911]}}.
\newblock {\url{https://doi.org/10.1103/pjbd-pjxn}}.

\bibitem[Ravishankar et~al.(2026)Ravishankar, Varma, Field, Mitman, Deppe,
  Stein, Boyle, and Scheel]{Ravishankar:2026akf}
Ravishankar, A.; Varma, V.; Field, S.E.; Mitman, K.; Deppe, N.; Stein, L.C.;
  Boyle, M.; Scheel, M.A.
\newblock {NRSur7dq4v2: A multi-domain precessing surrogate model with improved
  accuracy},  2026,  \href{https://arxiv.org/abs/2609.07873}{{\normalfont
  [arXiv:2609.07873]}}.

\bibitem[Varma et~al.(2019)Varma, Field, Scheel, Blackman, Gerosa, Stein,
  Kidder, and Pfeiffer]{Varma:2019csw}
Varma, V.; Field, S.E.; Scheel, M.A.; Blackman, J.; Gerosa, D.; Stein, L.C.;
  Kidder, L.E.; Pfeiffer, H.P.
\newblock {Surrogate models for precessing binary black hole simulations with
  unequal masses}.
\newblock {\em Phys. Rev. Research} {\bf 2019}, {\em 1},~033015,
  \href{https://arxiv.org/abs/1905.09300}{{\normalfont [arXiv:1905.09300]}}.
\newblock {\url{https://doi.org/10.1103/PhysRevResearch.1.033015}}.

\bibitem[Hamilton et~al.(2024)]{Hamilton:2023qkv}
Hamilton, E.;  et~al.
\newblock {Catalog of precessing black-hole-binary numerical-relativity
  simulations}.
\newblock {\em Phys. Rev. D} {\bf 2024}, {\em 109},~044032,
  \href{https://arxiv.org/abs/2303.05419}{{\normalfont [arXiv:2303.05419]}}.
\newblock {\url{https://doi.org/10.1103/PhysRevD.109.044032}}.

\bibitem[{Mac Uilliam} et~al.(2024){Mac Uilliam}, Ak{\c c}ay, and
  Thompson]{MacUilliam:2024Survey}
{Mac Uilliam}, J.; Ak{\c c}ay, S.; Thompson, J.E.
\newblock {Survey of four precessing waveform models for binary black hole
  systems}.
\newblock {\em Phys. Rev. D} {\bf 2024}, {\em 109},~084077,
  \href{https://arxiv.org/abs/2402.06781}{{\normalfont [arXiv:2402.06781]}}.
\newblock {\url{https://doi.org/10.1103/PhysRevD.109.084077}}.

\bibitem[Kolitsidou et~al.(2025)Kolitsidou, Thompson, and
  Hannam]{Kolitsidou:2024vub}
Kolitsidou, P.; Thompson, J.E.; Hannam, M.
\newblock {Impact of antisymmetric contributions to signal multipoles in the
  measurement of black-hole spins}.
\newblock {\em Phys. Rev. D} {\bf 2025}, {\em 111},~024050,
  \href{https://arxiv.org/abs/2402.00813}{{\normalfont [arXiv:2402.00813]}}.
\newblock {\url{https://doi.org/10.1103/PhysRevD.111.024050}}.

\bibitem[Dhani et~al.(2025)Dhani, V{\"o}lkel, Buonanno, Estelles, Gair,
  Pfeiffer, Pompili, and Toubiana]{Dhani:2024jja}
Dhani, A.; V{\"o}lkel, S.H.; Buonanno, A.; Estelles, H.; Gair, J.; Pfeiffer,
  H.P.; Pompili, L.; Toubiana, A.
\newblock {Systematic Biases in Estimating the Properties of Black Holes Due to
  Inaccurate Gravitational-Wave Models}.
\newblock {\em Phys. Rev. X} {\bf 2025}, {\em 15},~031036,
  \href{https://arxiv.org/abs/2404.05811}{{\normalfont [arXiv:2404.05811]}}.
\newblock {\url{https://doi.org/10.1103/5pks-qz6b}}.

\bibitem[Abac et~al.(2025)]{LIGOScientific:2025rsn}
Abac, A.G.;  et~al.
\newblock {GW231123: A Binary Black Hole Merger with Total Mass
  190{\textendash}265 M$_\odot$}.
\newblock {\em Astrophys. J. Lett.} {\bf 2025}, {\em 993},~L25,
  \href{https://arxiv.org/abs/2507.08219}{{\normalfont [arXiv:2507.08219]}}.
\newblock {\url{https://doi.org/10.3847/2041-8213/ae0c9c}}.

\bibitem[Nagar et~al.(2021)Nagar, Bonino, and Rettegno]{Nagar:2021gss}
Nagar, A.; Bonino, A.; Rettegno, P.
\newblock {Effective one-body multipolar waveform model for spin-aligned,
  quasicircular, eccentric, hyperbolic black hole binaries}.
\newblock {\em Phys. Rev. D} {\bf 2021}, {\em 103},~104021,
  \href{https://arxiv.org/abs/2101.08624}{{\normalfont [arXiv:2101.08624]}}.
\newblock {\url{https://doi.org/10.1103/PhysRevD.103.104021}}.

\bibitem[Islam et~al.(2021)Islam, Varma, Lodman, Field, Khanna, Scheel,
  Pfeiffer, Gerosa, and Kidder]{Islam:2021mha}
Islam, T.; Varma, V.; Lodman, J.; Field, S.E.; Khanna, G.; Scheel, M.A.;
  Pfeiffer, H.P.; Gerosa, D.; Kidder, L.E.
\newblock {Eccentric binary black hole surrogate models for the gravitational
  waveform and remnant properties: comparable mass, nonspinning case}.
\newblock {\em Phys. Rev. D} {\bf 2021}, {\em 103},~064022,
  \href{https://arxiv.org/abs/2101.11798}{{\normalfont [arXiv:2101.11798]}}.
\newblock {\url{https://doi.org/10.1103/PhysRevD.103.064022}}.

\bibitem[Liu et~al.(2024)Liu, Cao, and Zhu]{Liu:2023ldr}
Liu, X.; Cao, Z.; Zhu, Z.H.
\newblock {Effective-one-body numerical-relativity waveform model for eccentric
  spin-precessing binary black hole coalescence}.
\newblock {\em Class. Quant. Grav.} {\bf 2024}, {\em 41},~195019,
  \href{https://arxiv.org/abs/2310.04552}{{\normalfont [arXiv:2310.04552]}}.
\newblock {\url{https://doi.org/10.1088/1361-6382/ad72ca}}.

\bibitem[Gamba et~al.(2024)Gamba, Chiaramello, and Neogi]{Gamba:2024cvy}
Gamba, R.; Chiaramello, D.; Neogi, S.
\newblock {Toward efficient effective-one-body models for generic, nonplanar
  orbits}.
\newblock {\em Phys. Rev. D} {\bf 2024}, {\em 110},~024031,
  \href{https://arxiv.org/abs/2404.15408}{{\normalfont [arXiv:2404.15408]}}.
\newblock {\url{https://doi.org/10.1103/PhysRevD.110.024031}}.

\bibitem[Paul et~al.(2025)Paul, Maurya, Henry, Sharma, Satheesh, Divyajyoti,
  Kumar, and Mishra]{Paul:2024ujx}
Paul, K.; Maurya, A.; Henry, Q.; Sharma, K.; Satheesh, P.; Divyajyoti.; Kumar,
  P.; Mishra, C.K.
\newblock {Eccentric, spinning, inspiral-merger-ringdown waveform model with
  higher modes for the detection and characterization of binary black holes}.
\newblock {\em Phys. Rev. D} {\bf 2025}, {\em 111},~084074,
  \href{https://arxiv.org/abs/2409.13866}{{\normalfont [arXiv:2409.13866]}}.
\newblock {\url{https://doi.org/10.1103/PhysRevD.111.084074}}.

\bibitem[Gamboa et~al.(2025)]{Gamboa:2024hli}
Gamboa, A.;  et~al.
\newblock {Accurate waveforms for eccentric, aligned-spin binary black holes:
  The multipolar effective-one-body model SEOBNRv5EHM}.
\newblock {\em Phys. Rev. D} {\bf 2025}, {\em 112},~044038,
  \href{https://arxiv.org/abs/2412.12823}{{\normalfont [arXiv:2412.12823]}}.
\newblock {\url{https://doi.org/10.1103/jxrc-z298}}.

\bibitem[Gamboa et~al.(2026)Gamboa, Pompili, Buonanno, Sebastiani, Enficiaud,
  Boyle, Kidder, Pfeiffer, Ramos-Buades, and Scheel]{Gamboa:2026SEOBNRv6EPHM}
Gamboa, A.; Pompili, L.; Buonanno, A.; Sebastiani, L.; Enficiaud, R.; Boyle,
  M.; Kidder, L.E.; Pfeiffer, H.P.; Ramos-Buades, A.; Scheel, M.A.
\newblock {Enabling gravitational-wave astronomy with spin-precessing black
  holes on generic orbits},  2026,
  \href{https://arxiv.org/abs/2609.01568}{{\normalfont [arXiv:2609.01568]}}.

\bibitem[Nee et~al.(2026)]{Nee:2025nmh}
Nee, P.J.;  et~al.
\newblock {Eccentric binary black holes: A new framework for numerical
  relativity waveform surrogates}.
\newblock {\em Phys. Rev. Res.} {\bf 2026}, {\em 8},~023362,
  \href{https://arxiv.org/abs/2510.00106}{{\normalfont [arXiv:2510.00106]}}.
\newblock {\url{https://doi.org/10.1103/5m8n-r746}}.

\bibitem[Biscoveanu et~al.(2021)Biscoveanu, Isi, Varma, and
  Vitale]{Biscoveanu:2021nvg}
Biscoveanu, S.; Isi, M.; Varma, V.; Vitale, S.
\newblock {Measuring the spins of heavy binary black holes}.
\newblock {\em Phys. Rev. D} {\bf 2021}, {\em 104},~103018,
  \href{https://arxiv.org/abs/2106.06492}{{\normalfont [arXiv:2106.06492]}}.
\newblock {\url{https://doi.org/10.1103/PhysRevD.104.103018}}.

\bibitem[Miller et~al.(2024)Miller, Isi, Chatziioannou, Varma, and
  Mandel]{Miller:2023ncs}
Miller, S.J.; Isi, M.; Chatziioannou, K.; Varma, V.; Mandel, I.
\newblock {GW190521: Tracing imprints of spin-precession on the most massive
  black hole binary}.
\newblock {\em Phys. Rev. D} {\bf 2024}, {\em 109},~024024,
  \href{https://arxiv.org/abs/2310.01544}{{\normalfont [arXiv:2310.01544]}}.
\newblock {\url{https://doi.org/10.1103/PhysRevD.109.024024}}.

\bibitem[Miller et~al.(2025)Miller, Isi, Chatziioannou, Varma, and
  Hourihane]{Miller:2025eak}
Miller, S.J.; Isi, M.; Chatziioannou, K.; Varma, V.; Hourihane, S.
\newblock {Measuring spin precession from massive black hole binaries with
  gravitational waves: Insights from time-domain signal morphology}.
\newblock {\em Phys. Rev. D} {\bf 2025}, {\em 112},~104046,
  \href{https://arxiv.org/abs/2505.14573}{{\normalfont [arXiv:2505.14573]}}.
\newblock {\url{https://doi.org/10.1103/xq5g-zm7z}}.

\bibitem[Abac et~al.(2026)]{LIGOScientific:2026oim}
Abac, A.G.;  et~al.
\newblock {GWTC-5.0: Tests of General Relativity},  2026,
  \href{https://arxiv.org/abs/2607.19293}{{\normalfont [arXiv:2607.19293]}}.

\bibitem[Berti et~al.(2026)]{Berti:2025hly}
Berti, E.;  et~al.
\newblock {Black hole spectroscopy: from theory to experiment}.
\newblock {\em Class. Quant. Grav.} {\bf 2026}, {\em 43},~123001,
  \href{https://arxiv.org/abs/2505.23895}{{\normalfont [arXiv:2505.23895]}}.
\newblock {\url{https://doi.org/10.1088/1361-6382/ae59e2}}.

\bibitem[Regge and Wheeler(1957)]{Regge:1957td}
Regge, T.; Wheeler, J.A.
\newblock {Stability of a Schwarzschild singularity}.
\newblock {\em Phys. Rev.} {\bf 1957}, {\em 108},~1063--1069.
\newblock {\url{https://doi.org/10.1103/PhysRev.108.1063}}.

\bibitem[Zerilli(1970)]{Zerilli:1970se}
Zerilli, F.J.
\newblock {Effective potential for even parity Regge-Wheeler gravitational
  perturbation equations}.
\newblock {\em Phys. Rev. Lett.} {\bf 1970}, {\em 24},~737--738.
\newblock {\url{https://doi.org/10.1103/PhysRevLett.24.737}}.

\bibitem[Teukolsky(1973)]{Teukolsky:1973ha}
Teukolsky, S.A.
\newblock {Perturbations of a rotating black hole. 1. Fundamental equations for
  gravitational electromagnetic and neutrino field perturbations}.
\newblock {\em Astrophys. J.} {\bf 1973}, {\em 185},~635--647.
\newblock {\url{https://doi.org/10.1086/152444}}.

\bibitem[Vishveshwara(1970)]{Vishveshwara:1970zz}
Vishveshwara, C.V.
\newblock {Scattering of Gravitational Radiation by a Schwarzschild
  Black-hole}.
\newblock {\em Nature} {\bf 1970}, {\em 227},~936--938.
\newblock {\url{https://doi.org/10.1038/227936a0}}.

\bibitem[Press(1971)]{Press:1971wr}
Press, W.H.
\newblock {Long Wave Trains of Gravitational Waves from a Vibrating Black
  Hole}.
\newblock {\em Astrophys. J. Lett.} {\bf 1971}, {\em 170},~L105--L108.
\newblock {\url{https://doi.org/10.1086/180849}}.

\bibitem[Chandrasekhar and Detweiler(1975)]{Chandrasekhar:1975zza}
Chandrasekhar, S.; Detweiler, S.L.
\newblock {The quasi-normal modes of the Schwarzschild black hole}.
\newblock {\em Proc. Roy. Soc. Lond. A} {\bf 1975}, {\em 344},~441--452.
\newblock {\url{https://doi.org/10.1098/rspa.1975.0112}}.

\bibitem[Kokkotas and Schmidt(1999)]{Kokkotas:1999bd}
Kokkotas, K.D.; Schmidt, B.G.
\newblock {Quasinormal modes of stars and black holes}.
\newblock {\em Living Rev. Rel.} {\bf 1999}, {\em 2},~2,
  \href{https://arxiv.org/abs/gr-qc/9909058}{{\normalfont
  [arXiv:gr-qc/9909058]}}.
\newblock {\url{https://doi.org/10.12942/lrr-1999-2}}.

\bibitem[Nollert(1999)]{Nollert:1999ji}
Nollert, H.P.
\newblock {TOPICAL REVIEW: Quasinormal modes: the characteristic `sound' of
  black holes and neutron stars}.
\newblock {\em Class. Quant. Grav.} {\bf 1999}, {\em 16},~R159--R216.
\newblock {\url{https://doi.org/10.1088/0264-9381/16/12/201}}.

\bibitem[Berti et~al.(2009)Berti, Cardoso, and Starinets]{Berti:2009kk}
Berti, E.; Cardoso, V.; Starinets, A.O.
\newblock {Quasinormal modes of black holes and black branes}.
\newblock {\em Class. Quant. Grav.} {\bf 2009}, {\em 26},~163001,
  \href{https://arxiv.org/abs/0905.2975}{{\normalfont [arXiv:0905.2975]}}.
\newblock {\url{https://doi.org/10.1088/0264-9381/26/16/163001}}.

\bibitem[Israel(1967)]{Israel:1967wq}
Israel, W.
\newblock {Event horizons in static vacuum space-times}.
\newblock {\em Phys. Rev.} {\bf 1967}, {\em 164},~1776--1779.
\newblock {\url{https://doi.org/10.1103/PhysRev.164.1776}}.

\bibitem[Carter(1971)]{Carter:1971zc}
Carter, B.
\newblock {Axisymmetric Black Hole Has Only Two Degrees of Freedom}.
\newblock {\em Phys. Rev. Lett.} {\bf 1971}, {\em 26},~331--333.
\newblock {\url{https://doi.org/10.1103/PhysRevLett.26.331}}.

\bibitem[Hawking(1972)]{Hawking:1971vc}
Hawking, S.W.
\newblock {Black holes in general relativity}.
\newblock {\em Commun. Math. Phys.} {\bf 1972}, {\em 25},~152--166.
\newblock {\url{https://doi.org/10.1007/BF01877517}}.

\bibitem[Robinson(1975)]{Robinson:1975bv}
Robinson, D.C.
\newblock {Uniqueness of the Kerr black hole}.
\newblock {\em Phys. Rev. Lett.} {\bf 1975}, {\em 34},~905--906.
\newblock {\url{https://doi.org/10.1103/PhysRevLett.34.905}}.

\bibitem[Detweiler(1980)]{Detweiler:1980gk}
Detweiler, S.L.
\newblock {BLACK HOLES AND GRAVITATIONAL WAVES. III. THE RESONANT FREQUENCIES
  OF ROTATING HOLES}.
\newblock {\em Astrophys. J.} {\bf 1980}, {\em 239},~292--295.
\newblock {\url{https://doi.org/10.1086/158109}}.

\bibitem[Dreyer et~al.(2004)Dreyer, Kelly, Krishnan, Finn, Garrison, and
  Lopez-Aleman]{Dreyer:2003bv}
Dreyer, O.; Kelly, B.J.; Krishnan, B.; Finn, L.S.; Garrison, D.; Lopez-Aleman,
  R.
\newblock {Black hole spectroscopy: Testing general relativity through
  gravitational wave observations}.
\newblock {\em Class. Quant. Grav.} {\bf 2004}, {\em 21},~787--804,
  \href{https://arxiv.org/abs/gr-qc/0309007}{{\normalfont
  [arXiv:gr-qc/0309007]}}.
\newblock {\url{https://doi.org/10.1088/0264-9381/21/4/003}}.

\bibitem[Echeverria(1989)]{Echeverria:1989hg}
Echeverria, F.
\newblock {Gravitational Wave Measurements of the Mass and Angular Momentum of
  a Black Hole}.
\newblock {\em Phys. Rev. D} {\bf 1989}, {\em 40},~3194--3203.
\newblock {\url{https://doi.org/10.1103/PhysRevD.40.3194}}.

\bibitem[Finn(1992)]{Finn:1992wt}
Finn, L.S.
\newblock {Detection, measurement and gravitational radiation}.
\newblock {\em Phys. Rev. D} {\bf 1992}, {\em 46},~5236--5249,
  \href{https://arxiv.org/abs/gr-qc/9209010}{{\normalfont
  [arXiv:gr-qc/9209010]}}.
\newblock {\url{https://doi.org/10.1103/PhysRevD.46.5236}}.

\bibitem[Kamaretsos et~al.(2012{\natexlab{a}})Kamaretsos, Hannam, Husa, and
  Sathyaprakash]{Kamaretsos:2011um}
Kamaretsos, I.; Hannam, M.; Husa, S.; Sathyaprakash, B.S.
\newblock {Black-hole hair loss: learning about binary progenitors from
  ringdown signals}.
\newblock {\em Phys. Rev. D} {\bf 2012}, {\em 85},~024018,
  \href{https://arxiv.org/abs/1107.0854}{{\normalfont [arXiv:1107.0854]}}.
\newblock {\url{https://doi.org/10.1103/PhysRevD.85.024018}}.

\bibitem[Kamaretsos et~al.(2012{\natexlab{b}})Kamaretsos, Hannam, and
  Sathyaprakash]{Kamaretsos:2012bs}
Kamaretsos, I.; Hannam, M.; Sathyaprakash, B.
\newblock {Is black-hole ringdown a memory of its progenitor?}
\newblock {\em Phys. Rev. Lett.} {\bf 2012}, {\em 109},~141102,
  \href{https://arxiv.org/abs/1207.0399}{{\normalfont [arXiv:1207.0399]}}.
\newblock {\url{https://doi.org/10.1103/PhysRevLett.109.141102}}.

\bibitem[London et~al.(2014)London, Shoemaker, and Healy]{London:2014cma}
London, L.; Shoemaker, D.; Healy, J.
\newblock {Modeling ringdown: Beyond the fundamental quasinormal modes}.
\newblock {\em Phys. Rev. D} {\bf 2014}, {\em 90},~124032,
  \href{https://arxiv.org/abs/1404.3197}{{\normalfont [arXiv:1404.3197]}}.
\newblock [Erratum: Phys.Rev.D 94, 069902 (2016)],
  {\url{https://doi.org/10.1103/PhysRevD.90.124032}}.

\bibitem[Hughes et~al.(2019)Hughes, Apte, Khanna, and Lim]{Hughes:2019zmt}
Hughes, S.A.; Apte, A.; Khanna, G.; Lim, H.
\newblock {Learning about black hole binaries from their ringdown spectra}.
\newblock {\em Phys. Rev. Lett.} {\bf 2019}, {\em 123},~161101,
  \href{https://arxiv.org/abs/1901.05900}{{\normalfont [arXiv:1901.05900]}}.
\newblock {\url{https://doi.org/10.1103/PhysRevLett.123.161101}}.

\bibitem[Zhu et~al.(2025)]{Zhu:2023fnf}
Zhu, H.;  et~al.
\newblock {Black hole spectroscopy for precessing binary black hole
  coalescences}.
\newblock {\em Phys. Rev. D} {\bf 2025}, {\em 111},~064052,
  \href{https://arxiv.org/abs/2312.08588}{{\normalfont [arXiv:2312.08588]}}.
\newblock {\url{https://doi.org/10.1103/PhysRevD.111.064052}}.

\bibitem[Abac et~al.(2026)]{LIGOScientific:2026wfs}
Abac, A.G.;  et~al.
\newblock {GWTC-5.0: Observations from the Second Part of the Fourth
  LIGO-Virgo-KAGRA Observing Run and Updates to the Gravitational-Wave
  Transient Catalog},  2026,
  \href{https://arxiv.org/abs/2605.27225}{{\normalfont [arXiv:2605.27225]}}.

\bibitem[Abbott et~al.(2016)]{LIGOScientific:2016aoc}
Abbott, B.P.;  et~al.
\newblock {Observation of Gravitational Waves from a Binary Black Hole Merger}.
\newblock {\em Phys. Rev. Lett.} {\bf 2016}, {\em 116},~061102,
  \href{https://arxiv.org/abs/1602.03837}{{\normalfont [arXiv:1602.03837]}}.
\newblock {\url{https://doi.org/10.1103/PhysRevLett.116.061102}}.

\bibitem[Abbott et~al.(2020)]{LIGOScientific:2020iuh}
Abbott, R.;  et~al.
\newblock {GW190521: A Binary Black Hole Merger with a Total Mass of $150
  M_{\odot}$}.
\newblock {\em Phys. Rev. Lett.} {\bf 2020}, {\em 125},~101102,
  \href{https://arxiv.org/abs/2009.01075}{{\normalfont [arXiv:2009.01075]}}.
\newblock {\url{https://doi.org/10.1103/PhysRevLett.125.101102}}.

\bibitem[Abac et~al.(2025)]{LIGOScientific:2025rid}
Abac, A.G.;  et~al.
\newblock {GW250114: Testing Hawking{\textquoteright}s Area Law and the Kerr
  Nature of Black Holes}.
\newblock {\em Phys. Rev. Lett.} {\bf 2025}, {\em 135},~111403,
  \href{https://arxiv.org/abs/2509.08054}{{\normalfont [arXiv:2509.08054]}}.
\newblock {\url{https://doi.org/10.1103/kw5g-d732}}.

\bibitem[Gibbons(1975)]{Gibbons:1975kk}
Gibbons, G.W.
\newblock {Vacuum Polarization and the Spontaneous Loss of Charge by Black
  Holes}.
\newblock {\em Commun. Math. Phys.} {\bf 1975}, {\em 44},~245--264.
\newblock {\url{https://doi.org/10.1007/BF01609829}}.

\bibitem[Wald(1974)]{Wald:1974np}
Wald, R.M.
\newblock {Black hole in a uniform magnetic field}.
\newblock {\em Phys. Rev. D} {\bf 1974}, {\em 10},~1680--1685.
\newblock {\url{https://doi.org/10.1103/PhysRevD.10.1680}}.

\bibitem[{Zaja\v{c}ek} and {Tursunov}(2019)]{Zajacek:2019kla}
{Zaja\v{c}ek}, M.; {Tursunov}, A.
\newblock {The Electric Charge of Black Holes: Is It Really Always Negligible?}
\newblock {\em The Observatory} {\bf 2019}, {\em 139},~231--236,
  \href{https://arxiv.org/abs/1904.04654}{{\normalfont [arXiv:1904.04654]}}.
\newblock {\url{https://doi.org/10.48550/arXiv.1904.04654}}.

\bibitem[Kerr(1963)]{Kerr:1963ud}
Kerr, R.P.
\newblock {Gravitational field of a spinning mass as an example of
  algebraically special metrics}.
\newblock {\em Phys. Rev. Lett.} {\bf 1963}, {\em 11},~237--238.
\newblock {\url{https://doi.org/10.1103/PhysRevLett.11.237}}.

\bibitem[Press and Teukolsky(1973)]{Press:1973zz}
Press, W.H.; Teukolsky, S.A.
\newblock {Perturbations of a Rotating Black Hole. II. Dynamical Stability of
  the Kerr Metric}.
\newblock {\em Astrophys. J.} {\bf 1973}, {\em 185},~649--674.
\newblock {\url{https://doi.org/10.1086/152445}}.

\bibitem[Leaver(1985)]{Leaver:1985ax}
Leaver, E.W.
\newblock {An Analytic representation for the quasi normal modes of Kerr black
  holes}.
\newblock {\em Proc. Roy. Soc. Lond. A} {\bf 1985}, {\em 402},~285--298.
\newblock {\url{https://doi.org/10.1098/rspa.1985.0119}}.

\bibitem[Price(1972{\natexlab{a}})]{Price:1971fb}
Price, R.H.
\newblock {Nonspherical perturbations of relativistic gravitational collapse.
  I. Scalar and gravitational perturbations}.
\newblock {\em Phys. Rev. D} {\bf 1972}, {\em 5},~2419--2438.
\newblock {\url{https://doi.org/10.1103/PhysRevD.5.2419}}.

\bibitem[Price(1972{\natexlab{b}})]{Price:1972pw}
Price, R.H.
\newblock {Nonspherical Perturbations of Relativistic Gravitational Collapse.
  II. Integer-Spin, Zero-Rest-Mass Fields}.
\newblock {\em Phys. Rev. D} {\bf 1972}, {\em 5},~2439--2454.
\newblock {\url{https://doi.org/10.1103/PhysRevD.5.2439}}.

\bibitem[Leaver(1986)]{Leaver:1986gd}
Leaver, E.W.
\newblock {Spectral decomposition of the perturbation response of the
  Schwarzschild geometry}.
\newblock {\em Phys. Rev. D} {\bf 1986}, {\em 34},~384--408.
\newblock {\url{https://doi.org/10.1103/PhysRevD.34.384}}.

\bibitem[Gundlach et~al.(1994)Gundlach, Price, and Pullin]{Gundlach:1993tp}
Gundlach, C.; Price, R.H.; Pullin, J.
\newblock {Late time behavior of stellar collapse and explosions: 1. Linearized
  perturbations}.
\newblock {\em Phys. Rev. D} {\bf 1994}, {\em 49},~883--889,
  \href{https://arxiv.org/abs/gr-qc/9307009}{{\normalfont
  [arXiv:gr-qc/9307009]}}.
\newblock {\url{https://doi.org/10.1103/PhysRevD.49.883}}.

\bibitem[Isi and Farr(2021)]{Isi:2021iql}
Isi, M.; Farr, W.M.
\newblock {Analyzing black-hole ringdowns},
  \href{https://arxiv.org/abs/2107.05609}{{\normalfont [arXiv:2107.05609]}}.

\bibitem[Berti et~al.(2006)Berti, Cardoso, and Will]{Berti:2005ys}
Berti, E.; Cardoso, V.; Will, C.M.
\newblock {On gravitational-wave spectroscopy of massive black holes with the
  space interferometer LISA}.
\newblock {\em Phys. Rev. D} {\bf 2006}, {\em 73},~064030,
  \href{https://arxiv.org/abs/gr-qc/0512160}{{\normalfont
  [arXiv:gr-qc/0512160]}}.
\newblock {\url{https://doi.org/10.1103/PhysRevD.73.064030}}.

\bibitem[Dhani(2021)]{Dhani:2020nik}
Dhani, A.
\newblock {Importance of mirror modes in binary black hole ringdown waveform}.
\newblock {\em Phys. Rev. D} {\bf 2021}, {\em 103},~104048,
  \href{https://arxiv.org/abs/2010.08602}{{\normalfont [arXiv:2010.08602]}}.
\newblock {\url{https://doi.org/10.1103/PhysRevD.103.104048}}.

\bibitem[Li et~al.(2022)Li, Sun, Lo, Payne, and Chen]{Li:2021wgz}
Li, X.; Sun, L.; Lo, R.K.L.; Payne, E.; Chen, Y.
\newblock {Angular emission patterns of remnant black holes}.
\newblock {\em Phys. Rev. D} {\bf 2022}, {\em 105},~024016,
  \href{https://arxiv.org/abs/2110.03116}{{\normalfont [arXiv:2110.03116]}}.
\newblock {\url{https://doi.org/10.1103/PhysRevD.105.024016}}.

\bibitem[Dyer and Moore(2026)]{Dyer:2025hdt}
Dyer, R.; Moore, C.J.
\newblock {Quasinormal Mode Content of Binary Black Hole Ringdowns}.
\newblock {\em Phys. Rev. Lett.} {\bf 2026}, {\em 136},~191403,
  \href{https://arxiv.org/abs/2510.13954}{{\normalfont [arXiv:2510.13954]}}.
\newblock {\url{https://doi.org/10.1103/ptmd-rz1t}}.

\bibitem[Cook and Zalutskiy(2014)]{Cook:2014cta}
Cook, G.B.; Zalutskiy, M.
\newblock {Gravitational perturbations of the Kerr geometry: High-accuracy
  study}.
\newblock {\em Phys. Rev. D} {\bf 2014}, {\em 90},~124021,
  \href{https://arxiv.org/abs/1410.7698}{{\normalfont [arXiv:1410.7698]}}.
\newblock {\url{https://doi.org/10.1103/PhysRevD.90.124021}}.

\bibitem[Stein(2019)]{Stein:2019mop}
Stein, L.C.
\newblock {qnm: A Python package for calculating Kerr quasinormal modes,
  separation constants, and spherical-spheroidal mixing coefficients}.
\newblock {\em J. Open Source Softw.} {\bf 2019}, {\em 4},~1683,
  \href{https://arxiv.org/abs/1908.10377}{{\normalfont [arXiv:1908.10377]}}.
\newblock {\url{https://doi.org/10.21105/joss.01683}}.

\bibitem[Yang et~al.(2013)Yang, Zhang, Zimmerman, Nichols, Berti, and
  Chen]{Yang:2012pj}
Yang, H.; Zhang, F.; Zimmerman, A.; Nichols, D.A.; Berti, E.; Chen, Y.
\newblock {Branching of quasinormal modes for nearly extremal Kerr black
  holes}.
\newblock {\em Phys. Rev. D} {\bf 2013}, {\em 87},~041502,
  \href{https://arxiv.org/abs/1212.3271}{{\normalfont [arXiv:1212.3271]}}.
\newblock {\url{https://doi.org/10.1103/PhysRevD.87.041502}}.

\bibitem[London(2020)]{London:2018gaq}
London, L.T.
\newblock {Modeling ringdown. II. Aligned-spin binary black holes, implications
  for data analysis and fundamental theory}.
\newblock {\em Phys. Rev. D} {\bf 2020}, {\em 102},~084052,
  \href{https://arxiv.org/abs/1801.08208}{{\normalfont [arXiv:1801.08208]}}.
\newblock {\url{https://doi.org/10.1103/PhysRevD.102.084052}}.

\bibitem[Jim{\'e}nez~Forteza et~al.(2020)Jim{\'e}nez~Forteza, Bhagwat, Pani,
  and Ferrari]{JimenezForteza:2020cve}
Jim{\'e}nez~Forteza, X.; Bhagwat, S.; Pani, P.; Ferrari, V.
\newblock {Spectroscopy of binary black hole ringdown using overtones and
  angular modes}.
\newblock {\em Phys. Rev. D} {\bf 2020}, {\em 102},~044053,
  \href{https://arxiv.org/abs/2005.03260}{{\normalfont [arXiv:2005.03260]}}.
\newblock {\url{https://doi.org/10.1103/PhysRevD.102.044053}}.

\bibitem[Cheung et~al.(2024)Cheung, Berti, Baibhav, and
  Cotesta]{Cheung:2023vki}
Cheung, M.H.Y.; Berti, E.; Baibhav, V.; Cotesta, R.
\newblock {Extracting linear and nonlinear quasinormal modes from black hole
  merger simulations}.
\newblock {\em Phys. Rev. D} {\bf 2024}, {\em 109},~044069,
  \href{https://arxiv.org/abs/2310.04489}{{\normalfont [arXiv:2310.04489]}}.
\newblock [Errata: \href{https://doi.org/10.1103/PhysRevD.110.049902}{Phys.
  Rev. D 110, 049902 (2024)} and \href{https://doi.org/10.1103/x2qn-6yg5}{Phys.
  Rev. D 112, 049901 (2025)}],
  {\url{https://doi.org/10.1103/PhysRevD.109.044069}}.

\bibitem[Maga\~na Zertuche et~al.(2025)]{MaganaZertuche:2024ajz}
Maga\~na Zertuche, L.;  et~al.
\newblock {High-precision ringdown surrogate model for nonprecessing binary
  black holes}.
\newblock {\em Phys. Rev. D} {\bf 2025}, {\em 112},~024077,
  \href{https://arxiv.org/abs/2408.05300}{{\normalfont [arXiv:2408.05300]}}.
\newblock {\url{https://doi.org/10.1103/q7sy-g3kl}}.

\bibitem[Pacilio et~al.(2024)Pacilio, Bhagwat, Nobili, and
  Gerosa]{Pacilio:2024tdl}
Pacilio, C.; Bhagwat, S.; Nobili, F.; Gerosa, D.
\newblock {Flexible mapping of ringdown amplitudes for nonprecessing binary
  black holes}.
\newblock {\em Phys. Rev. D} {\bf 2024}, {\em 110},~103037,
  \href{https://arxiv.org/abs/2408.05276}{{\normalfont [arXiv:2408.05276]}}.
\newblock {\url{https://doi.org/10.1103/PhysRevD.110.103037}}.

\bibitem[Nobili et~al.(2025)Nobili, Bhagwat, Pacilio, and
  Gerosa]{Nobili:2025ydt}
Nobili, F.; Bhagwat, S.; Pacilio, C.; Gerosa, D.
\newblock {Ringdown mode amplitudes of precessing binary black holes}.
\newblock {\em Phys. Rev. D} {\bf 2025}, {\em 112},~044058,
  \href{https://arxiv.org/abs/2504.17021}{{\normalfont [arXiv:2504.17021]}}.
\newblock {\url{https://doi.org/10.1103/cl3k-3xt2}}.

\bibitem[Anselmo et~al.(2026)Anselmo, Pacilio, and Gerosa]{Anselmo:2025ehx}
Anselmo, C.; Pacilio, C.; Gerosa, D.
\newblock {Black-hole ringdown with templates capturing spin precession: A
  reanalysis of GW190521}.
\newblock {\em Phys. Rev. D} {\bf 2026}, {\em 113},~124047,
  \href{https://arxiv.org/abs/2512.05193}{{\normalfont [arXiv:2512.05193]}}.
\newblock {\url{https://doi.org/10.1103/52cd-81m5}}.

\bibitem[Khusid et~al.(2026)Khusid, Farr, and Isi]{Khusid:2026rka}
Khusid, N.; Farr, W.M.; Isi, M.
\newblock {Polarization analysis of ringdown signals}.
\newblock {\em Phys. Rev. D} {\bf 2026}, {\em 114},~084069,
  \href{https://arxiv.org/abs/2605.15271}{{\normalfont [arXiv:2605.15271]}}.
\newblock {\url{https://doi.org/10.1103/c18t-g86s}}.

\bibitem[Buonanno et~al.(2007)Buonanno, Cook, and Pretorius]{Buonanno:2006ui}
Buonanno, A.; Cook, G.B.; Pretorius, F.
\newblock {Inspiral, merger and ring-down of equal-mass black-hole binaries}.
\newblock {\em Phys. Rev. D} {\bf 2007}, {\em 75},~124018,
  \href{https://arxiv.org/abs/gr-qc/0610122}{{\normalfont
  [arXiv:gr-qc/0610122]}}.
\newblock {\url{https://doi.org/10.1103/PhysRevD.75.124018}}.

\bibitem[Giesler et~al.(2019)Giesler, Isi, Scheel, and
  Teukolsky]{Giesler:2019uxc}
Giesler, M.; Isi, M.; Scheel, M.A.; Teukolsky, S.
\newblock {Black Hole Ringdown: The Importance of Overtones}.
\newblock {\em Phys. Rev. X} {\bf 2019}, {\em 9},~041060,
  \href{https://arxiv.org/abs/1903.08284}{{\normalfont [arXiv:1903.08284]}}.
\newblock {\url{https://doi.org/10.1103/PhysRevX.9.041060}}.

\bibitem[Giesler et~al.(2025)]{Giesler:2024hcr}
Giesler, M.;  et~al.
\newblock {Overtones and nonlinearities in binary black hole ringdowns}.
\newblock {\em Phys. Rev. D} {\bf 2025}, {\em 111},~084041,
  \href{https://arxiv.org/abs/2411.11269}{{\normalfont [arXiv:2411.11269]}}.
\newblock {\url{https://doi.org/10.1103/PhysRevD.111.084041}}.

\bibitem[Mitman et~al.(2025)]{Mitman:2025hgy}
Mitman, K.;  et~al.
\newblock {Probing the ringdown perturbation in binary black hole coalescences
  with an improved quasinormal mode extraction algorithm}.
\newblock {\em Phys. Rev. D} {\bf 2025}, {\em 112},~064016,
  \href{https://arxiv.org/abs/2503.09678}{{\normalfont [arXiv:2503.09678]}}.
\newblock {\url{https://doi.org/10.1103/qq1g-jlnw}}.

\bibitem[Berti et~al.(2007)Berti, Cardoso, Gonzalez, Sperhake, Hannam, Husa,
  and Bruegmann]{Berti:2007fi}
Berti, E.; Cardoso, V.; Gonzalez, J.A.; Sperhake, U.; Hannam, M.; Husa, S.;
  Bruegmann, B.
\newblock {Inspiral, merger and ringdown of unequal mass black hole binaries: A
  Multipolar analysis}.
\newblock {\em Phys. Rev. D} {\bf 2007}, {\em 76},~064034,
  \href{https://arxiv.org/abs/gr-qc/0703053}{{\normalfont
  [arXiv:gr-qc/0703053]}}.
\newblock {\url{https://doi.org/10.1103/PhysRevD.76.064034}}.

\bibitem[Carullo(2024)]{Carullo:2024smg}
Carullo, G.
\newblock {Ringdown amplitudes of nonspinning eccentric binaries}.
\newblock {\em JCAP} {\bf 2024}, {\em 10},~061,
  \href{https://arxiv.org/abs/2406.19442}{{\normalfont [arXiv:2406.19442]}}.
\newblock {\url{https://doi.org/10.1088/1475-7516/2024/10/061}}.

\bibitem[Lim et~al.(2019)Lim, Khanna, Apte, and Hughes]{Lim:2019xrb}
Lim, H.; Khanna, G.; Apte, A.; Hughes, S.A.
\newblock {Exciting black hole modes via misaligned coalescences: II. The mode
  content of late-time coalescence waveforms}.
\newblock {\em Phys. Rev. D} {\bf 2019}, {\em 100},~084032,
  \href{https://arxiv.org/abs/1901.05902}{{\normalfont [arXiv:1901.05902]}}.
\newblock {\url{https://doi.org/10.1103/PhysRevD.100.084032}}.

\bibitem[Mitman et~al.(2024)]{Mitman:2024uss}
Mitman, K.;  et~al.
\newblock {A review of gravitational memory and BMS frame fixing in numerical
  relativity}.
\newblock {\em Class. Quant. Grav.} {\bf 2024}, {\em 41},~223001,
  \href{https://arxiv.org/abs/2405.08868}{{\normalfont [arXiv:2405.08868]}}.
\newblock {\url{https://doi.org/10.1088/1361-6382/ad83c2}}.

\bibitem[Maga{\~n}a~Zertuche et~al.(2022)]{MaganaZertuche:2021syq}
Maga{\~n}a~Zertuche, L.;  et~al.
\newblock {High precision ringdown modeling: Multimode fits and BMS frames}.
\newblock {\em Phys. Rev. D} {\bf 2022}, {\em 105},~104015,
  \href{https://arxiv.org/abs/2110.15922}{{\normalfont [arXiv:2110.15922]}}.
\newblock {\url{https://doi.org/10.1103/PhysRevD.105.104015}}.

\bibitem[Pani et~al.(2013)Pani, Berti, and Gualtieri]{Pani:2013ija}
Pani, P.; Berti, E.; Gualtieri, L.
\newblock {Gravitoelectromagnetic Perturbations of Kerr-Newman Black Holes:
  Stability and Isospectrality in the Slow-Rotation Limit}.
\newblock {\em Phys. Rev. Lett.} {\bf 2013}, {\em 110},~241103,
  \href{https://arxiv.org/abs/1304.1160}{{\normalfont [arXiv:1304.1160]}}.
\newblock {\url{https://doi.org/10.1103/PhysRevLett.110.241103}}.

\bibitem[Mark et~al.(2015)Mark, Yang, Zimmerman, and Chen]{Mark:2014aja}
Mark, Z.; Yang, H.; Zimmerman, A.; Chen, Y.
\newblock {Quasinormal modes of weakly charged Kerr-Newman spacetimes}.
\newblock {\em Phys. Rev. D} {\bf 2015}, {\em 91},~044025,
  \href{https://arxiv.org/abs/1409.5800}{{\normalfont [arXiv:1409.5800]}}.
\newblock {\url{https://doi.org/10.1103/PhysRevD.91.044025}}.

\bibitem[Dias et~al.(2015)Dias, Godazgar, and Santos]{Dias:2015wqa}
Dias, O.J.C.; Godazgar, M.; Santos, J.E.
\newblock {Linear Mode Stability of the Kerr-Newman Black Hole and Its
  Quasinormal Modes}.
\newblock {\em Phys. Rev. Lett.} {\bf 2015}, {\em 114},~151101,
  \href{https://arxiv.org/abs/1501.04625}{{\normalfont [arXiv:1501.04625]}}.
\newblock {\url{https://doi.org/10.1103/PhysRevLett.114.151101}}.

\bibitem[Dias et~al.(2022{\natexlab{a}})Dias, Godazgar, Santos, Carullo,
  Del~Pozzo, and Laghi]{Dias:2021yju}
Dias, O.J.C.; Godazgar, M.; Santos, J.E.; Carullo, G.; Del~Pozzo, W.; Laghi, D.
\newblock {Eigenvalue repulsions in the quasinormal spectra of the Kerr-Newman
  black hole}.
\newblock {\em Phys. Rev. D} {\bf 2022}, {\em 105},~084044,
  \href{https://arxiv.org/abs/2109.13949}{{\normalfont [arXiv:2109.13949]}}.
\newblock {\url{https://doi.org/10.1103/PhysRevD.105.084044}}.

\bibitem[Dias et~al.(2022{\natexlab{b}})Dias, Godazgar, and
  Santos]{Dias:2022oqm}
Dias, O.J.C.; Godazgar, M.; Santos, J.E.
\newblock {Eigenvalue repulsions and quasinormal mode spectra of Kerr-Newman:
  an extended study}.
\newblock {\em JHEP} {\bf 2022}, {\em 07},~076,
  \href{https://arxiv.org/abs/2205.13072}{{\normalfont [arXiv:2205.13072]}}.
\newblock {\url{https://doi.org/10.1007/JHEP07(2022)076}}.

\bibitem[Carullo et~al.(2022)Carullo, Laghi, Johnson-McDaniel, Del~Pozzo, Dias,
  Godazgar, and Santos]{Carullo:2021oxn}
Carullo, G.; Laghi, D.; Johnson-McDaniel, N.K.; Del~Pozzo, W.; Dias, O.J.C.;
  Godazgar, M.; Santos, J.E.
\newblock {Constraints on Kerr-Newman black holes from merger-ringdown
  gravitational-wave observations}.
\newblock {\em Phys. Rev. D} {\bf 2022}, {\em 105},~062009,
  \href{https://arxiv.org/abs/2109.13961}{{\normalfont [arXiv:2109.13961]}}.
\newblock {\url{https://doi.org/10.1103/PhysRevD.105.062009}}.

\bibitem[De~Amicis et~al.(2025)]{DeAmicis:2024eoy}
De~Amicis, M.;  et~al.
\newblock {Late-Time Tails in Nonlinear Evolutions of Merging Black Holes}.
\newblock {\em Phys. Rev. Lett.} {\bf 2025}, {\em 135},~171401,
  \href{https://arxiv.org/abs/2412.06887}{{\normalfont [arXiv:2412.06887]}}.
\newblock {\url{https://doi.org/10.1103/2brx-xnyr}}.

\bibitem[Andersson(1997)]{Andersson:1996cm}
Andersson, N.
\newblock {Evolving test fields in a black hole geometry}.
\newblock {\em Phys. Rev. D} {\bf 1997}, {\em 55},~468--479,
  \href{https://arxiv.org/abs/gr-qc/9607064}{{\normalfont
  [arXiv:gr-qc/9607064]}}.
\newblock {\url{https://doi.org/10.1103/PhysRevD.55.468}}.

\bibitem[Chavda et~al.(2025)Chavda, Lagos, and Hui]{Chavda:2024awq}
Chavda, A.; Lagos, M.; Hui, L.
\newblock {The impact of initial conditions on quasi-normal modes}.
\newblock {\em JCAP} {\bf 2025}, {\em 07},~084,
  \href{https://arxiv.org/abs/2412.03435}{{\normalfont [arXiv:2412.03435]}}.
\newblock {\url{https://doi.org/10.1088/1475-7516/2025/07/084}}.

\bibitem[De~Amicis et~al.(2026)De~Amicis, Cannizzaro, Carullo, and
  Sberna]{DeAmicis:2025xuh}
De~Amicis, M.; Cannizzaro, E.; Carullo, G.; Sberna, L.
\newblock {Dynamical quasinormal mode excitation}.
\newblock {\em Phys. Rev. D} {\bf 2026}, {\em 113},~024048,
  \href{https://arxiv.org/abs/2506.21668}{{\normalfont [arXiv:2506.21668]}}.
\newblock {\url{https://doi.org/10.1103/bgjv-lvyd}}.

\bibitem[Oshita et~al.(2025)Oshita, Ma, Chen, and Yang]{Oshita:2025qmn}
Oshita, N.; Ma, S.; Chen, Y.; Yang, H.
\newblock {Probing Direct Waves in Black Hole Ringdowns},  2025,
  \href{https://arxiv.org/abs/2509.09165}{{\normalfont [arXiv:2509.09165]}}.

\bibitem[Lu et~al.(2026)Lu, Ma, Piccinni, Chen, and Sun]{Lu:2025vol}
Lu, N.; Ma, S.; Piccinni, O.J.; Chen, Y.; Sun, L.
\newblock {GW250114 reveals signatures of post-merger black-hole horizon}.
\newblock {\em Nature} {\bf 2026}, {\em 655},~71--75,
  \href{https://arxiv.org/abs/2510.01001}{{\normalfont [arXiv:2510.01001]}}.
\newblock {\url{https://doi.org/10.1038/s41586-026-10696-0}}.

\bibitem[Ma and Wang(2026)]{Ma:2026hcb}
Ma, S.; Wang, H.Y.
\newblock {Foundations of Direct Waves in Schwarzschild Ringdown},  2026,
  \href{https://arxiv.org/abs/2607.06677}{{\normalfont [arXiv:2607.06677]}}.

\bibitem[Sun et~al.(2026)Sun, Ma, Chen, Laeuger, Lu, and Chen]{Sun:2026mto}
Sun, L.; Ma, S.; Chen, P.P.; Laeuger, A.; Lu, N.; Chen, Y.
\newblock {Complex frequency evolution of direct waves from binary black hole
  mergers},  2026,  \href{https://arxiv.org/abs/2608.23209}{{\normalfont
  [arXiv:2608.23209]}}.

\bibitem[Laeuger et~al.(2026)Laeuger, Weller, Sun, Koro, Chen, Ma, and
  Chen]{Laeuger:2026nqk}
Laeuger, A.; Weller, C.; Sun, L.; Koro, A.; Chen, P.P.; Ma, S.; Chen, Y.
\newblock {Tracing source imprints on the gravitational direct wave},  2026,
  \href{https://arxiv.org/abs/2611.03632}{{\normalfont [arXiv:2611.03632]}}.

\bibitem[Kankani and McWilliams(2026)]{Kankani:2026byb}
Kankani, A.; McWilliams, S.T.
\newblock {Direct waves in black hole binary mergers: Insights from the
  backward one-body model}.
\newblock {\em Phys. Rev. D} {\bf 2026}, {\em 114},~084025,
  \href{https://arxiv.org/abs/2603.15474}{{\normalfont [arXiv:2603.15474]}}.
\newblock {\url{https://doi.org/10.1103/kjjd-nk8f}}.

\bibitem[Cheung(2026)]{Cheung:2026gfd}
Cheung, M.H.Y.
\newblock {How much of the black hole ringdown is sourced within the light
  ring?}
\newblock {\em Phys. Rev. D} {\bf 2026}, {\em 114},~L101502,
  \href{https://arxiv.org/abs/2608.29466}{{\normalfont [arXiv:2608.29466]}}.
\newblock {\url{https://doi.org/10.1103/l1mc-6hsz}}.

\bibitem[Dyer et~al.(2026)Dyer, Kankani, Marks, McWilliams, and
  Moore]{Dyer:2026sox}
Dyer, R.; Kankani, A.; Marks, G.A.; McWilliams, S.T.; Moore, C.J.
\newblock {Moving Beyond Quasinormal Modes and Reinterpreting Direct Waves in
  Binary Black Hole Merger-Ringdowns},  2026,
  \href{https://arxiv.org/abs/2610.25176}{{\normalfont [arXiv:2610.25176]}}.

\bibitem[Oshita(2024)]{Oshita:2023cjz}
Oshita, N.
\newblock {Greybody factors imprinted on black hole ringdowns: An alternative
  to superposed quasinormal modes}.
\newblock {\em Phys. Rev. D} {\bf 2024}, {\em 109},~104028,
  \href{https://arxiv.org/abs/2309.05725}{{\normalfont [arXiv:2309.05725]}}.
\newblock {\url{https://doi.org/10.1103/PhysRevD.109.104028}}.

\bibitem[Okabayashi and Oshita(2024)]{Okabayashi:2024qbz}
Okabayashi, K.; Oshita, N.
\newblock {Greybody factors imprinted on black hole ringdowns. II. Merging
  binary black holes}.
\newblock {\em Phys. Rev. D} {\bf 2024}, {\em 110},~064086,
  \href{https://arxiv.org/abs/2403.17487}{{\normalfont [arXiv:2403.17487]}}.
\newblock {\url{https://doi.org/10.1103/PhysRevD.110.064086}}.

\bibitem[Rosato et~al.(2026{\natexlab{a}})Rosato, De~Amicis, and
  Pani]{Rosato:2026moe}
Rosato, R.F.; De~Amicis, M.; Pani, P.
\newblock {Singular structures and causality of the Schwarzschild
  Green{\textquoteright}s function in the frequency domain}.
\newblock {\em Phys. Rev. D} {\bf 2026}, {\em 114},~024024,
  \href{https://arxiv.org/abs/2603.20490}{{\normalfont [arXiv:2603.20490]}}.
\newblock {\url{https://doi.org/10.1103/58mx-v2wz}}.

\bibitem[Rosato et~al.(2026{\natexlab{b}})Rosato, Yi, Berti, and
  Pani]{Rosato:2025ulx}
Rosato, R.F.; Yi, S.; Berti, E.; Pani, P.
\newblock {Modeling the frequency-domain ringdown amplitude of comparable-mass
  mergers with greybody factors}.
\newblock {\em Phys. Rev. D} {\bf 2026}, {\em 113},~064060,
  \href{https://arxiv.org/abs/2512.15877}{{\normalfont [arXiv:2512.15877]}}.
\newblock {\url{https://doi.org/10.1103/jqgb-mfg1}}.

\bibitem[Rosato et~al.(2026{\natexlab{c}})Rosato, Crescimbeni, Yi, Berti, and
  Pani]{Rosato:2026apq}
Rosato, R.F.; Crescimbeni, F.; Yi, S.; Berti, E.; Pani, P.
\newblock {Novel Ringdown Tests of General Relativity with Black Hole Graybody
  Factors}.
\newblock {\em Phys. Rev. Lett.} {\bf 2026}, {\em 137},~121402,
  \href{https://arxiv.org/abs/2604.11895}{{\normalfont [arXiv:2604.11895]}}.
\newblock {\url{https://doi.org/10.1103/37g5-r3k8}}.

\bibitem[Ioka and Nakano(2007)]{Ioka:2007ak}
Ioka, K.; Nakano, H.
\newblock {Second and higher-order quasi-normal modes in binary black hole
  mergers}.
\newblock {\em Phys. Rev. D} {\bf 2007}, {\em 76},~061503,
  \href{https://arxiv.org/abs/0704.3467}{{\normalfont [arXiv:0704.3467]}}.
\newblock {\url{https://doi.org/10.1103/PhysRevD.76.061503}}.

\bibitem[Nakano and Ioka(2007)]{Nakano:2007cj}
Nakano, H.; Ioka, K.
\newblock {Second Order Quasi-Normal Mode of the Schwarzschild Black Hole}.
\newblock {\em Phys. Rev. D} {\bf 2007}, {\em 76},~084007,
  \href{https://arxiv.org/abs/0708.0450}{{\normalfont [arXiv:0708.0450]}}.
\newblock {\url{https://doi.org/10.1103/PhysRevD.76.084007}}.

\bibitem[Lagos and Hui(2023)]{Lagos:2022otp}
Lagos, M.; Hui, L.
\newblock {Generation and propagation of nonlinear quasinormal modes of a
  Schwarzschild black hole}.
\newblock {\em Phys. Rev. D} {\bf 2023}, {\em 107},~044040,
  \href{https://arxiv.org/abs/2208.07379}{{\normalfont [arXiv:2208.07379]}}.
\newblock {\url{https://doi.org/10.1103/PhysRevD.107.044040}}.

\bibitem[Redondo-Yuste et~al.(2024)Redondo-Yuste, Carullo, Ripley, Berti, and
  Cardoso]{Redondo-Yuste:2023seq}
Redondo-Yuste, J.; Carullo, G.; Ripley, J.L.; Berti, E.; Cardoso, V.
\newblock {Spin dependence of black hole ringdown nonlinearities}.
\newblock {\em Phys. Rev. D} {\bf 2024}, {\em 109},~L101503,
  \href{https://arxiv.org/abs/2308.14796}{{\normalfont [arXiv:2308.14796]}}.
\newblock {\url{https://doi.org/10.1103/PhysRevD.109.L101503}}.

\bibitem[Ma and Yang(2024)]{Ma:2024qcv}
Ma, S.; Yang, H.
\newblock {Excitation of quadratic quasinormal modes for Kerr black holes}.
\newblock {\em Phys. Rev. D} {\bf 2024}, {\em 109},~104070,
  \href{https://arxiv.org/abs/2401.15516}{{\normalfont [arXiv:2401.15516]}}.
\newblock {\url{https://doi.org/10.1103/PhysRevD.109.104070}}.

\bibitem[Zhu et~al.(2024)]{Zhu:2024rej}
Zhu, H.;  et~al.
\newblock {Nonlinear effects in black hole ringdown from scattering
  experiments: Spin and initial data dependence of quadratic mode coupling}.
\newblock {\em Phys. Rev. D} {\bf 2024}, {\em 109},~104050,
  \href{https://arxiv.org/abs/2401.00805}{{\normalfont [arXiv:2401.00805]}}.
\newblock {\url{https://doi.org/10.1103/PhysRevD.109.104050}}.

\bibitem[Bucciotti et~al.(2024)Bucciotti, Juliano, Kuntz, and
  Trincherini]{Bucciotti:2024zyp}
Bucciotti, B.; Juliano, L.; Kuntz, A.; Trincherini, E.
\newblock {Quadratic quasinormal modes of a Schwarzschild black hole}.
\newblock {\em Phys. Rev. D} {\bf 2024}, {\em 110},~104048,
  \href{https://arxiv.org/abs/2405.06012}{{\normalfont [arXiv:2405.06012]}}.
\newblock {\url{https://doi.org/10.1103/PhysRevD.110.104048}}.

\bibitem[Bourg et~al.(2025)Bourg, Panosso~Macedo, Spiers, Leather, Bonga, and
  Pound]{Bourg:2024jme}
Bourg, P.; Panosso~Macedo, R.; Spiers, A.; Leather, B.; Bonga, B.; Pound, A.
\newblock {Quadratic Quasinormal Mode Dependence on Linear Mode Parity}.
\newblock {\em Phys. Rev. Lett.} {\bf 2025}, {\em 134},~061401,
  \href{https://arxiv.org/abs/2405.10270}{{\normalfont [arXiv:2405.10270]}}.
\newblock {\url{https://doi.org/10.1103/PhysRevLett.134.061401}}.

\bibitem[Khera and Yang(2026)]{Khera:2026lna}
Khera, N.; Yang, H.
\newblock {Cubic Quasinormal Modes in the Black-Hole Ringdown},
  \href{https://arxiv.org/abs/2610.20547}{{\normalfont [arXiv:2610.20547]}}.

\bibitem[Sberna et~al.(2022)Sberna, Bosch, East, Green, and
  Lehner]{Sberna:2021eui}
Sberna, L.; Bosch, P.; East, W.E.; Green, S.R.; Lehner, L.
\newblock {Nonlinear effects in the black hole ringdown: Absorption-induced
  mode excitation}.
\newblock {\em Phys. Rev. D} {\bf 2022}, {\em 105},~064046,
  \href{https://arxiv.org/abs/2112.11168}{{\normalfont [arXiv:2112.11168]}}.
\newblock {\url{https://doi.org/10.1103/PhysRevD.105.064046}}.

\bibitem[May et~al.(2024)May, Ma, Ripley, and East]{May:2024rrg}
May, T.; Ma, S.; Ripley, J.L.; East, W.E.
\newblock {Nonlinear effect of absorption on the ringdown of a spinning black
  hole}.
\newblock {\em Phys. Rev. D} {\bf 2024}, {\em 110},~084034,
  \href{https://arxiv.org/abs/2405.18303}{{\normalfont [arXiv:2405.18303]}}.
\newblock {\url{https://doi.org/10.1103/PhysRevD.110.084034}}.

\bibitem[Zhu et~al.(2024)]{Zhu:2024dyl}
Zhu, H.;  et~al.
\newblock {Imprints of changing mass and spin on black hole ringdown}.
\newblock {\em Phys. Rev. D} {\bf 2024}, {\em 110},~124028,
  \href{https://arxiv.org/abs/2404.12424}{{\normalfont [arXiv:2404.12424]}}.
\newblock {\url{https://doi.org/10.1103/PhysRevD.110.124028}}.

\bibitem[Cheung et~al.(2023)]{Cheung:2022rbm}
Cheung, M.H.Y.;  et~al.
\newblock {Nonlinear Effects in Black Hole Ringdown}.
\newblock {\em Phys. Rev. Lett.} {\bf 2023}, {\em 130},~081401,
  \href{https://arxiv.org/abs/2208.07374}{{\normalfont [arXiv:2208.07374]}}.
\newblock {\url{https://doi.org/10.1103/PhysRevLett.130.081401}}.

\bibitem[Mitman et~al.(2023)]{Mitman:2022qdl}
Mitman, K.;  et~al.
\newblock {Nonlinearities in Black Hole Ringdowns}.
\newblock {\em Phys. Rev. Lett.} {\bf 2023}, {\em 130},~081402,
  \href{https://arxiv.org/abs/2208.07380}{{\normalfont [arXiv:2208.07380]}}.
\newblock {\url{https://doi.org/10.1103/PhysRevLett.130.081402}}.

\bibitem[Bhagwat et~al.(2018)Bhagwat, Okounkova, Ballmer, Brown, Giesler,
  Scheel, and Teukolsky]{Bhagwat:2017tkm}
Bhagwat, S.; Okounkova, M.; Ballmer, S.W.; Brown, D.A.; Giesler, M.; Scheel,
  M.A.; Teukolsky, S.A.
\newblock {On choosing the start time of binary black hole ringdowns}.
\newblock {\em Phys. Rev. D} {\bf 2018}, {\em 97},~104065,
  \href{https://arxiv.org/abs/1711.00926}{{\normalfont [arXiv:1711.00926]}}.
\newblock {\url{https://doi.org/10.1103/PhysRevD.97.104065}}.

\bibitem[Bhagwat et~al.(2020)Bhagwat, Forteza, Pani, and
  Ferrari]{Bhagwat:2019dtm}
Bhagwat, S.; Forteza, X.J.; Pani, P.; Ferrari, V.
\newblock {Ringdown overtones, black hole spectroscopy, and no-hair theorem
  tests}.
\newblock {\em Phys. Rev. D} {\bf 2020}, {\em 101},~044033,
  \href{https://arxiv.org/abs/1910.08708}{{\normalfont [arXiv:1910.08708]}}.
\newblock {\url{https://doi.org/10.1103/PhysRevD.101.044033}}.

\bibitem[Cook(2020)]{Cook:2020otn}
Cook, G.B.
\newblock {Aspects of multimode Kerr ringdown fitting}.
\newblock {\em Phys. Rev. D} {\bf 2020}, {\em 102},~024027,
  \href{https://arxiv.org/abs/2004.08347}{{\normalfont [arXiv:2004.08347]}}.
\newblock {\url{https://doi.org/10.1103/PhysRevD.102.024027}}.

\bibitem[Baibhav et~al.(2023)Baibhav, Cheung, Berti, Cardoso, Carullo, Cotesta,
  Del~Pozzo, and Duque]{Baibhav:2023clw}
Baibhav, V.; Cheung, M.H.Y.; Berti, E.; Cardoso, V.; Carullo, G.; Cotesta, R.;
  Del~Pozzo, W.; Duque, F.
\newblock {Agnostic black hole spectroscopy: Quasinormal mode content of
  numerical relativity waveforms and limits of validity of linear perturbation
  theory}.
\newblock {\em Phys. Rev. D} {\bf 2023}, {\em 108},~104020,
  \href{https://arxiv.org/abs/2302.03050}{{\normalfont [arXiv:2302.03050]}}.
\newblock {\url{https://doi.org/10.1103/PhysRevD.108.104020}}.

\bibitem[Nee et~al.(2023)Nee, V{\"o}lkel, and Pfeiffer]{Nee:2023osy}
Nee, P.J.; V{\"o}lkel, S.H.; Pfeiffer, H.P.
\newblock {Role of black hole quasinormal mode overtones for ringdown
  analysis}.
\newblock {\em Phys. Rev. D} {\bf 2023}, {\em 108},~044032,
  \href{https://arxiv.org/abs/2302.06634}{{\normalfont [arXiv:2302.06634]}}.
\newblock {\url{https://doi.org/10.1103/PhysRevD.108.044032}}.

\bibitem[Zhu et~al.(2024)Zhu, Ripley, C{\'a}rdenas-Avenda{\~n}o, and
  Pretorius]{Zhu:2023mzv}
Zhu, H.; Ripley, J.L.; C{\'a}rdenas-Avenda{\~n}o, A.; Pretorius, F.
\newblock {Challenges in quasinormal mode extraction: Perspectives from
  numerical solutions to the Teukolsky equation}.
\newblock {\em Phys. Rev. D} {\bf 2024}, {\em 109},~044010,
  \href{https://arxiv.org/abs/2309.13204}{{\normalfont [arXiv:2309.13204]}}.
\newblock {\url{https://doi.org/10.1103/PhysRevD.109.044010}}.

\bibitem[Clarke et~al.(2024)]{Clarke:2024lwi}
Clarke, T.A.;  et~al.
\newblock {Toward a self-consistent framework for measuring black hole
  ringdowns}.
\newblock {\em Phys. Rev. D} {\bf 2024}, {\em 109},~124030,
  \href{https://arxiv.org/abs/2402.02819}{{\normalfont [arXiv:2402.02819]}}.
\newblock {\url{https://doi.org/10.1103/PhysRevD.109.124030}}.

\bibitem[Thrane et~al.(2017)Thrane, Lasky, and Levin]{Thrane:2017lqn}
Thrane, E.; Lasky, P.D.; Levin, Y.
\newblock {Challenges testing the no-hair theorem with gravitational waves}.
\newblock {\em Phys. Rev. D} {\bf 2017}, {\em 96},~102004,
  \href{https://arxiv.org/abs/1706.05152}{{\normalfont [arXiv:1706.05152]}}.
\newblock {\url{https://doi.org/10.1103/PhysRevD.96.102004}}.

\bibitem[Carullo et~al.(2018)]{Carullo:2018sfu}
Carullo, G.;  et~al.
\newblock {Empirical tests of the black hole no-hair conjecture using
  gravitational-wave observations}.
\newblock {\em Phys. Rev. D} {\bf 2018}, {\em 98},~104020,
  \href{https://arxiv.org/abs/1805.04760}{{\normalfont [arXiv:1805.04760]}}.
\newblock {\url{https://doi.org/10.1103/PhysRevD.98.104020}}.

\bibitem[Isi et~al.(2019)Isi, Giesler, Farr, Scheel, and
  Teukolsky]{Isi:2019aib}
Isi, M.; Giesler, M.; Farr, W.M.; Scheel, M.A.; Teukolsky, S.A.
\newblock {Testing the no-hair theorem with GW150914}.
\newblock {\em Phys. Rev. Lett.} {\bf 2019}, {\em 123},~111102,
  \href{https://arxiv.org/abs/1905.00869}{{\normalfont [arXiv:1905.00869]}}.
\newblock {\url{https://doi.org/10.1103/PhysRevLett.123.111102}}.

\bibitem[Isi et~al.(2024)Isi, Farr, et~al.]{ringdown_code}
Isi, M.; Farr, W.M.;  et~al.
\newblock {ringdown}.
\newblock Zenodo,  2024.
\newblock {\url{https://doi.org/10.5281/zenodo.5094067}}.

\bibitem[Carullo et~al.(2019)Carullo, Del~Pozzo, and Veitch]{Carullo:2019flw}
Carullo, G.; Del~Pozzo, W.; Veitch, J.
\newblock {Observational Black Hole Spectroscopy: A time-domain multimode
  analysis of GW150914}.
\newblock {\em Phys. Rev. D} {\bf 2019}, {\em 99},~123029,
  \href{https://arxiv.org/abs/1902.07527}{{\normalfont [arXiv:1902.07527]}}.
\newblock [Erratum: Phys.Rev.D 100, 089903 (2019)],
  {\url{https://doi.org/10.1103/PhysRevD.99.123029}}.

\bibitem[Carullo et~al.(2023)Carullo, Del~Pozzo, and Veitch]{pyring_code}
Carullo, G.; Del~Pozzo, W.; Veitch, J.
\newblock {pyRing}.
\newblock Zenodo,  2023.
\newblock {\url{https://doi.org/10.5281/zenodo.8165507}}.

\bibitem[Abbott et~al.(2021)]{LIGOScientific:2020tif}
Abbott, R.;  et~al.
\newblock {Tests of general relativity with binary black holes from the second
  LIGO-Virgo gravitational-wave transient catalog}.
\newblock {\em Phys. Rev. D} {\bf 2021}, {\em 103},~122002,
  \href{https://arxiv.org/abs/2010.14529}{{\normalfont [arXiv:2010.14529]}}.
\newblock {\url{https://doi.org/10.1103/PhysRevD.103.122002}}.

\bibitem[Abbott et~al.(2025)]{LIGOScientific:2021sio}
Abbott, R.;  et~al.
\newblock {Tests of General Relativity with GWTC-3}.
\newblock {\em Phys. Rev. D} {\bf 2025}, {\em 112},~084080,
  \href{https://arxiv.org/abs/2112.06861}{{\normalfont [arXiv:2112.06861]}}.
\newblock {\url{https://doi.org/10.1103/PhysRevD.112.084080}}.

\bibitem[Abac et~al.(2026)]{LIGOScientific:2026wpt}
Abac, A.G.;  et~al.
\newblock {GWTC-4.0: Tests of General Relativity. III. Tests of the Remnants},
  2026,  \href{https://arxiv.org/abs/2603.19021}{{\normalfont
  [arXiv:2603.19021]}}.

\bibitem[Abbott et~al.(2020)]{LIGOScientific:2020ufj}
Abbott, R.;  et~al.
\newblock {Properties and Astrophysical Implications of the 150 M$_\odot$
  Binary Black Hole Merger GW190521}.
\newblock {\em Astrophys. J. Lett.} {\bf 2020}, {\em 900},~L13,
  \href{https://arxiv.org/abs/2009.01190}{{\normalfont [arXiv:2009.01190]}}.
\newblock {\url{https://doi.org/10.3847/2041-8213/aba493}}.

\bibitem[Abac et~al.(2026{\natexlab{a}})]{LIGOScientific:2025wao}
Abac, A.G.;  et~al.
\newblock {Black Hole Spectroscopy and Tests of General Relativity with
  GW250114}.
\newblock {\em Phys. Rev. Lett.} {\bf 2026}, {\em 136},~041403,
  \href{https://arxiv.org/abs/2509.08099}{{\normalfont [arXiv:2509.08099]}}.
\newblock {\url{https://doi.org/10.1103/6c61-fm1n}}.

\bibitem[Abac et~al.(2026{\natexlab{b}})]{LIGOScientific:2026qqv}
Abac, A.G.;  et~al.
\newblock {GW240925 and GW250207: Astrophysical Calibration of Gravitational
  Wave Detectors}.
\newblock {\em Phys. Rev. Lett.} {\bf 2026}, {\em 137},~071401,
  \href{https://arxiv.org/abs/2605.11703}{{\normalfont [arXiv:2605.11703]}}.
\newblock {\url{https://doi.org/10.1103/gzrj-mwv3}}.

\bibitem[Siegel et~al.(2025)Siegel, Isi, and Farr]{Siegel:2024jqd}
Siegel, H.; Isi, M.; Farr, W.M.
\newblock {Analyzing black-hole ringdowns. II. Data conditioning}.
\newblock {\em Phys. Rev. D} {\bf 2025}, {\em 111},~044070,
  \href{https://arxiv.org/abs/2410.02704}{{\normalfont [arXiv:2410.02704]}}.
\newblock {\url{https://doi.org/10.1103/PhysRevD.111.044070}}.

\bibitem[Isi and Farr(2023)]{Isi:2023nif}
Isi, M.; Farr, W.M.
\newblock {Comment on {\textquotedblleft}Analysis of Ringdown Overtones in
  GW150914{\textquotedblright}}.
\newblock {\em Phys. Rev. Lett.} {\bf 2023}, {\em 131},~169001,
  \href{https://arxiv.org/abs/2310.13869}{{\normalfont [arXiv:2310.13869]}}.
\newblock {\url{https://doi.org/10.1103/PhysRevLett.131.169001}}.

\bibitem[Zackay et~al.(2021)Zackay, Venumadhav, Roulet, Dai, and
  Zaldarriaga]{Zackay:2019kkv}
Zackay, B.; Venumadhav, T.; Roulet, J.; Dai, L.; Zaldarriaga, M.
\newblock {Detecting gravitational waves in data with non-stationary and
  non-Gaussian noise}.
\newblock {\em Phys. Rev. D} {\bf 2021}, {\em 104},~063034,
  \href{https://arxiv.org/abs/1908.05644}{{\normalfont [arXiv:1908.05644]}}.
\newblock {\url{https://doi.org/10.1103/PhysRevD.104.063034}}.

\bibitem[Biwer et~al.(2019)Biwer, Capano, De, Cabero, Brown, Nitz, and
  Raymond]{Biwer:2018osg}
Biwer, C.M.; Capano, C.D.; De, S.; Cabero, M.; Brown, D.A.; Nitz, A.H.;
  Raymond, V.
\newblock {PyCBC Inference: A Python-based parameter estimation toolkit for
  compact binary coalescence signals}.
\newblock {\em Publ. Astron. Soc. Pac.} {\bf 2019}, {\em 131},~024503,
  \href{https://arxiv.org/abs/1807.10312}{{\normalfont [arXiv:1807.10312]}}.
\newblock {\url{https://doi.org/10.1088/1538-3873/aaef0b}}.

\bibitem[Capano et~al.(2023)Capano, Cabero, Westerweck, Abedi, Kastha, Nitz,
  Wang, Nielsen, and Krishnan]{Capano:2021etf}
Capano, C.D.; Cabero, M.; Westerweck, J.; Abedi, J.; Kastha, S.; Nitz, A.H.;
  Wang, Y.F.; Nielsen, A.B.; Krishnan, B.
\newblock {Multimode Quasinormal Spectrum from a Perturbed Black Hole}.
\newblock {\em Phys. Rev. Lett.} {\bf 2023}, {\em 131},~221402,
  \href{https://arxiv.org/abs/2105.05238}{{\normalfont [arXiv:2105.05238]}}.
\newblock {\url{https://doi.org/10.1103/PhysRevLett.131.221402}}.

\bibitem[Capano et~al.(2024)Capano, Abedi, Kastha, Nitz, Westerweck, Wang,
  Cabero, Nielsen, and Krishnan]{Capano:2022zqm}
Capano, C.D.; Abedi, J.; Kastha, S.; Nitz, A.H.; Westerweck, J.; Wang, Y.F.;
  Cabero, M.; Nielsen, A.B.; Krishnan, B.
\newblock {Estimating false alarm rates of sub-dominant quasi-normal modes in
  GW190521}.
\newblock {\em Class. Quant. Grav.} {\bf 2024}, {\em 41},~245009,
  \href{https://arxiv.org/abs/2209.00640}{{\normalfont [arXiv:2209.00640]}}.
\newblock {\url{https://doi.org/10.1088/1361-6382/ad84ae}}.

\bibitem[Kastha et~al.(2022)Kastha, Capano, Westerweck, Cabero, Krishnan, and
  Nielsen]{Kastha:2021chr}
Kastha, S.; Capano, C.D.; Westerweck, J.; Cabero, M.; Krishnan, B.; Nielsen,
  A.B.
\newblock {Model systematics in time domain tests of binary black hole
  evolution}.
\newblock {\em Phys. Rev. D} {\bf 2022}, {\em 105},~064042,
  \href{https://arxiv.org/abs/2111.13664}{{\normalfont [arXiv:2111.13664]}}.
\newblock {\url{https://doi.org/10.1103/PhysRevD.105.064042}}.

\bibitem[Abedi et~al.(2023)Abedi, Capano, Kastha, Nitz, Wang, Westerweck,
  Nielsen, and Krishnan]{Abedi:2023kot}
Abedi, J.; Capano, C.D.; Kastha, S.; Nitz, A.H.; Wang, Y.F.; Westerweck, J.;
  Nielsen, A.B.; Krishnan, B.
\newblock {Spectroscopy for asymmetric binary black hole mergers}.
\newblock {\em Phys. Rev. D} {\bf 2023}, {\em 108},~104009,
  \href{https://arxiv.org/abs/2309.03121}{{\normalfont [arXiv:2309.03121]}}.
\newblock {\url{https://doi.org/10.1103/PhysRevD.108.104009}}.

\bibitem[Wang et~al.(2025)Wang, Capano, Abedi, Kastha, Krishnan, Nielsen, Nitz,
  and Westerweck]{Wang:2023ljx}
Wang, Y.F.; Capano, C.D.; Abedi, J.; Kastha, S.; Krishnan, B.; Nielsen, A.B.;
  Nitz, A.H.; Westerweck, J.
\newblock {Gating-and-inpainting perspective on GW150914 ringdown overtone:
  Understanding the data analysis systematics}.
\newblock {\em Phys. Rev. D} {\bf 2025}, {\em 112},~083023,
  \href{https://arxiv.org/abs/2310.19645}{{\normalfont [arXiv:2310.19645]}}.
\newblock {\url{https://doi.org/10.1103/3gqn-297f}}.

\bibitem[Wang et~al.(2024)Wang, Yim, Chen, and Shao]{Wang:2024Fstatistic}
Wang, H.T.; Yim, G.; Chen, X.; Shao, L.
\newblock {Gravitational wave ringdown analysis using the
  $\mathcal{F}$-statistic}.
\newblock {\em Astrophys. J.} {\bf 2024}, {\em 974},~230,
  \href{https://arxiv.org/abs/2409.00970}{{\normalfont [arXiv:2409.00970]}}.
\newblock {\url{https://doi.org/10.3847/1538-4357/ad7096}}.

\bibitem[Crisostomi et~al.(2023)Crisostomi, Dey, Barausse, and
  Trotta]{Crisostomi:2023SBI}
Crisostomi, M.; Dey, K.; Barausse, E.; Trotta, R.
\newblock {Neural Posterior Estimation with guaranteed exact coverage: the
  ringdown of GW150914}.
\newblock {\em Phys. Rev. D} {\bf 2023}, {\em 108},~044029,
  \href{https://arxiv.org/abs/2305.18528}{{\normalfont [arXiv:2305.18528]}}.
\newblock {\url{https://doi.org/10.1103/PhysRevD.108.044029}}.

\bibitem[Pacilio et~al.(2024)Pacilio, Bhagwat, and Cotesta]{Pacilio:2024SBI}
Pacilio, C.; Bhagwat, S.; Cotesta, R.
\newblock {Simulation-based inference of black hole ringdowns in the time
  domain}.
\newblock {\em Phys. Rev. D} {\bf 2024}, {\em 110},~083010,
  \href{https://arxiv.org/abs/2404.11373}{{\normalfont [arXiv:2404.11373]}}.
\newblock {\url{https://doi.org/10.1103/PhysRevD.110.083010}}.

\bibitem[Isi and Farr(2022)]{Isi:2022mhy}
Isi, M.; Farr, W.M.
\newblock {Revisiting the ringdown of GW150914},  2022,
  \href{https://arxiv.org/abs/2202.02941}{{\normalfont [arXiv:2202.02941]}}.

\bibitem[Finch and Moore(2021)]{Finch:2021qph}
Finch, E.; Moore, C.J.
\newblock {Frequency-domain analysis of black-hole ringdowns}.
\newblock {\em Phys. Rev. D} {\bf 2021}, {\em 104},~123034,
  \href{https://arxiv.org/abs/2108.09344}{{\normalfont [arXiv:2108.09344]}}.
\newblock {\url{https://doi.org/10.1103/PhysRevD.104.123034}}.

\bibitem[Finch and Moore(2022)]{Finch:2022ynt}
Finch, E.; Moore, C.J.
\newblock {Searching for a ringdown overtone in GW150914}.
\newblock {\em Phys. Rev. D} {\bf 2022}, {\em 106},~043005,
  \href{https://arxiv.org/abs/2205.07809}{{\normalfont [arXiv:2205.07809]}}.
\newblock {\url{https://doi.org/10.1103/PhysRevD.106.043005}}.

\bibitem[Correia et~al.(2024)Correia, Wang, Westerweck, and
  Capano]{Correia:2023bfn}
Correia, A.; Wang, Y.F.; Westerweck, J.; Capano, C.D.
\newblock {Low evidence for ringdown overtone in GW150914 when marginalizing
  over time and sky location uncertainty}.
\newblock {\em Phys. Rev. D} {\bf 2024}, {\em 110},~L041501,
  \href{https://arxiv.org/abs/2312.14118}{{\normalfont [arXiv:2312.14118]}}.
\newblock {\url{https://doi.org/10.1103/PhysRevD.110.L041501}}.

\bibitem[Correia and Capano(2024)]{Correia:2023ipz}
Correia, A.; Capano, C.D.
\newblock {Sky marginalization in black hole spectroscopy and tests of the area
  theorem}.
\newblock {\em Phys. Rev. D} {\bf 2024}, {\em 110},~044018,
  \href{https://arxiv.org/abs/2312.15146}{{\normalfont [arXiv:2312.15146]}}.
\newblock {\url{https://doi.org/10.1103/PhysRevD.110.044018}}.

\bibitem[Brito et~al.(2018)Brito, Buonanno, and Raymond]{Brito:2018rfr}
Brito, R.; Buonanno, A.; Raymond, V.
\newblock {Black-hole Spectroscopy by Making Full Use of Gravitational-Wave
  Modeling}.
\newblock {\em Phys. Rev. D} {\bf 2018}, {\em 98},~084038,
  \href{https://arxiv.org/abs/1805.00293}{{\normalfont [arXiv:1805.00293]}}.
\newblock {\url{https://doi.org/10.1103/PhysRevD.98.084038}}.

\bibitem[Ghosh et~al.(2021)Ghosh, Brito, and Buonanno]{Ghosh:2021mrv}
Ghosh, A.; Brito, R.; Buonanno, A.
\newblock {Constraints on quasinormal-mode frequencies with LIGO-Virgo
  binary{\textendash}black-hole observations}.
\newblock {\em Phys. Rev. D} {\bf 2021}, {\em 103},~124041,
  \href{https://arxiv.org/abs/2104.01906}{{\normalfont [arXiv:2104.01906]}}.
\newblock {\url{https://doi.org/10.1103/PhysRevD.103.124041}}.

\bibitem[Maggio et~al.(2023)Maggio, Silva, Buonanno, and Ghosh]{Maggio:2022hre}
Maggio, E.; Silva, H.O.; Buonanno, A.; Ghosh, A.
\newblock {Tests of general relativity in the nonlinear regime: A parametrized
  plunge-merger-ringdown gravitational waveform model}.
\newblock {\em Phys. Rev. D} {\bf 2023}, {\em 108},~024043,
  \href{https://arxiv.org/abs/2212.09655}{{\normalfont [arXiv:2212.09655]}}.
\newblock {\url{https://doi.org/10.1103/PhysRevD.108.024043}}.

\bibitem[Pompili et~al.(2025)Pompili, Maggio, Silva, and
  Buonanno]{Pompili:2025cdc}
Pompili, L.; Maggio, E.; Silva, H.O.; Buonanno, A.
\newblock {Parametrized spin-precessing inspiral-merger-ringdown waveform model
  for tests of general relativity}.
\newblock {\em Phys. Rev. D} {\bf 2025}, {\em 111},~124040,
  \href{https://arxiv.org/abs/2504.10130}{{\normalfont [arXiv:2504.10130]}}.
\newblock {\url{https://doi.org/10.1103/ng8w-98sz}}.

\bibitem[Buonanno and Damour(1999)]{Buonanno:1998gg}
Buonanno, A.; Damour, T.
\newblock {Effective one-body approach to general relativistic two-body
  dynamics}.
\newblock {\em Phys. Rev. D} {\bf 1999}, {\em 59},~084006,
  \href{https://arxiv.org/abs/gr-qc/9811091}{{\normalfont
  [arXiv:gr-qc/9811091]}}.
\newblock {\url{https://doi.org/10.1103/PhysRevD.59.084006}}.

\bibitem[Buonanno and Damour(2000)]{Buonanno:2000ef}
Buonanno, A.; Damour, T.
\newblock {Transition from inspiral to plunge in binary black hole
  coalescences}.
\newblock {\em Phys. Rev. D} {\bf 2000}, {\em 62},~064015,
  \href{https://arxiv.org/abs/gr-qc/0001013}{{\normalfont
  [arXiv:gr-qc/0001013]}}.
\newblock {\url{https://doi.org/10.1103/PhysRevD.62.064015}}.

\bibitem[Boh{\'e} et~al.(2017)]{Bohe:2016gbl}
Boh{\'e}, A.;  et~al.
\newblock {Improved effective-one-body model of spinning, nonprecessing binary
  black holes for the era of gravitational-wave astrophysics with advanced
  detectors}.
\newblock {\em Phys. Rev. D} {\bf 2017}, {\em 95},~044028,
  \href{https://arxiv.org/abs/1611.03703}{{\normalfont [arXiv:1611.03703]}}.
\newblock {\url{https://doi.org/10.1103/PhysRevD.95.044028}}.

\bibitem[Cotesta et~al.(2018)Cotesta, Buonanno, Boh{\'e}, Taracchini, Hinder,
  and Ossokine]{Cotesta:2018fcv}
Cotesta, R.; Buonanno, A.; Boh{\'e}, A.; Taracchini, A.; Hinder, I.; Ossokine,
  S.
\newblock {Enriching the Symphony of Gravitational Waves from Binary Black
  Holes by Tuning Higher Harmonics}.
\newblock {\em Phys. Rev. D} {\bf 2018}, {\em 98},~084028,
  \href{https://arxiv.org/abs/1803.10701}{{\normalfont [arXiv:1803.10701]}}.
\newblock {\url{https://doi.org/10.1103/PhysRevD.98.084028}}.

\bibitem[Pompili et~al.(2023)]{Pompili:2023tna}
Pompili, L.;  et~al.
\newblock {Laying the foundation of the effective-one-body waveform models
  SEOBNRv5: Improved accuracy and efficiency for spinning nonprecessing binary
  black holes}.
\newblock {\em Phys. Rev. D} {\bf 2023}, {\em 108},~124035,
  \href{https://arxiv.org/abs/2303.18039}{{\normalfont [arXiv:2303.18039]}}.
\newblock {\url{https://doi.org/10.1103/PhysRevD.108.124035}}.

\bibitem[Ramos-Buades et~al.(2023)Ramos-Buades, Buonanno, Estell{\'e}s, Khalil,
  Mihaylov, Ossokine, Pompili, and Shiferaw]{Ramos-Buades:2023ehm}
Ramos-Buades, A.; Buonanno, A.; Estell{\'e}s, H.; Khalil, M.; Mihaylov, D.P.;
  Ossokine, S.; Pompili, L.; Shiferaw, M.
\newblock {Next generation of accurate and efficient multipolar precessing-spin
  effective-one-body waveforms for binary black holes}.
\newblock {\em Phys. Rev. D} {\bf 2023}, {\em 108},~124037,
  \href{https://arxiv.org/abs/2303.18046}{{\normalfont [arXiv:2303.18046]}}.
\newblock {\url{https://doi.org/10.1103/PhysRevD.108.124037}}.

\bibitem[Ma et~al.(2022)Ma, Mitman, Sun, Deppe, H{\'e}bert, Kidder, Moxon,
  Throwe, Vu, and Chen]{Ma:2022wpv}
Ma, S.; Mitman, K.; Sun, L.; Deppe, N.; H{\'e}bert, F.; Kidder, L.E.; Moxon,
  J.; Throwe, W.; Vu, N.L.; Chen, Y.
\newblock {Quasinormal-mode filters: A new approach to analyze the
  gravitational-wave ringdown of binary black-hole mergers}.
\newblock {\em Phys. Rev. D} {\bf 2022}, {\em 106},~084036,
  \href{https://arxiv.org/abs/2207.10870}{{\normalfont [arXiv:2207.10870]}}.
\newblock {\url{https://doi.org/10.1103/PhysRevD.106.084036}}.

\bibitem[Ma et~al.(2023{\natexlab{a}})Ma, Sun, and Chen]{Ma:2023cwe}
Ma, S.; Sun, L.; Chen, Y.
\newblock {Black Hole Spectroscopy by Mode Cleaning}.
\newblock {\em Phys. Rev. Lett.} {\bf 2023}, {\em 130},~141401,
  \href{https://arxiv.org/abs/2301.06705}{{\normalfont [arXiv:2301.06705]}}.
\newblock {\url{https://doi.org/10.1103/PhysRevLett.130.141401}}.

\bibitem[Ma et~al.(2023{\natexlab{b}})Ma, Sun, and Chen]{Ma:2023vvr}
Ma, S.; Sun, L.; Chen, Y.
\newblock {Using rational filters to uncover the first ringdown overtone in
  GW150914}.
\newblock {\em Phys. Rev. D} {\bf 2023}, {\em 107},~084010,
  \href{https://arxiv.org/abs/2301.06639}{{\normalfont [arXiv:2301.06639]}}.
\newblock {\url{https://doi.org/10.1103/PhysRevD.107.084010}}.

\bibitem[Klimenko et~al.(2016)]{Klimenko:2015ypf}
Klimenko, S.;  et~al.
\newblock {Method for detection and reconstruction of gravitational wave
  transients with networks of advanced detectors}.
\newblock {\em Phys. Rev. D} {\bf 2016}, {\em 93},~042004,
  \href{https://arxiv.org/abs/1511.05999}{{\normalfont [arXiv:1511.05999]}}.
\newblock {\url{https://doi.org/10.1103/PhysRevD.93.042004}}.

\bibitem[Drago et~al.(2021)]{Drago:2020kic}
Drago, M.;  et~al.
\newblock {coherent WaveBurst, a pipeline for unmodeled gravitational-wave data
  analysis}.
\newblock {\em SoftwareX} {\bf 2021}, {\em 14},~100678,
  \href{https://arxiv.org/abs/2006.12604}{{\normalfont [arXiv:2006.12604]}}.
\newblock {\url{https://doi.org/10.1016/j.softx.2021.100678}}.

\bibitem[Kumar et~al.(2026{\natexlab{a}})Kumar, Dutta~Roy, Szczepa{\'n}czyk,
  and Klimenko]{Kumar:2026RingCWB}
Kumar, A.; Dutta~Roy, P.; Szczepa{\'n}czyk, M.J.; Klimenko, S.
\newblock {Precision Ringdown Measurements of Binary Black Hole Remnants},
  2026,  \href{https://arxiv.org/abs/2607.13275}{{\normalfont
  [arXiv:2607.13275]}}.

\bibitem[Kumar et~al.(2026{\natexlab{b}})Kumar, Dutta~Roy, and
  Klimenko]{Kumar:2026GW250114}
Kumar, A.; Dutta~Roy, P.; Klimenko, S.
\newblock {Ringdown analysis of GW250114 with RingCWB},  2026,
  \href{https://arxiv.org/abs/2610.09503}{{\normalfont [arXiv:2610.09503]}}.

\bibitem[Rezzolla et~al.(2008)Rezzolla, Barausse, Dorband, Pollney, Reisswig,
  Seiler, and Husa]{Rezzolla:2007rz}
Rezzolla, L.; Barausse, E.; Dorband, E.N.; Pollney, D.; Reisswig, C.; Seiler,
  J.; Husa, S.
\newblock {On the final spin from the coalescence of two black holes}.
\newblock {\em Phys. Rev. D} {\bf 2008}, {\em 78},~044002,
  \href{https://arxiv.org/abs/0712.3541}{{\normalfont [arXiv:0712.3541]}}.
\newblock {\url{https://doi.org/10.1103/PhysRevD.78.044002}}.

\bibitem[Barausse and Rezzolla(2009)]{Barausse:2009uz}
Barausse, E.; Rezzolla, L.
\newblock {Predicting the direction of the final spin from the coalescence of
  two black holes}.
\newblock {\em Astrophys. J. Lett.} {\bf 2009}, {\em 704},~L40--L44,
  \href{https://arxiv.org/abs/0904.2577}{{\normalfont [arXiv:0904.2577]}}.
\newblock {\url{https://doi.org/10.1088/0004-637X/704/1/L40}}.

\bibitem[Hofmann et~al.(2016)Hofmann, Barausse, and Rezzolla]{Hofmann:2016yih}
Hofmann, F.; Barausse, E.; Rezzolla, L.
\newblock {The final spin from binary black holes in quasi-circular orbits}.
\newblock {\em Astrophys. J. Lett.} {\bf 2016}, {\em 825},~L19,
  \href{https://arxiv.org/abs/1605.01938}{{\normalfont [arXiv:1605.01938]}}.
\newblock {\url{https://doi.org/10.3847/2041-8205/825/2/L19}}.

\bibitem[Healy and Lousto(2017)]{Healy:2016lce}
Healy, J.; Lousto, C.O.
\newblock {Remnant of binary black-hole mergers: New simulations and peak
  luminosity studies}.
\newblock {\em Phys. Rev. D} {\bf 2017}, {\em 95},~024037,
  \href{https://arxiv.org/abs/1610.09713}{{\normalfont [arXiv:1610.09713]}}.
\newblock {\url{https://doi.org/10.1103/PhysRevD.95.024037}}.

\bibitem[Jim\'enez-Forteza et~al.(2017)Jim\'enez-Forteza, Keitel, Husa, Hannam,
  Khan, and P{\"u}rrer]{Jimenez-Forteza:2016oae}
Jim\'enez-Forteza, X.; Keitel, D.; Husa, S.; Hannam, M.; Khan, S.; P{\"u}rrer,
  M.
\newblock {Hierarchical data-driven approach to fitting numerical relativity
  data for nonprecessing binary black holes with an application to final spin
  and radiated energy}.
\newblock {\em Phys. Rev. D} {\bf 2017}, {\em 95},~064024,
  \href{https://arxiv.org/abs/1611.00332}{{\normalfont [arXiv:1611.00332]}}.
\newblock {\url{https://doi.org/10.1103/PhysRevD.95.064024}}.

\bibitem[Varma et~al.(2019)Varma, Gerosa, Stein, H\'ebert, and
  Zhang]{Varma:2018aht}
Varma, V.; Gerosa, D.; Stein, L.C.; H\'ebert, F.; Zhang, H.
\newblock {High-accuracy mass, spin, and recoil predictions of generic
  black-hole merger remnants}.
\newblock {\em Phys. Rev. Lett.} {\bf 2019}, {\em 122},~011101,
  \href{https://arxiv.org/abs/1809.09125}{{\normalfont [arXiv:1809.09125]}}.
\newblock {\url{https://doi.org/10.1103/PhysRevLett.122.011101}}.

\bibitem[Islam et~al.(2025)Islam, Vajpeyi, Shaik, Haster, Varma, Field, Lange,
  O'Shaughnessy, and Smith]{Islam:2025nrs}
Islam, T.; Vajpeyi, A.; Shaik, F.H.; Haster, C.J.; Varma, V.; Field, S.E.;
  Lange, J.; O'Shaughnessy, R.; Smith, R.
\newblock {Analysis of GWTC-3 with fully precessing numerical relativity
  surrogate models}.
\newblock {\em Phys. Rev. D} {\bf 2025}, {\em 112},~044001,
  \href{https://arxiv.org/abs/2309.14473}{{\normalfont [arXiv:2309.14473]}}.
\newblock {\url{https://doi.org/10.1103/48ck-2fff}}.

\bibitem[Islam et~al.(2023)Islam, Vajpeyi, Shaik, Haster, Varma, Field, Lange,
  O'Shaughnessy, and Smith]{NRSurCat1:data}
Islam, T.; Vajpeyi, A.; Shaik, F.; Haster, C.J.; Varma, V.; Field, S.; Lange,
  J.; O'Shaughnessy, R.; Smith, R.
\newblock {NRSurCat-1}.
\newblock Zenodo,  2023.
\newblock {\url{https://doi.org/10.5281/zenodo.8115310}}.

\bibitem[Buonanno et~al.(2008)Buonanno, Kidder, and Lehner]{Buonanno:2007sv}
Buonanno, A.; Kidder, L.E.; Lehner, L.
\newblock {Estimating the final spin of a binary black hole coalescence}.
\newblock {\em Phys. Rev. D} {\bf 2008}, {\em 77},~026004,
  \href{https://arxiv.org/abs/0709.3839}{{\normalfont [arXiv:0709.3839]}}.
\newblock {\url{https://doi.org/10.1103/PhysRevD.77.026004}}.

\bibitem[Kesden(2008)]{Kesden:2008ga}
Kesden, M.
\newblock {Can binary mergers produce maximally spinning black holes?}
\newblock {\em Phys. Rev. D} {\bf 2008}, {\em 78},~084030,
  \href{https://arxiv.org/abs/0807.3043}{{\normalfont [arXiv:0807.3043]}}.
\newblock {\url{https://doi.org/10.1103/PhysRevD.78.084030}}.

\bibitem[Pretorius(2005)]{Pretorius:2005gq}
Pretorius, F.
\newblock {Evolution of binary black hole spacetimes}.
\newblock {\em Phys. Rev. Lett.} {\bf 2005}, {\em 95},~121101,
  \href{https://arxiv.org/abs/gr-qc/0507014}{{\normalfont
  [arXiv:gr-qc/0507014]}}.
\newblock {\url{https://doi.org/10.1103/PhysRevLett.95.121101}}.

\bibitem[Scheel et~al.(2009)Scheel, Boyle, Chu, Kidder, Matthews, and
  Pfeiffer]{Scheel:2008rj}
Scheel, M.A.; Boyle, M.; Chu, T.; Kidder, L.E.; Matthews, K.D.; Pfeiffer, H.P.
\newblock {High-accuracy waveforms for binary black hole inspiral, merger, and
  ringdown}.
\newblock {\em Phys. Rev. D} {\bf 2009}, {\em 79},~024003,
  \href{https://arxiv.org/abs/0810.1767}{{\normalfont [arXiv:0810.1767]}}.
\newblock {\url{https://doi.org/10.1103/PhysRevD.79.024003}}.

\bibitem[Abbott et~al.(2016)]{LIGOScientific:2016lio}
Abbott, B.P.;  et~al.
\newblock {Tests of general relativity with GW150914}.
\newblock {\em Phys. Rev. Lett.} {\bf 2016}, {\em 116},~221101,
  \href{https://arxiv.org/abs/1602.03841}{{\normalfont [arXiv:1602.03841]}}.
\newblock [Erratum: Phys.Rev.Lett. 121, 129902 (2018)],
  {\url{https://doi.org/10.1103/PhysRevLett.116.221101}}.

\bibitem[Prix(2016)]{Prix:2016T1500618}
Prix, R.
\newblock {Bayesian QNM search on black hole ringdown modes (applied to
  GW150914)}.
\newblock Technical Note LIGO-T1500618-v4, LIGO Scientific Collaboration,
  2016.

\bibitem[Abbott et~al.(2025)]{LIGOScientific:2025GWTC2Erratum}
Abbott, R.;  et~al.
\newblock {Erratum: Tests of general relativity with binary black holes from
  the second LIGO-Virgo gravitational-wave transient catalog [Phys. Rev. D 103,
  122002 (2021)]}.
\newblock {\em Phys. Rev. D} {\bf 2025}, {\em 112},~049902.
\newblock {\url{https://doi.org/10.1103/6n3x-9fz3}}.

\bibitem[Wang et~al.(2025)Wang, Wang, Dong, Yim, and
  Shao]{Wang:2025Reanalyzing}
Wang, H.T.; Wang, Z.; Dong, Y.; Yim, G.; Shao, L.
\newblock {Reanalyzing the ringdown signal of GW150914 using the F-statistic
  method}.
\newblock {\em Phys. Rev. D} {\bf 2025}, {\em 111},~064037,
  \href{https://arxiv.org/abs/2411.13333}{{\normalfont [arXiv:2411.13333]}}.
\newblock {\url{https://doi.org/10.1103/PhysRevD.111.064037}}.

\bibitem[Cotesta et~al.(2022)Cotesta, Carullo, Berti, and
  Cardoso]{Cotesta:2022pci}
Cotesta, R.; Carullo, G.; Berti, E.; Cardoso, V.
\newblock {Analysis of Ringdown Overtones in GW150914}.
\newblock {\em Phys. Rev. Lett.} {\bf 2022}, {\em 129},~111102,
  \href{https://arxiv.org/abs/2201.00822}{{\normalfont [arXiv:2201.00822]}}.
\newblock {\url{https://doi.org/10.1103/PhysRevLett.129.111102}}.

\bibitem[Isi et~al.(2021)Isi, Farr, Giesler, Scheel, and
  Teukolsky]{Isi:2020AreaLaw}
Isi, M.; Farr, W.M.; Giesler, M.; Scheel, M.A.; Teukolsky, S.A.
\newblock {Testing the Black-Hole Area Law with GW150914}.
\newblock {\em Phys. Rev. Lett.} {\bf 2021}, {\em 127},~011103,
  \href{https://arxiv.org/abs/2012.04486}{{\normalfont [arXiv:2012.04486]}}.
\newblock {\url{https://doi.org/10.1103/PhysRevLett.127.011103}}.

\bibitem[Calder{\'o}n~Bustillo et~al.(2021)Calder{\'o}n~Bustillo, Lasky, and
  Thrane]{CalderonBustillo:2021KerrOccam}
Calder{\'o}n~Bustillo, J.; Lasky, P.D.; Thrane, E.
\newblock {Black-hole spectroscopy, the no-hair theorem, and GW150914: Kerr
  versus Occam}.
\newblock {\em Phys. Rev. D} {\bf 2021}, {\em 103},~024041,
  \href{https://arxiv.org/abs/2010.01857}{{\normalfont [arXiv:2010.01857]}}.
\newblock {\url{https://doi.org/10.1103/PhysRevD.103.024041}}.

\bibitem[Hannam et~al.(2014)Hannam, Schmidt, Boh\'e, Haegel, Husa, Ohme,
  Pratten, and P{\"u}rrer]{Hannam:2013oca}
Hannam, M.; Schmidt, P.; Boh\'e, A.; Haegel, L.; Husa, S.; Ohme, F.; Pratten,
  G.; P{\"u}rrer, M.
\newblock {Simple Model of Complete Precessing Black-Hole-Binary Gravitational
  Waveforms}.
\newblock {\em Phys. Rev. Lett.} {\bf 2014}, {\em 113},~151101,
  \href{https://arxiv.org/abs/1308.3271}{{\normalfont [arXiv:1308.3271]}}.
\newblock {\url{https://doi.org/10.1103/PhysRevLett.113.151101}}.

\bibitem[Husa et~al.(2016)Husa, Khan, Hannam, P{\"u}rrer, Ohme,
  Jim\'enez~Forteza, and Boh\'e]{Husa:2015iqa}
Husa, S.; Khan, S.; Hannam, M.; P{\"u}rrer, M.; Ohme, F.; Jim\'enez~Forteza,
  X.; Boh\'e, A.
\newblock {Frequency-domain gravitational waves from nonprecessing black-hole
  binaries. I. New numerical waveforms and anatomy of the signal}.
\newblock {\em Phys. Rev. D} {\bf 2016}, {\em 93},~044006,
  \href{https://arxiv.org/abs/1508.07250}{{\normalfont [arXiv:1508.07250]}}.
\newblock {\url{https://doi.org/10.1103/PhysRevD.93.044006}}.

\bibitem[Khan et~al.(2016)Khan, Husa, Hannam, Ohme, P{\"u}rrer,
  Jim\'enez~Forteza, and Boh\'e]{Khan:2015jqa}
Khan, S.; Husa, S.; Hannam, M.; Ohme, F.; P{\"u}rrer, M.; Jim\'enez~Forteza,
  X.; Boh\'e, A.
\newblock {Frequency-domain gravitational waves from nonprecessing black-hole
  binaries. II. A phenomenological model for the advanced detector era}.
\newblock {\em Phys. Rev. D} {\bf 2016}, {\em 93},~044007,
  \href{https://arxiv.org/abs/1508.07253}{{\normalfont [arXiv:1508.07253]}}.
\newblock {\url{https://doi.org/10.1103/PhysRevD.93.044007}}.

\bibitem[Gennari et~al.(2024)Gennari, Carullo, and
  Del~Pozzo]{Gennari:2024Ringdown}
Gennari, V.; Carullo, G.; Del~Pozzo, W.
\newblock {Searching for ringdown higher modes with a numerical
  relativity-informed post-merger model}.
\newblock {\em Eur. Phys. J. C} {\bf 2024}, {\em 84},~233,
  \href{https://arxiv.org/abs/2312.12515}{{\normalfont [arXiv:2312.12515]}}.
\newblock {\url{https://doi.org/10.1140/epjc/s10052-024-12550-x}}.

\bibitem[{LIGO Scientific Collaboration and Virgo
  Collaboration}(2020)]{GW190521:data}
{LIGO Scientific Collaboration and Virgo Collaboration}.
\newblock {GW190521 parameter estimation samples and figure data}.
\newblock \url{https://dcc.ligo.org/LIGO-P2000158/public},  2020.
\newblock LIGO Document P2000158-v4.

\bibitem[Olsen et~al.(2021)Olsen, Roulet, Chia, Dai, Venumadhav, Zackay, and
  Zaldarriaga]{Olsen:2021qin}
Olsen, S.; Roulet, J.; Chia, H.S.; Dai, L.; Venumadhav, T.; Zackay, B.;
  Zaldarriaga, M.
\newblock {Mapping the likelihood of GW190521 with diverse mass and spin
  priors}.
\newblock {\em Phys. Rev. D} {\bf 2021}, {\em 104},~083036,
  \href{https://arxiv.org/abs/2106.13821}{{\normalfont [arXiv:2106.13821]}}.
\newblock {\url{https://doi.org/10.1103/PhysRevD.104.083036}}.

\bibitem[Xu and Hamilton(2023)]{Xu:2022zza}
Xu, Y.; Hamilton, E.
\newblock {Measurability of precession and eccentricity for heavy
  binary-black-hole mergers}.
\newblock {\em Phys. Rev. D} {\bf 2023}, {\em 107},~103049,
  \href{https://arxiv.org/abs/2211.09561}{{\normalfont [arXiv:2211.09561]}}.
\newblock {\url{https://doi.org/10.1103/PhysRevD.107.103049}}.

\bibitem[Apostolatos et~al.(1994)Apostolatos, Cutler, Sussman, and
  Thorne]{Apostolatos:1994mx}
Apostolatos, T.A.; Cutler, C.; Sussman, G.J.; Thorne, K.S.
\newblock {Spin induced orbital precession and its modulation of the
  gravitational wave forms from merging binaries}.
\newblock {\em Phys. Rev. D} {\bf 1994}, {\em 49},~6274--6297.
\newblock {\url{https://doi.org/10.1103/PhysRevD.49.6274}}.

\bibitem[Kidder(1995)]{Kidder:1995zr}
Kidder, L.E.
\newblock {Coalescing binary systems of compact objects to postNewtonian 5/2
  order. 5. Spin effects}.
\newblock {\em Phys. Rev. D} {\bf 1995}, {\em 52},~821--847,
  \href{https://arxiv.org/abs/gr-qc/9506022}{{\normalfont
  [arXiv:gr-qc/9506022]}}.
\newblock {\url{https://doi.org/10.1103/PhysRevD.52.821}}.

\bibitem[Schmidt et~al.(2011)Schmidt, Hannam, Husa, and Ajith]{Schmidt:2010it}
Schmidt, P.; Hannam, M.; Husa, S.; Ajith, P.
\newblock {Tracking the precession of compact binaries from their
  gravitational-wave signal}.
\newblock {\em Phys. Rev. D} {\bf 2011}, {\em 84},~024046,
  \href{https://arxiv.org/abs/1012.2879}{{\normalfont [arXiv:1012.2879]}}.
\newblock {\url{https://doi.org/10.1103/PhysRevD.84.024046}}.

\bibitem[Vitale et~al.(2014)Vitale, Lynch, Veitch, Raymond, and
  Sturani]{Vitale:2014mka}
Vitale, S.; Lynch, R.; Veitch, J.; Raymond, V.; Sturani, R.
\newblock {Measuring the spin of black holes in binary systems using
  gravitational waves}.
\newblock {\em Phys. Rev. Lett.} {\bf 2014}, {\em 112},~251101,
  \href{https://arxiv.org/abs/1403.0129}{{\normalfont [arXiv:1403.0129]}}.
\newblock {\url{https://doi.org/10.1103/PhysRevLett.112.251101}}.

\bibitem[Fairhurst et~al.(2020)Fairhurst, Green, Hoy, Hannam, and
  Muir]{Fairhurst:2019vut}
Fairhurst, S.; Green, R.; Hoy, C.; Hannam, M.; Muir, A.
\newblock {Two-harmonic approximation for gravitational waveforms from
  precessing binaries}.
\newblock {\em Phys. Rev. D} {\bf 2020}, {\em 102},~024055,
  \href{https://arxiv.org/abs/1908.05707}{{\normalfont [arXiv:1908.05707]}}.
\newblock {\url{https://doi.org/10.1103/PhysRevD.102.024055}}.

\bibitem[Green et~al.(2021)Green, Hoy, Fairhurst, Hannam, Pannarale, and
  Thomas]{Green:2020ptm}
Green, R.; Hoy, C.; Fairhurst, S.; Hannam, M.; Pannarale, F.; Thomas, C.
\newblock {Identifying when Precession can be Measured in Gravitational
  Waveforms}.
\newblock {\em Phys. Rev. D} {\bf 2021}, {\em 103},~124023,
  \href{https://arxiv.org/abs/2010.04131}{{\normalfont [arXiv:2010.04131]}}.
\newblock {\url{https://doi.org/10.1103/PhysRevD.103.124023}}.

\bibitem[Siegel et~al.(2023)Siegel, Isi, and Farr]{Siegel:2023lxl}
Siegel, H.; Isi, M.; Farr, W.M.
\newblock {Ringdown of GW190521: Hints of multiple quasinormal modes with a
  precessional interpretation}.
\newblock {\em Phys. Rev. D} {\bf 2023}, {\em 108},~064008,
  \href{https://arxiv.org/abs/2307.11975}{{\normalfont [arXiv:2307.11975]}}.
\newblock {\url{https://doi.org/10.1103/PhysRevD.108.064008}}.

\bibitem[Estell{\'e}s et~al.(2022{\natexlab{a}})Estell{\'e}s, Colleoni,
  Garc{\'\i}a-Quir{\'o}s, Husa, Keitel, Mateu-Lucena, Planas, and
  Ramos-Buades]{Estelles:2021gvs}
Estell{\'e}s, H.; Colleoni, M.; Garc{\'\i}a-Quir{\'o}s, C.; Husa, S.; Keitel,
  D.; Mateu-Lucena, M.; Planas, M.d.L.; Ramos-Buades, A.
\newblock {New twists in compact binary waveform modeling: A fast time-domain
  model for precession}.
\newblock {\em Phys. Rev. D} {\bf 2022}, {\em 105},~084040,
  \href{https://arxiv.org/abs/2105.05872}{{\normalfont [arXiv:2105.05872]}}.
\newblock {\url{https://doi.org/10.1103/PhysRevD.105.084040}}.

\bibitem[Estell{\'e}s et~al.(2022{\natexlab{b}})]{Estelles:2021jnz}
Estell{\'e}s, H.;  et~al.
\newblock {A Detailed Analysis of GW190521 with Phenomenological Waveform
  Models}.
\newblock {\em Astrophys. J.} {\bf 2022}, {\em 924},~79,
  \href{https://arxiv.org/abs/2105.06360}{{\normalfont [arXiv:2105.06360]}}.
\newblock {\url{https://doi.org/10.3847/1538-4357/ac33a0}}.

\bibitem[Hamilton et~al.(2023)Hamilton, London, and Hannam]{Hamilton:2023znn}
Hamilton, E.; London, L.; Hannam, M.
\newblock {Ringdown frequencies in black holes formed from precessing
  black-hole binaries}.
\newblock {\em Phys. Rev. D} {\bf 2023}, {\em 107},~104035,
  \href{https://arxiv.org/abs/2301.06558}{{\normalfont [arXiv:2301.06558]}}.
\newblock {\url{https://doi.org/10.1103/PhysRevD.107.104035}}.

\bibitem[Ray et~al.(2025)Ray, Banagiri, Thrane, and Lasky]{Ray:2025GW231123}
Ray, A.; Banagiri, S.; Thrane, E.; Lasky, P.D.
\newblock {GW231123: extreme spins or microglitches?},  2025,
  \href{https://arxiv.org/abs/2510.07228}{{\normalfont [arXiv:2510.07228]}}.

\bibitem[Bini et~al.(2026)Bini, Kr{\'o}l, Chatziioannou, and Isi]{Bini:2026kwz}
Bini, S.; Kr{\'o}l, K.; Chatziioannou, K.; Isi, M.
\newblock {Impact of waveform systematics and Gaussian noise on the
  interpretation of GW231123}.
\newblock {\em Phys. Rev. D} {\bf 2026}, {\em 113},~083036,
  \href{https://arxiv.org/abs/2601.09678}{{\normalfont [arXiv:2601.09678]}}.
\newblock {\url{https://doi.org/10.1103/gxjb-23lv}}.

\bibitem[Chandra et~al.(2026)Chandra, Fernandes, Mittal, and
  Carullo]{Chandra:2026voe}
Chandra, K.; Fernandes, J.; Mittal, A.; Carullo, G.
\newblock {Eccentricity in disguise? Insights from GW231123 and numerically
  simulated binary black hole merger signals}.
\newblock {\em Mon. Not. Roy. Astron. Soc.} {\bf 2026}, {\em 553},~stag1934,
  \href{https://arxiv.org/abs/2606.15150}{{\normalfont [arXiv:2606.15150]}}.
\newblock {\url{https://doi.org/10.1093/mnras/stag1934}}.

\bibitem[Jan et~al.(2026)Jan, Nicolella, Shoemaker, and
  O'Shaughnessy]{Jan:2026GW231123}
Jan, A.; Nicolella, S.; Shoemaker, D.; O'Shaughnessy, R.
\newblock {Measuring eccentricity and addressing waveform systematics in
  GW231123}.
\newblock {\em Phys. Rev. D} {\bf 2026}, {\em 113},~084052,
  \href{https://arxiv.org/abs/2512.20060}{{\normalfont [arXiv:2512.20060]}}.
\newblock {\url{https://doi.org/10.1103/ly9b-w75v}}.

\bibitem[Wang et~al.(2026)Wang, Yang, Cao, Hu, Shan, and
  Cai]{Wang:2026GW231123Eccentricity}
Wang, B.; Yang, T.; Cao, Z.; Hu, B.; Shan, X.; Cai, R.G.
\newblock {Evidence for orbital eccentricity supports a hierarchical origin for
  GW231123},  2026,  \href{https://arxiv.org/abs/2610.12205}{{\normalfont
  [arXiv:2610.12205]}}.

\bibitem[Siegel et~al.(2026)Siegel, Khusid, Isi, and Farr]{Siegel:2025xgb}
Siegel, H.; Khusid, N.M.; Isi, M.; Farr, W.M.
\newblock {GW231123 ringdown: Interpretation as multimodal Kerr signal}.
\newblock {\em Phys. Rev. D} {\bf 2026}, {\em 114},~024050,
  \href{https://arxiv.org/abs/2511.02691}{{\normalfont [arXiv:2511.02691]}}.
\newblock {\url{https://doi.org/10.1103/v9xh-8nm3}}.

\bibitem[Wang et~al.(2025)Wang, Tang, Li, and Fan]{Wang:2025GW231123}
Wang, H.T.; Tang, S.P.; Li, P.C.; Fan, Y.Z.
\newblock {Detection of a Higher Harmonic Quasi-normal Mode in the Ringdown
  Signal of GW231123},  2025,
  \href{https://arxiv.org/abs/2509.02047}{{\normalfont [arXiv:2509.02047]}}.

\bibitem[{LIGO Scientific Collaboration} et~al.(2025{\natexlab{a}}){LIGO
  Scientific Collaboration}, {Virgo Collaboration}, and {KAGRA
  Collaboration}]{GW231123:data}
{LIGO Scientific Collaboration}.; {Virgo Collaboration}.; {KAGRA
  Collaboration}.
\newblock {GW231123: A Binary Black Hole Merger with Total Mass 190--265
  M$_{\odot}$}.
\newblock Zenodo data release, version 3,  2025.
\newblock {\url{https://doi.org/10.5281/zenodo.17437902}}.

\bibitem[{LIGO Scientific Collaboration} et~al.(2025{\natexlab{b}}){LIGO
  Scientific Collaboration}, {Virgo Collaboration}, and {KAGRA
  Collaboration}]{GW250114:TGRdata}
{LIGO Scientific Collaboration}.; {Virgo Collaboration}.; {KAGRA
  Collaboration}.
\newblock {Black Hole Spectroscopy and Tests of General Relativity with
  GW250114}.
\newblock Zenodo data release,  2025.
\newblock {\url{https://doi.org/10.5281/zenodo.17018009}}.

\bibitem[Suzuki et~al.(2026{\natexlab{a}})Suzuki, Kubota, Morisaki, Motohashi,
  and Watarai]{Suzuki:2026Orthonormal}
Suzuki, M.; Kubota, K.i.; Morisaki, S.; Motohashi, H.; Watarai, D.
\newblock {Ringdown analysis of GW250114 with orthonormal modes}.
\newblock {\em Phys. Rev. D} {\bf 2026}, {\em 114},~044099,
  \href{https://arxiv.org/abs/2605.03576}{{\normalfont [arXiv:2605.03576]}}.
\newblock {\url{https://doi.org/10.1103/6x5z-q9ml}}.

\bibitem[Suzuki et~al.(2026{\natexlab{b}})Suzuki, Kubota, Morisaki, Motohashi,
  and Watarai]{Suzuki:2026OrthonormalData}
Suzuki, M.; Kubota, K.i.; Morisaki, S.; Motohashi, H.; Watarai, D.
\newblock {Ringdown Analysis of GW250114 with Orthonormal Modes}.
\newblock Zenodo,  2026.
\newblock Data set, version 2, {\url{https://doi.org/10.5281/zenodo.19939742}}.

\bibitem[{LIGO Scientific Collaboration} et~al.(2026{\natexlab{a}}){LIGO
  Scientific Collaboration}, {Virgo Collaboration}, and {KAGRA
  Collaboration}]{GWTC5:TGRdata}
{LIGO Scientific Collaboration}.; {Virgo Collaboration}.; {KAGRA
  Collaboration}.
\newblock {Data Release for GWTC-5.0: Tests of General Relativity},  2026.
\newblock {\url{https://doi.org/10.5281/zenodo.21454847}}.

\bibitem[{LIGO Scientific Collaboration} et~al.(2026{\natexlab{b}}){LIGO
  Scientific Collaboration}, {Virgo Collaboration}, and {KAGRA
  Collaboration}]{GWTC5:PEdata}
{LIGO Scientific Collaboration}.; {Virgo Collaboration}.; {KAGRA
  Collaboration}.
\newblock {GWTC-5.0: Parameter estimation data release (Part 1 of 2)},  2026.
\newblock {\url{https://doi.org/10.5281/zenodo.20348005}}.

\bibitem[Abac et~al.(2026)]{LVK:GW230814}
Abac, A.G.;  et~al.
\newblock {GW230814: Investigation of a Loud Gravitational-wave Signal Observed
  with a Single Detector}.
\newblock {\em Astrophys. J. Lett.} {\bf 2026}, {\em 1004},~L23,
  \href{https://arxiv.org/abs/2509.07348}{{\normalfont [arXiv:2509.07348]}}.
\newblock {\url{https://doi.org/10.3847/2041-8213/ae2ad3}}.

\bibitem[{LIGO Scientific Collaboration} et~al.(2025){LIGO Scientific
  Collaboration}, {Virgo Collaboration}, and {KAGRA
  Collaboration}]{GW230814:data}
{LIGO Scientific Collaboration}.; {Virgo Collaboration}.; {KAGRA
  Collaboration}.
\newblock {GW230814: Investigation of a Loud Gravitational-wave Signal Observed
  with a Single Detector}.
\newblock Zenodo data release,  2025.
\newblock {\url{https://doi.org/10.5281/zenodo.17613411}}.

\bibitem[{LIGO Scientific Collaboration} et~al.(2026{\natexlab{a}}){LIGO
  Scientific Collaboration}, {Virgo Collaboration}, and {KAGRA
  Collaboration}]{GW240925GW250207:data}
{LIGO Scientific Collaboration}.; {Virgo Collaboration}.; {KAGRA
  Collaboration}.
\newblock {Data Release for GW240925 and GW250207: Astrophysical Calibration of
  Gravitational-wave Detectors},  2026.
\newblock {\url{https://doi.org/10.5281/zenodo.18600070}}.

\bibitem[{LIGO Scientific Collaboration} et~al.(2026{\natexlab{b}}){LIGO
  Scientific Collaboration}, {Virgo Collaboration}, and {KAGRA
  Collaboration}]{GWTC4:remnantdata}
{LIGO Scientific Collaboration}.; {Virgo Collaboration}.; {KAGRA
  Collaboration}.
\newblock {Data Release for GWTC-4.0: Tests of General Relativity. III. Tests
  of the Remnants}.
\newblock LIGO Document P2600130,  2026.

\bibitem[Nathan et~al.(2026)Nathan, Hido, Lu, Sinha, Ma, and
  Sun]{Nathan:2026zjx}
Nathan, R.S.; Hido, S.; Lu, N.; Sinha, M.R.; Ma, S.; Sun, L.
\newblock {Accounting for detector calibration uncertainty in black-hole
  ringdown analysis},  2026,
  \href{https://arxiv.org/abs/2610.11052}{{\normalfont [arXiv:2610.11052]}}.

\bibitem[Dzingeleski and Zimmerman(2026)]{Dzingeleski:2026emj}
Dzingeleski, D.; Zimmerman, A.
\newblock {Analytic Marginalization Over Calibration Uncertainties in
  Gravitational Wave Inference and Application to Black Hole Ringdown},  2026,
  \href{https://arxiv.org/abs/2611.07023}{{\normalfont [arXiv:2611.07023]}}.

\bibitem[{LIGO Scientific Collaboration} et~al.(2025){LIGO Scientific
  Collaboration}, {Virgo Collaboration}, and {KAGRA
  Collaboration}]{GW250114:data}
{LIGO Scientific Collaboration}.; {Virgo Collaboration}.; {KAGRA
  Collaboration}.
\newblock {GW250114 discovery paper figure scripts}.
\newblock Zenodo data release,  2025.
\newblock {\url{https://doi.org/10.5281/zenodo.16877102}}.

\bibitem[Siegel(2025)]{Siegel:2025GW231123Data}
Siegel, H.
\newblock {Data release for ``GW231123 ringdown: interpretation as multimodal
  Kerr signal'' by Siegel et al.}
\newblock Zenodo, version 2,  2025.
\newblock {\url{https://doi.org/10.5281/zenodo.17518871}}.

\bibitem[Ma(2023)]{Ma:2023FilterNotebook}
Ma, S.
\newblock {Cleaning Modes With Rational Filters}.
\newblock GitHub repository \texttt{Sizheng-Ma/qnm\_filter},  2023.
\newblock
  \href{https://github.com/Sizheng-Ma/qnm_filter/blob/910fb1975b7643fd451d3745a6360b5328525b57/code_demo/Filter.ipynb}{\texttt{code\_demo/Filter.ipynb}
  at commit \texttt{910fb197}}.

\bibitem[{LIGO Scientific Collaboration and Virgo
  Collaboration}(2021)]{GWTC2:TGRdata}
{LIGO Scientific Collaboration and Virgo Collaboration}.
\newblock {Tests of General Relativity with Binary Black Holes from the second
  LIGO--Virgo Gravitational-Wave Transient Catalog -- Full Posterior Sample
  Data Release}.
\newblock Zenodo,  2021.
\newblock \href{https://zenodo.org/records/5172704}{Ringdown configurations in
  \texttt{rin.zip}}, {\url{https://doi.org/10.7935/903s-gx73}}.

\bibitem[Correia and Capano(2024)]{Correia:2024SkyMargData}
Correia, A.; Capano, C.
\newblock {Sky marginalization in black hole spectroscopy}.
\newblock Zenodo, version 1,  2024.
\newblock {\url{https://doi.org/10.5281/zenodo.10493247}}.

\bibitem[Finch and Moore(2022)]{Finch:2022Data}
Finch, E.; Moore, C.J.
\newblock {Posterior samples for ``Searching for a Ringdown Overtone in
  GW150914''}.
\newblock Zenodo,  2022.
\newblock {\url{https://doi.org/10.5281/zenodo.6949492}}.

\bibitem[Isi and Farr(2023)]{Isi:2023CommentData}
Isi, M.; Farr, W.M.
\newblock {Comment on ``Analysis of Ringdown Overtones in GW150914''}.
\newblock Zenodo data release,  2023.
\newblock {\url{https://doi.org/10.5281/zenodo.7597043}}.

\bibitem[Wang et~al.(2023)Wang, Capano, Abedi, Kastha, Krishnan, Nielsen, Nitz,
  and Westerweck]{Wang:2023GatingData}
Wang, Y.F.; Capano, C.D.; Abedi, J.; Kastha, S.; Krishnan, B.; Nielsen, A.B.;
  Nitz, A.H.; Westerweck, J.
\newblock {Data release for ``Gating-and-inpainting perspective on GW150914
  ringdown overtone: Understanding the data analysis systematics''}.
\newblock GitHub repository \texttt{gwastro/gw150914-overtone},  2023.
\newblock
  \href{https://github.com/gwastro/gw150914-overtone/tree/a63e9675f2f441ffcc562c0ace8ce382b0056084/posterior}{\texttt{posterior}
  at commit \texttt{a63e9675}}.

\bibitem[Wang(2024)]{Wang:2024FstatData}
Wang, H.T.
\newblock {Reanalyzing the ringdown signal of GW150914 using the F-statistic
  method}.
\newblock Zenodo,  2024.
\newblock {\url{https://doi.org/10.5281/zenodo.14192256}}.

\bibitem[Prix(2016)]{Prix:2016QNMData}
Prix, R.
\newblock {QNM ringdown analysis pipeline for GW150914}.
\newblock GitHub repository \texttt{ReinhardPrix/GW150914-QNM},  2016.
\newblock 2016 analysis, mirrored on GitHub in 2022.
  \href{https://github.com/ReinhardPrix/GW150914-QNM/tree/main/Notes/Results}{Posterior
  grids in \texttt{Notes/Results} (\texttt{QNM-posteriors-v4.tar.bz2})}.

\bibitem[Capano et~al.(2023)Capano, Kastha, Cabero, Westerweck, and
  Wang]{Capano:2023GW190521Data}
Capano, C.; Kastha, S.; Cabero, M.; Westerweck, J.; Wang, Y.
\newblock {gwastro/BH-Spectroscopy-GW190521: Published data release}.
\newblock Zenodo, version 4.0,  2023.
\newblock
  \href{https://www.atlas.aei.uni-hannover.de/~work-cdcapano/projects/gated_gaussian/gw190521/overtones2/overtones2-220_330/4._config_files/4.02_circpol_5m/}{Configuration
  for the 6 ms fit (\texttt{KERR-220\_330-06MS.ini})},
  {\url{https://doi.org/10.5281/zenodo.10056546}}.

\end{thebibliography}

%


\PublishersNote{}
\end{adjustwidth}
\end{document}